\pdfoutput=1
\documentclass[3p]{elsarticle}
\usepackage{stix2}

\usepackage{lineno,hyperref}
\usepackage{siunitx}
\usepackage{booktabs}
\usepackage{colortbl}
\usepackage{tikz}
\usepackage{float}
\usepackage{placeins}
\usepackage{graphicx}
\usepackage[caption=false]{subfig}
\usepackage{etoolbox}
\makeatletter
\AtBeginDocument{\patchcmd{\sf@subfloat}{\let\label=\subfloat@label}%
  {\let\label=\subfloat@label\let\ltx@label=\subfloat@label}{}%
  {\PackageWarningNoLine{preamble}{subfig label patch failed}}}
\makeatother
\usepackage{multirow}
\usepackage{amsmath,mathtools}
\usepackage{amsfonts}
\usepackage{soul}
\usepackage{comment}
\usepackage{enumitem}
\usepackage{mathrsfs}

\usepackage{todonotes}
\usepackage{tcolorbox}
\usepackage{cases}

\usepackage{algorithm}
\usepackage[algo2e,ruled,vlined]{algorithm2e}
\usepackage{setspace}

\hypersetup{pdfauthor={Nojus Plungė}}

\newtcolorbox{highlighted}{colback=yellow,coltext=red,breakable}

\newtheorem{Remark}{Remark}
\newcommand{\FIG}[1]{Fig.~\ref{#1}}

\newcommand{\EQ}[1]{Eq.~\eqref{#1}}
\newcommand{\EQS}[1]{Eqs.~\eqref{#1}}
\newcommand{\TAB}[1]{Table~\ref{#1}}

\newcommand{\R}{\mathbb{R}}
\newcommand{\figscale}{0.922}
\newcommand{\bu}{\boldsymbol{u}}
\newcommand{\bU}{\boldsymbol{U}}
\newcommand{\tbU}{\widetilde{\boldsymbol{U}}}
\newcommand{\bM}{\boldsymbol{M}}
\newcommand{\Gc}{G_{c}}
\newcommand{\eps}{\boldsymbol{\varepsilon}}
\newcommand{\dV}{\,\mathrm{d}\Omega}
\newcommand{\assem}{\mathop{\mathsf{A}}}

\modulolinenumbers[5]

\journal{Computer Methods in Applied Mechanics and Engineering}

\begin{document}

\begin{frontmatter}

\title{A deep energy method for dynamic brittle fracture}

\author[eng]{Nojus Plungė}
\author[eng]{Peter Brommer}
\author[phys]{Rachel S. Edwards}
\author[eng]{Emmanouil G. Kakouris\corref{cor1}}
\ead{Emmanouil.Kakouris@warwick.ac.uk}
\cortext[cor1]{Corresponding author.}

\affiliation[eng]{organization={School of Engineering, University of Warwick},
            city={Coventry},
            postcode={CV4 7AL},
            country={UK}}
\affiliation[phys]{organization={Department of Physics, University of Warwick},
            city={Coventry},
            postcode={CV4 7AL},
            country={UK}}

\begin{abstract}
Previous applications of the deep energy method (DEM) to phase-field fracture have focused on quasi-static problems, where the potential energy is minimised at successive loading increments. Dynamic fracture additionally requires the treatment of inertia. In this work, the generalised-$\alpha$ time-discrete equations are reformulated in terms of an incremental potential, extending DEM to dynamic brittle phase-field fracture. The displacement field is represented by a ReZero residual neural network enriched with random Fourier features (RFF) and local partition-of-unity networks. Its parameters are optimised using energy natural gradient descent, with Kronecker-factored approximate curvature (K-FAC) preconditioning for the global network and Gauss-Newton block preconditioning for the local networks. The phase field is represented by Gaussian radial basis functions (RBFs) with fixed centres and widths. Its discrete subproblem is solved using a semismooth Newton method, with the resulting updates mapped to the RBF weights. The inertial contribution makes the displacement subproblem strongly convex in the discrete displacement variables for a fixed phase field, although the NN parameterisation remains non-convex. Alternating updates are monitored through mechanical and phase-field residuals, supplemented by a phase-field-change criterion where needed. Numerical benchmarks examine dynamic crack initiation, propagation, branching and fragmentation. Comparisons with finite-element reference solutions show close agreement in crack paths, energy evolution and crack-tip behaviour, although convergence difficulties arise following extensive fragmentation.
\end{abstract}


\end{frontmatter}

\section{Introduction} \label{sec:intro}

Dynamic brittle fracture is an important failure mechanism in solids subjected to impact, rapid loading and stress-wave propagation. Unlike in quasi-static fracture, crack initiation and subsequent growth are influenced by inertia, wave reflections and the redistribution of kinetic and elastic energy. These effects can lead to unstable crack propagation, branching, and fragmentation, even in homogeneous materials. In classical linear-elastic fracture mechanics, the Rayleigh wave speed provides a limiting velocity for mode-I crack propagation. Impact experiments, such as those of Kalthoff and Winkler, also demonstrate how failure mechanisms can change with loading rate~\cite{KalthoffWinkler1988,Kalthoff2000}. Understanding these processes is essential for predicting material failure under high loading rates and assessing the integrity of engineering components. Numerical simulation is particularly valuable because dynamic crack paths depend on the evolving stress field and are generally unknown in advance~\cite{Borden2012,Weinberg2022,Durussel2026}.

Phase-field modelling provides a regularised description of fracture in which cracks are represented by a continuous field rather than explicitly tracked discontinuities. The fracture surface is approximated over a finite width controlled by an internal length scale. This allows complex crack patterns, including branching and coalescence, to develop without prescribing their trajectories. The approach also provides a variational basis for coupling elastic deformation and fracture energy. In dynamic problems, the formulation must additionally account for kinetic energy and the interaction between elastic waves and evolving damage. Crack irreversibility and the distinction between tensile and compressive deformation are also important, particularly when waves are reflected from damaged regions~\cite{Borden2012,Miehe2010}.

Early developments established the theoretical and computational foundations of dynamic phase-field fracture. Bourdin et al.~\cite{Bourdin2011} introduced a time-discrete regularised formulation based on Griffith's fracture criterion. Borden et al.~\cite{Borden2012} extended a quasi-static phase-field model to dynamic brittle fracture through a Lagrangian formulation. They developed monolithic and staggered integration schemes and demonstrated crack branching, impact-induced fracture and three-dimensional crack propagation using isogeometric discretisations. Hofacker and Miehe~\cite{Hofacker2013} developed a dynamic extension of the history-field approach and an operator-splitting algorithm for evolving crack patterns. These studies established computational approaches for simulating complex crack evolution under dynamic loading.

Subsequent research has focused on improving spatial resolution, time integration and computational efficiency. Weinberg and Wieners~\cite{Weinberg2022} combined a discontinuous Galerkin discretisation of elastic waves with a phase-field fracture model to investigate wave-induced cracking and spalling. Adaptive refinement strategies have been developed for brittle and cohesive dynamic fracture, reducing the need for uniformly fine discretisations~\cite{Gupta2022,ZhangDynamic2023,Saberi2026}. Liu et al.~\cite{Liu2023} applied the virtual element method to dynamic fracture, while Leng et al.~\cite{Leng2025} extended virtual elements to a fourth-order phase-field formulation. Jadhav et al.~\cite{Jadhav2025} introduced asynchronous variational integration for dynamic fracture simulations. Dynamic phase-field formulations have also been extended to ductile failure, including coupled spall and adiabatic shear banding~\cite{Zhang2023}.

Despite these advances, dynamic fracture remains computationally demanding. The regularisation length must be adequately resolved near propagating cracks, while time steps must capture rapid changes in the mechanical response. The interaction between elastic waves and damaged regions introduces further difficulties. Durussel et al.~\cite{Durussel2026} demonstrated that wave interactions can contribute to excessive widening of damage zones during dynamic fragmentation. These observations highlight the importance of accurate displacement and phase-field solutions, particularly under conditions involving multiple interacting cracks.

Physics-informed neural networks (PINNs) offer an alternative approach to solving the governing equations of continuum mechanics. They approximate unknown fields using neural networks trained to minimise residuals of the differential equations and associated boundary and initial conditions~\cite{Raissi2019}. Variational physics-informed neural networks (VPINNs) instead employ weak-form residuals evaluated against selected test functions, allowing spatial integration and domain decomposition~\cite{Kharazmi2021}. A related class of methods, including the deep Ritz method (DRM) and the deep energy method (DEM), determines the neural-network parameters by minimising an energy functional~\cite{E2018,Samaniego2020,NguyenThanh2020}. These energy-based approaches are particularly relevant to fracture mechanics because phase-field models are commonly formulated through variational principles.

Neural methods have also been investigated for time-dependent mechanical problems. Rao et al.~\cite{Rao2021} developed a PINN formulation for elastodynamics, including elastic wave propagation, using displacement and stress as network outputs. Energy-based neural approaches have been applied to structural vibration problems through Rayleigh-type variational formulations~\cite{Zhuang2021}. Chang et al.~\cite{Chang2024} investigated a deep least-action method for Newtonian dynamics and wave equations. These studies demonstrate different ways of incorporating dynamic behaviour into neural solvers. However, vibration eigenvalue problems, action-based formulations and time-dependent equilibrium equations require different numerical treatments. In particular, the principle of stationary action that governs elastodynamics does not, in general, lead to a potential-energy minimisation problem of the type used in conventional DEM formulations. Rabczuk and Wang~\cite{RabczukWang2026} further discuss the distinction between residual-based and energy-based neural methods, including the use of incremental potentials for time-dependent problems.

Applications of variational neural methods to fracture have progressed mainly through quasi-static formulations. Goswami et al.~\cite{Goswami2020a,Goswami2020b} investigated energy-based neural approaches for brittle phase-field fracture, including transfer learning and adaptive discretisation. Ghaffari Motlagh et al.~\cite{GhaffariMotlagh2023} examined neural formulations for brittle fracture, while Manav et al.~\cite{Manav2024} demonstrated the ability of the DRM to reproduce quasi-static crack initiation, propagation, kinking, branching and coalescence. More recent developments include higher-order anisotropic phase-field fracture~\cite{Plunge2026} and ductile fracture with history-dependent plasticity~\cite{Plunge2026b}. Wang et al.~\cite{Wang2026} developed the extended DEM (XDEM), which combines discrete and continuous fracture descriptions and recommends radial basis functions for the phase-field representation. Hybrid finite-element--neural-network methods have also been investigated for phase-field fracture~\cite{Pantidis2026a}. These developments extend the range of fracture phenomena accessible to neural solvers, but the cited energy-based phase-field studies primarily consider quasi-static mechanical equilibrium.

An important remaining challenge is to incorporate inertia and time integration into energy-based neural fracture solvers while maintaining accurate mechanical equilibrium and phase-field evolution. In dynamic problems, errors in the displacement solution can affect the computed accelerations and propagate through subsequent time steps. Furthermore, a single global neural network may have difficulty representing the localised displacement variations associated with rapidly advancing cracks. These considerations motivate a formulation that combines a time-discrete variational problem with separate displacement and phase-field solution strategies.

This work extends the DEM to dynamic brittle phase-field fracture using the force-interpolation form of the generalised-$\alpha$ method~\cite{ChungHulbert1993}. The formulation adopts the second-order Ambrosio--Tortorelli (AT2) phase-field model with a spectral split of the elastic energy and penalised crack irreversibility. The time-discrete equations are expressed through an incremental potential: a scalar function of the displacement and phase field at the end of a time step whose minimiser satisfies the discrete equations of motion, so that each time step becomes an energy minimisation of the same kind as a quasi-static load step. It contains the inertia, elastic and fracture energies, the external work and the irreversibility penalty. For a fixed phase field, the inertial contribution makes the potential strongly convex in the discrete displacement variables, although its neural-network parameterisation remains non-convex. The displacement field is represented using a ReZero residual network with random Fourier features and local partition-of-unity networks. Its parameters are optimised through energy natural gradient descent (ENGD)~\cite{Muller2023}, replacing the resilient backpropagation (RPROP) optimiser used in our earlier DEM formulation~\cite{Plunge2026b}. Kronecker-factored approximate curvature (K-FAC) preconditioning~\cite{Martens2015} is employed for the global network, while Gauss--Newton block preconditioning is used for the local networks. The phase field is represented by Gaussian radial basis functions (RBFs) with fixed centres and widths. Its discrete subproblem is solved using a semismooth Newton procedure, with the resulting solution mapped to the RBF weights. A residual-based criterion controls the alternating updates and is also used in the reference solver based on the finite-element method (FEM). Applied tractions are represented through boundary-localised force windows.

The proposed method is assessed on three benchmarks of increasing complexity: the crack-branching plate of Borden et al.~\cite{Borden2012}, loaded by tractions, in which a single crack branches; the Kalthoff--Winkler plate, loaded by impact, in which a crack starts at a notch under mixed-mode loading; and the thick cylinder of Leng et al.~\cite{Leng2025}, loaded by an internal pressure pulse, in which many radial cracks form from random flaws and the ring fragments. Comparisons are performed against finite-element reference solutions using matching spline discretisations, quadrature rules and time steps. Published dynamic fracture results, including those of Borden et al.~\cite{Borden2012}, provide additional reference comparisons. The numerical examples also identify convergence difficulties associated with extensive fragmentation.

The remainder of this manuscript is organised as follows. Section~\ref{sec:pf_dynamic} presents the dynamic brittle phase-field formulation. Section~\ref{sec:dem} recasts the time-discrete equations as an incremental potential and describes the neural representations, numerical implementation and coupled solution procedure. Section~\ref{sec:num_results} presents the numerical benchmarks and comparisons with finite-element reference solutions. Finally, Section~\ref{sec:conclusions} summarises the findings and discusses the limitations and potential extensions of the proposed approach. The symbols are listed in Appendix~\ref{app:symbols}.

\section{Phase-field formulation for dynamic brittle fracture} \label{sec:pf_dynamic}

This section presents the dynamic brittle phase-field formulation adopted in this work, based on Borden et al.~\cite{Borden2012}. The model combines small-strain elasticity with the AT2 fracture regularisation. This formulation is adopted because it has been widely used to study dynamic crack propagation and provides established benchmark problems for comparison. Alternative approaches include higher-order phase-field formulations~\cite{Leng2025} and phase-field cohesive-zone models~\cite{ZhangDynamic2023,Bian2026}. Extensions of the proposed framework to these formulations are left for future work.

\subsection{Variational formulation}
\label{sec:energy_functional}

Consider a deformable body occupying a domain $\Omega\subset\R^{d}$, where $d$ denotes the spatial dimension. The body is considered over the time interval $t\in[0,T]$, where $T$ is the final time. Its boundary $\partial\Omega$, with outward unit normal $\mathbf n$, is partitioned into disjoint displacement and traction boundaries, $\partial\Omega_{\bar{\bu}}$ and $\partial\Omega_{\bar{\mathbf h}}$, respectively. The prescribed displacement and traction are denoted by $\bar{\bu}(\mathbf x,t)$ and $\bar{\mathbf h}(\mathbf x,t)$, where $\mathbf x\in\Omega$ is the position vector. Body forces are neglected.

The displacement field $\bu(\mathbf x,t)\in\R^{d}$ describes the deformation, while the scalar phase field $c(\mathbf x,t)\in[0,1]$ represents material integrity. The values $c=1$ and $c=0$ correspond to intact and fully fractured material, respectively. The infinitesimal strain tensor is defined as
\begin{equation}
\label{eqn:strain}
\eps(\bu)=\frac{1}{2}\left(\nabla\bu+(\nabla\bu)^{T}\right),
\end{equation}
where $\nabla\bu$ is the displacement gradient.

At time $t$, the potential energy comprises the elastic energy $\Psi^{\mathrm e}$, the regularised fracture energy $\Psi^{\mathrm f}$ and the work of the applied tractions $\mathcal W^{\mathrm{ext}}$:
\begin{equation}
\label{eqn:continuum_potential}
\begin{aligned}
\Pi^{\mathrm{pot}}(\bu,c;t)
={}&
\underbrace{
\int_{\Omega}
\left[g(c)\psi^{+}(\eps)+\psi^{-}(\eps)\right]\dV
}_{\Psi^{\mathrm e}(\bu,c)}
\\
&+
\underbrace{
\int_{\Omega}\Gc
\left[
\frac{(1-c)^{2}}{2l_{0}}
+\frac{l_{0}}{2}|\nabla c|^{2}
\right]\dV
}_{\Psi^{\mathrm f}(c)}
-
\underbrace{
\int_{\partial\Omega_{\bar{\mathbf h}}}
\bar{\mathbf h}\cdot\bu\,\mathrm{d}S
}_{\mathcal W^{\mathrm{ext}}(\bu;t)}.
\end{aligned}
\end{equation}
Here, $\psi^{+}$ and $\psi^{-}$ denote the tensile and compressive parts of the elastic strain-energy density. Material degradation is represented by the quadratic function $g(c)=c^{2}$, which acts on only the tensile part and thus preserves the compressive response.

\begin{figure}[htbp!]
\centering
\subfloat[\label{fig:pf_body:a}]{\includegraphics[scale=\figscale]{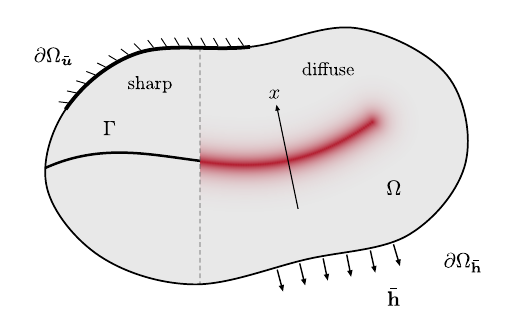}}\hfill
\subfloat[\label{fig:pf_body:b}]{\includegraphics[scale=\figscale]{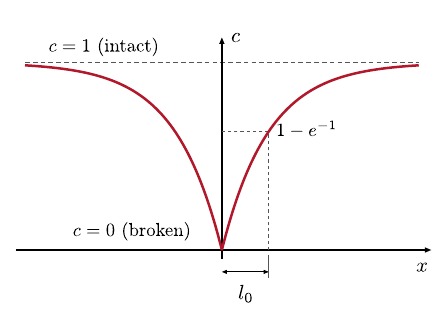}}
\caption{Phase-field regularisation of a crack. (a) Body $\Omega$ with prescribed displacements on $\partial\Omega_{\bar{\bu}}$ and tractions $\bar{\mathbf h}$ on $\partial\Omega_{\bar{\mathbf h}}$, containing a crack $\Gamma$, drawn sharp on the left and as its diffuse phase-field representation on the right, where the red shading shows $1-c$, from 0 in intact material (grey) to 1 on the crack (darkest red). (b) One-dimensional profile $1-c=\exp(-\lvert x\rvert/l_0)$ along the section $x$ normal to the crack in (a), from $c=0$ on the crack to $c=1$ in intact material; at $\lvert x\rvert=l_0$ the phase field has recovered to $c=1-e^{-1}$.}
\label{fig:pf_body}
\end{figure}

In the fracture-energy term of \EQ{eqn:continuum_potential}, $\Gc>0$ is the critical energy release rate, representing the energy required to create a unit area of crack surface. The regularisation length $l_0>0$ controls the width of the diffuse crack region, with larger values producing a broader transition between intact and fractured material, as illustrated in \FIG{fig:pf_body}. It corresponds to the length scale of Miehe et al.~\cite{Miehe2010}, for which the one-dimensional optimal profile is $1-c=\exp(-\lvert x\rvert/l_0)$, and is twice the length scale of Borden et al.~\cite{Borden2012}; comparisons with their results are therefore made at the same crack width, e.g.\ $l_0=\qty{0.5}{\milli\metre}$ here for their \qty{0.25}{\milli\metre}.

The split follows the spectral decomposition of the strain tensor of Miehe et al.~\cite{Miehe2010}. Let $\varepsilon_a$ and $\mathbf n_a$ denote the principal strains and their corresponding orthonormal eigenvectors. The positive and negative parts of the strain tensor are defined as
\begin{equation}
\label{eqn:strain_split}
\eps_{\pm}=\sum_{a=1}^{d}\langle\varepsilon_a\rangle_{\pm}\,\mathbf n_a\otimes\mathbf n_a,
\qquad
\langle\bullet\rangle_{\pm}=\frac{1}{2}(\bullet\pm|\bullet|),
\end{equation}
where $\langle\bullet\rangle_{\pm}$ denote the positive and negative parts of a scalar, and $\otimes$ denotes the tensor product. The corresponding elastic strain-energy densities and Cauchy stress tensor are given by
\begin{equation}
\label{eqn:spectral_split}
\begin{aligned}
\psi^{\pm}(\eps)&=\frac{\lambda}{2}\langle\operatorname{tr}\eps\rangle_{\pm}^{2}
+\mu\,\eps_{\pm}:\eps_{\pm},\\
\boldsymbol\sigma(\bu,c)&=g(c)\frac{\partial\psi^{+}}{\partial\eps}
+\frac{\partial\psi^{-}}{\partial\eps},
\end{aligned}
\end{equation}
where $\lambda$ and $\mu$ are the Lam\'e constants, $\operatorname{tr}$ denotes the trace, and $:$ denotes double contraction.

The kinetic energy is defined as
\begin{equation}
\label{eqn:kinetic_energy}
\mathcal K(\dot\bu)
=\frac{1}{2}\int_{\Omega}
\rho\,\dot\bu\cdot\dot\bu\,\mathrm{d}\Omega,
\end{equation}
where $\rho>0$ is the mass density and $\dot\bu$ is the velocity field.

The Lagrangian is
\begin{equation}
\label{eqn:dynamic_lagrangian}
\mathcal L(\bu,\dot\bu,c;t)
=\mathcal K(\dot\bu)-\Pi^{\mathrm{pot}}(\bu,c;t).
\end{equation}
The balance of linear momentum follows from the stationarity of the time integral of the Lagrangian with respect to admissible displacement variations. Crack irreversibility is imposed separately on the phase-field evolution, as discussed in Section~\ref{sec:irreversibility}.

\subsection{Governing equations and crack irreversibility}
\label{sec:irreversibility}

The Euler--Lagrange equation associated with the displacement field gives the balance of linear momentum:
\begin{equation}
\label{eqn:mechanical_balance}
\rho\ddot\bu-\nabla\cdot\boldsymbol\sigma(\bu,c)
=\mathbf 0
\qquad\text{in }\Omega\times(0,T],
\end{equation}
where $\ddot\bu$ denotes the acceleration field.

In the absence of irreversibility and bound constraints, variation of the potential energy with respect to $c$ gives
\begin{equation}
\label{eqn:phase_field_equilibrium}
\frac{\Gc}{l_0}(c-1)
+2c\,\psi^{+}(\eps)
-\Gc l_0\Delta c=0,
\end{equation}
where $\Delta$ denotes the Laplace operator. When crack irreversibility is imposed, this equality holds only where the constraints do not restrict admissible variations of the phase field. The corresponding constrained minimisation problem is defined in \EQ{eqn:phase_admissible_set}.

The governing equations are supplemented by the boundary conditions
\begin{subequations}
\label{eqn:boundary_conditions}
\begin{alignat}{2}
\bu &= \bar{\bu}
&&\quad \text{on }\partial\Omega_{\bar{\bu}},\\
\boldsymbol\sigma\mathbf n &= \bar{\mathbf h}
&&\quad \text{on }\partial\Omega_{\bar{\mathbf h}},\\
\nabla c\cdot\mathbf n &= 0
&&\quad \text{on }\partial\Omega,
\end{alignat}
\end{subequations}
and the initial conditions
\begin{equation}
\label{eqn:initial_conditions}
\bu(\mathbf x,0)=\bu_0(\mathbf x),\qquad
\dot\bu(\mathbf x,0)=\dot\bu_0(\mathbf x),\qquad
c(\mathbf x,0)=c_0(\mathbf x),
\end{equation}
where $\bu_0$, $\dot\bu_0$ and $c_0$ denote the initial displacement, velocity and phase field, respectively. Pre-existing cracks can be represented through the initial phase field.

Crack irreversibility requires the phase field to remain non-increasing during fracture evolution:
\begin{equation}
\label{eqn:irreversibility_condition}
\dot c\leq 0,\qquad 0\leq c\leq 1.
\end{equation}
At successive time steps, this condition becomes $c_{n+1}\leq c_n$, where $c_n$ is the phase field at the previous converged state. For a given displacement, the phase-field problem can be expressed as the constrained minimisation
\begin{equation}
\label{eqn:phase_admissible_set}
\begin{aligned}
c_{n+1}&\in
\underset{c\in\mathcal A(c_n)}{\operatorname*{arg\,min}}
\left[
\Psi^{\mathrm e}(\bu_{n+1},c)
+\Psi^{\mathrm f}(c)
\right],\\
\mathcal A(c_n)&=
\left\{
c\in H^1(\Omega):
0\leq c\leq c_n
\text{ a.e. in }\Omega
\right\},
\end{aligned}
\end{equation}
where $\mathcal A(c_n)$ is the admissible set, the phase fields that lie between zero and the previous state $c_n$, so that cracks may grow but not heal; $H^1(\Omega)$ denotes the Sobolev space of square-integrable functions with square-integrable first derivatives, and ``a.e.'' means almost everywhere.

\begin{Remark}[Crack irreversibility] Borden et al.~\cite{Borden2012} enforce irreversibility through a strain-energy history field. To preserve variational consistency in the present work, the constraint is instead approximated using a quadratic penalty, following the approach of Gerasimov and De Lorenzis~\cite{Gerasimov2019}. The penalty formulation and its numerical implementation are described in Section~\ref{sec:time_discretisation}.
\end{Remark}

\section{DEM for dynamic phase-field fracture} \label{sec:dem}

The DEM approximates the unknown fields using trainable functions, whose parameters are obtained by minimising an energy functional~\cite{Samaniego2020,NguyenThanh2020}. Previous applications to phase-field fracture have considered mainly quasi-static problems, where the potential energy is minimised at successive loading increments~\cite{Manav2024,Plunge2026,Plunge2026b}.

For the dynamic formulation introduced in Section~\ref{sec:pf_dynamic}, the equations of motion follow from Hamilton's principle, which requires stationarity of the action. To apply the DEM, the equations are discretised in time using the generalised-$\alpha$ method. This allows the mechanical problem to be expressed in terms of an incremental potential, including the effects of inertia.

\begin{figure}[htbp!]
\centering
\includegraphics[width=\textwidth]{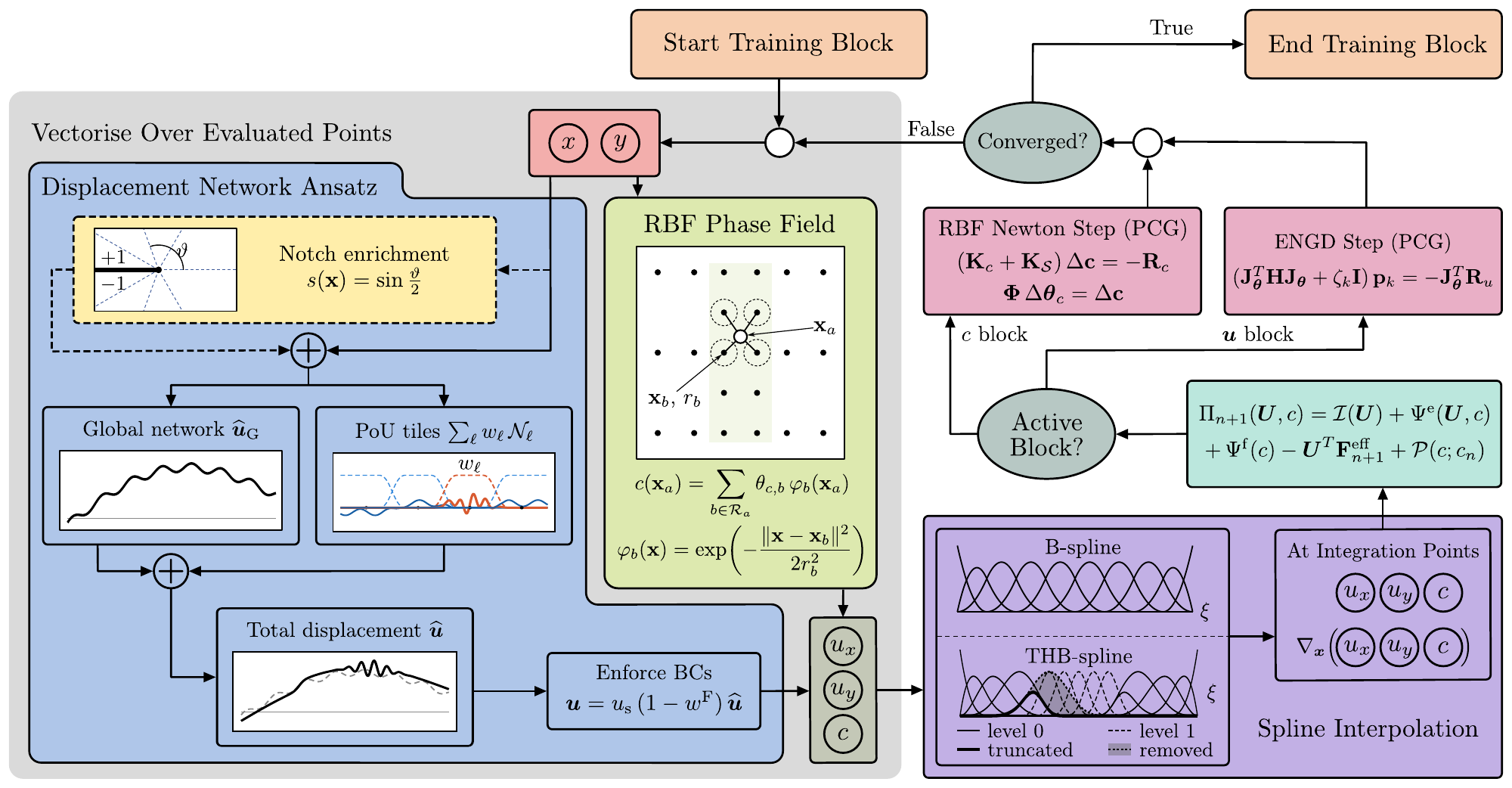}
\caption[]{One training block of the incremental DEM. The coordinates of the network points are passed to the displacement network and to the RBF phase field; on notched specimens a notch input $s$ is added to the network inputs. The displacement is the sum of a global network $\widehat{\bu}_{\mathrm{G}}$ and partition-of-unity tiles $\sum_\ell w_\ell\mathcal{N}_\ell$; the one-dimensional sketches show the tiles adding local corrections to the global field, which is dashed. The output is scaled by $u_{\mathrm{s}}$, and the fixed-boundary windows $w^{\mathrm{F}}$ enforce the Dirichlet conditions. The phase field is a sum of fixed Gaussian kernels, $\mathcal{R}_a$ being those within reach of point $a$. Both fields are interpolated to the integration points with the spline basis, where the incremental potential $\Pi$ is evaluated; $\mathcal{I}$ is its inertia term. The active block is then updated by ENGD steps on the network parameters ($\bu$ block) or by Newton steps on the phase field ($c$ block), and repeated until its stopping criterion holds. The symbols are defined in Sections~\ref{sec:quadrature}--\ref{sec:solution_strategy}.}
\label{fig:method_diagram}
\end{figure}

At each time step $t_{n+1}$, the displacement and phase fields are approximated as
\begin{equation}
\label{eqn:trial_fields}
\bu(\mathbf x,t_{n+1})
\approx\bu_{\boldsymbol{\theta}_u}(\mathbf x),
\qquad
c(\mathbf x,t_{n+1})
\approx c_{\boldsymbol{\theta}_c}(\mathbf x),
\end{equation}
where $\boldsymbol{\theta}_u$ and $\boldsymbol{\theta}_c$ denote the trainable parameters of the displacement and phase-field representations, respectively. The displacement field is approximated using a neural network, whereas Gaussian RBFs are adopted for the phase field. The spatial and temporal discretisations are described below, followed by the numerical implementation of the DEM; \FIG{fig:method_diagram} gives an overview of one training block.

\subsection{Spatial discretisation and numerical integration}
\label{sec:quadrature}

The displacement and phase fields introduced in \EQ{eqn:trial_fields} are evaluated on a background spline mesh. Following our earlier work~\cite{Plunge2026}, the trainable representations provide the coefficients of a spline approximation, while the spatial derivatives are calculated using the corresponding basis functions.

At each time step, the discrete fields are expressed as
\begin{equation}
\label{eqn:spatial_approximation}
\begin{aligned}
\bu^h(\mathbf x)
&=\sum_{a=1}^{n_b}N_a(\mathbf x)\bU_a,\\
c^h(\mathbf x)
&=\sum_{a=1}^{n_b}N_a(\mathbf x)c_a,
\end{aligned}
\end{equation}
where $N_a$ are the spline basis functions, $n_b$ is their total number, and $\bU_a$ and $c_a$ are the displacement and phase-field coefficients, respectively. These coefficients are obtained by evaluating the trainable representations at selected spatial points $\mathbf x_a$, referred to as network points:
\begin{equation}
\label{eqn:network_coefficients}
\bU_a=\bu_{\boldsymbol{\theta}_u}(\mathbf x_a),
\qquad
c_a=c_{\boldsymbol{\theta}_c}(\mathbf x_a).
\end{equation}
One evaluation point is assigned to each basis function. The spline control points are used for the uniform meshes, while basis-function centroids are used for the hierarchical discretisation, in which some control points coincide.

The spatial derivatives follow from the spline basis:
\begin{equation}
\label{eqn:spatial_gradients}
\begin{aligned}
\nabla\bu^h
&=\sum_{a=1}^{n_b}\bU_a\otimes\nabla N_a,\\
\nabla c^h
&=\sum_{a=1}^{n_b}c_a\nabla N_a.
\end{aligned}
\end{equation}
The strain tensor is calculated using \EQ{eqn:strain}. This treatment avoids direct spatial differentiation of the trainable functions and has been adopted in previous energy-based neural formulations of phase-field fracture~\cite{Manav2024,Plunge2026}.

Quadratic B-splines are used for the crack-branching plate and thick-cylinder examples. For the Kalthoff--Winkler problem, bicubic truncated hierarchical B-splines (THB-splines) are employed. THB-splines permit local refinement while preserving the partition-of-unity property~\cite{Giannelli2012}. In this example, the DEM uses a fixed mesh obtained from the final adaptively refined FEM mesh. The refinement procedure and mesh resolutions are described in Section~\ref{sec:ex_kalthoff}.

The energy integrals are evaluated over the background elements using Gauss quadrature:
\begin{equation}
\label{eqn:gauss_quadrature}
\int_\Omega f(\mathbf x)\,\mathrm d\Omega
\approx
\sum_e\sum_g
f(\mathbf x_{eg})\,w_g
\left|\det\mathbf J_{eg}\right|,
\end{equation}
where $e$ and $g$ denote the element and quadrature point, respectively. The quantities $w_g$ and $\mathbf J_{eg}$ are the quadrature weight and the Jacobian of the geometric mapping.

The same spatial integration is used to construct the consistent mass matrix, whose components are
\begin{equation}
\label{eqn:consistent_mass}
\bM_{ab}
=\int_\Omega \rho N_aN_b\,\boldsymbol{I}\,\mathrm d\Omega,
\end{equation}
where $\boldsymbol{I}$ is the identity tensor. The DEM evaluates the energy contributions directly through quadrature, without explicitly assembling the mass matrix. The FEM reference solver uses the corresponding assembled matrix.

These spatially discrete quantities are used in the time integration developed in the following subsection.

\subsection{Time discretisation: generalised-$\alpha$ as an incremental potential} \label{sec:time_discretisation}

The equations of motion are integrated in time with the generalised-$\alpha$ method of Chung and Hulbert~\cite{ChungHulbert1993}, which is implicit, second-order accurate and unconditionally stable, with high-frequency dissipation controlled by the spectral radius $\rho_{\infty}\in[0,1]$. It is a Newmark scheme in which the equation of motion is enforced not at the end of the time step but in between: the inertia term uses a weighted average of the old and new accelerations, and the internal and external forces a weighted average of the old and new forces. The two weights, $\alpha_m$ and $\alpha_f$, give the method its name and follow from $\rho_{\infty}$. Damping the highest modes suppresses spurious content introduced both by the spatial discretisation and, for the DEM, by the optimiser. We use $\rho_{\infty}=0.5$, as in Borden et al.~\cite{Borden2012}.

With the nodal displacement, velocity and acceleration vectors $\bU$, $\mathbf{V}$ and $\mathbf{A}$, the consistent mass matrix $\bM$, the internal force vector $\mathbf{f}^{\mathrm{int}}=\partial\Psi^{\mathrm{e}}/\partial\bU$, the external force vector $\mathbf{F}(t)$ and the time step $\Delta t=t_{n+1}-t_n$, the scheme reads
\begin{subequations}
\label{eqn:genalpha}
\begin{align}
&\bM\left[(1-\alpha_m)\mathbf{A}_{n+1}+\alpha_m\mathbf{A}_{n}\right]+(1-\alpha_f)\mathbf{f}^{\mathrm{int}}_{n+1}+\alpha_f\mathbf{f}^{\mathrm{int}}_{n}=(1-\alpha_f)\mathbf{F}_{n+1}+\alpha_f\mathbf{F}_{n},
\label{eqn:genalpha_balance}\\
&\bU_{n+1}=\tbU_{n+1}+\beta\Delta t^{2}\mathbf{A}_{n+1},
\qquad
\tbU_{n+1}=\bU_{n}+\Delta t\,\mathbf{V}_{n}+\tfrac12\Delta t^{2}(1-2\beta)\mathbf{A}_{n},
\label{eqn:predictor}\\
&\mathbf{V}_{n+1}=\mathbf{V}_{n}+\Delta t\left[(1-\gamma)\mathbf{A}_{n}+\gamma\mathbf{A}_{n+1}\right],
\label{eqn:newmark_updates}\\
&\alpha_m=\frac{2\rho_{\infty}-1}{\rho_{\infty}+1},\quad
\alpha_f=\frac{\rho_{\infty}}{\rho_{\infty}+1},\quad
\gamma=\tfrac12-\alpha_m+\alpha_f,\quad
\beta=\tfrac14\left(1-\alpha_m+\alpha_f\right)^{2}.
\label{eqn:genalpha_params}
\end{align}
\end{subequations}
where $\mathbf{f}^{\mathrm{int}}_{n}=\mathbf{f}^{\mathrm{int}}(\bU_{n},c_{n})$ and $\mathbf{F}_{n}=\mathbf{F}(t_{n})$. The predictor $\tbU_{n+1}$ is the part of the new displacement that is known from step $n$ alone; the unknown $\bU_{n+1}$ differs from it only through the new acceleration $\mathbf{A}_{n+1}$. For $\rho_{\infty}=0.5$ these give $\alpha_m=0$, $\alpha_f=1/3$, $\gamma=5/6$ and $\beta=4/9$: the inertia term is evaluated at the end of the step, and the forces are weighted $2/3$ on the new step and $1/3$ on the old.

\paragraph{Incremental potential.} Eliminating $\mathbf{A}_{n+1}=(\bU_{n+1}-\tbU_{n+1})/(\beta\Delta t^{2})$ from \EQ{eqn:genalpha_balance} and dividing by $1-\alpha_f$ gives a residual that depends on $\bU_{n+1}$ only and is the gradient, with respect to $\bU$, of
\begin{equation}
\label{eqn:incremental_potential}
\boxed{\;
\Pi_{n+1}(\bU,c)=
\underbrace{\frac{\chi_{\mathrm{eff}}}{2}\left\lVert\bU-\tbU_{n+1}\right\rVert^{2}_{\bM}}_{\text{inertia}}
+\underbrace{\Psi^{\mathrm{e}}(\bU,c)}_{\text{elastic}}
+\underbrace{\Psi^{\mathrm{f}}(c)}_{\text{fracture}}
-\underbrace{\bU^{T}\mathbf{F}^{\mathrm{eff}}_{n+1}}_{\text{external}}
+\underbrace{\mathcal{P}(c;c_{n})}_{\text{irreversibility}}\;}
\end{equation}
with
\begin{equation}
\label{eqn:chi_eff}
\chi_{\mathrm{eff}}=\frac{1-\alpha_m}{(1-\alpha_f)\,\beta\Delta t^{2}},
\qquad
\mathbf{F}^{\mathrm{eff}}_{n+1}=\mathbf{F}_{n+1}-\frac{\alpha_m\bM\mathbf{A}_{n}+\alpha_f\mathbf{q}_{n}}{1-\alpha_f},
\qquad
\mathbf{q}_{n}=\mathbf{f}^{\mathrm{int}}(\bU_{n},c_{n})-\mathbf{F}_{n},
\end{equation}
and the phase-field equation is its stationarity condition with respect to $c$. Term by term, \EQ{eqn:incremental_potential} is the time-discrete counterpart of the kinetic and potential energies in \EQS{eqn:kinetic_energy} and \eqref{eqn:continuum_potential}: the kinetic energy becomes an inertia term that penalises departure from the predictor, and the contributions of the previous step, weighted by $\alpha_m$ and $\alpha_f$, enter as a known effective load. The term $\mathbf{q}_n$ realises the force-interpolation form of the generalised-$\alpha$ method and is updated after convergence. In continuum form, the inertia term is
\begin{equation}
\label{eqn:kinetic_term_continuum}
\frac{\chi_{\mathrm{eff}}}{2}\left\lVert\bU-\tbU_{n+1}\right\rVert^{2}_{\bM}
=\int_{\Omega}\frac{\chi_{\mathrm{eff}}\rho}{2}\left\lvert\bu^{h}-\widetilde{\bu}^{h}\right\rvert^{2}\dV .
\end{equation}

\paragraph{Irreversibility penalty.} The term $\mathcal{P}$ in \EQ{eqn:incremental_potential} enforces the constraints \EQ{eqn:irreversibility_condition} by the penalty of Gerasimov and De Lorenzis~\cite{Gerasimov2019}. The no-healing condition is applied to the spline coefficients of the phase field, and the bounds $0\le c\le1$ are applied at the quadrature points,
\begin{equation}
\label{eqn:irr_penalty}
\mathcal{P}(c;c_n)=\frac{\kappa}{2}\sum_{a}m_a\langle c_a-c_{n,a}\rangle_{+}^{2}+\frac{\kappa}{2}\int_{\Omega}\left(\langle c-1\rangle_{+}^{2}+\langle -c\rangle_{+}^{2}\right)\dV,
\qquad
m_a=\int_{\Omega}N_a\dV,
\qquad
\kappa=\frac{\Gc}{l_0}\left(\frac{1}{\mathrm{tol}_{\mathrm{irr}}^{2}}-1\right),
\end{equation}
with $\mathrm{tol}_{\mathrm{irr}}=10^{-3}$ (for the cylinder, with its random $\Gc$, $\kappa$ uses the scale $\Gc^{0}$ of Section~\ref{sec:ex_cylinder}). Since the basis functions are non-negative and sum to one, preventing each coefficient from increasing prevents the field from healing anywhere. The DEM and the FEM use the same penalty.

\begin{Remark}[Each step is a minimisation]
For fixed $c$, $\Pi_{n+1}$ is strongly convex in $\bU$ with modulus at least $\chi_{\mathrm{eff}}$ times the smallest eigenvalue of $\bM$, because $\Psi^{\mathrm{e}}$ is convex and $\bM$ is symmetric positive definite. Each time step is therefore a genuine minimisation, and the DEM applies step by step although the continuous action is only stationary. The quasi-static problem is recovered as $\rho\to0$.
\end{Remark}

After convergence of step $n+1$, the nodal state is updated as
\begin{equation}
\label{eqn:state_update}
\mathbf{A}_{n+1}=\frac{\bU_{n+1}-\tbU_{n+1}}{\beta\Delta t^{2}},
\qquad
\mathbf{V}_{n+1}\ \text{from \EQ{eqn:newmark_updates}},
\qquad
\mathbf{q}_{n+1}=\mathbf{f}^{\mathrm{int}}(\bU_{n+1},c_{n+1})-\mathbf{F}_{n+1}.
\end{equation}
The nodal state vectors $(\bU,\mathbf{V},\mathbf{A},\mathbf{q})$ are not trained. The DEM and the FEM reference share the constants, the predictor and these updates.

\paragraph{Units} All examples are solved in physical units (mm, N, s), without the non-dimensionalisation used in our earlier work~\cite{Plunge2026b}.

\subsection{Trainable field representations} \label{sec:representations}

\subsubsection{Displacement} \label{sec:u_net}
A single ReZero-style~\cite{Bachlechner2020} residual network has performed well in previous quasi-static DEM studies~\cite{Plunge2026, Plunge2026b}. In the dynamic setting, however, this architecture struggles to represent the displacement field: alongside the low-frequency smooth deformation field observed in the quasi-static regime, dynamic loading necessitates the representation of high-frequency stress waves travelling through the material at the elastic wave speeds. Enriching the network input with random Fourier features (RFF) allows the network to learn the solution, but at a considerable computational cost. This is attributable to spectral bias: even with the RFF enrichment, the network still learns the low-frequency components first, so that many iterations are needed to represent the stress waves. Furthermore, representing the displacement field by a monolithic network requires a large number of parameters, which makes each iteration more expensive and dominated by matrix-multiplication costs. 

To address both issues, we draw on classical partition-of-unity (PoU) methods and on the more recent finite-basis PINNs (FBPINNs)~\cite{moseley2023finite-621} to represent efficiently the multi-modal displacement response to dynamic loading. The displacement is therefore represented as the sum of a global network $\widehat{\bu}_{\mathrm{G}}(\mathbf{x})$ and a partition of unity of small local networks (tiles):
\begin{equation}
\label{eqn:u_pou}
\widehat{\bu}(\mathbf{x})=\widehat{\bu}_{\mathrm{G}}(\mathbf{x})+\sum_{\ell=1}^{N_{\mathrm{tiles}}}w_\ell(\mathbf{x})\,\mathcal{N}_\ell\big(\mathbf{x}_{\mathrm{loc},\ell}\big)
\end{equation}
where $N_{\mathrm{tiles}}$ is the number of tiles, $w_\ell(\mathbf{x})$ is the weight of tile $\ell$ and $\mathcal{N}_\ell\big(\mathbf{x}_{\mathrm{loc},\ell}\big)$ is the output of the tile network in its local coordinates $\mathbf{x}_{\mathrm{loc},\ell}$. This representation reduces the cost of training: it avoids the severe overparameterisation of previous approaches~\cite{Manav2024, Plunge2026, Plunge2026b} and allows each local tile to learn the high-frequency content quickly, since smaller networks need fewer parameter updates to represent it and each iteration is cheaper.

\paragraph{Global network.} 
In our tests, the optimisation converged significantly faster with the global network than without it. We hypothesise that the global network accelerates the convergence by coupling the tile-wise updates through a shared displacement field, allowing each update to account for the displacement contribution outside its local partition-of-unity support.

The global network $\widehat{\bu}_{\mathrm{G}}$ is a ReZero ResNet~\cite{Bachlechner2020} with an RFF embedding~\cite{Tancik2020} of the coordinates,
\begin{equation}
\label{eqn:rff}
\mathbf{z}(\mathbf{x})=\left[\cos(\mathbf{G}(\mathbf{x}-\bar{\mathbf{x}})),\ \sin(\mathbf{G}(\mathbf{x}-\bar{\mathbf{x}}))\right]^{T}\in\R^{2N_{\mathrm{RFF}}},
\qquad
\mathbf{G}_{j}=\frac{2\pi}{\Lambda_j}\,\hat{\mathbf{n}}_j\ \text{(fixed)},
\end{equation}
with $\bar{\mathbf{x}}$ the mean of the network points, unit directions $\hat{\mathbf{n}}_j$ drawn uniformly at random and wavelengths $\Lambda_j$ log-spaced over a physical band $[\Lambda_{\min},\Lambda_{\max}]$. The results in this work use $N_{\mathrm{RFF}}=256$ features; the wavelengths are chosen per specimen (see Tables~\ref{tab:branching_material}, \ref{tab:kalthoff_material} and \ref{tab:cyl_material} below for the respective systems), with $\Lambda_{\min}$ close to $l_0/2$ and $\Lambda_{\max}$ of the order of the specimen size.
The embedding is followed by a linear projection layer $\mathbf{S}_0=\mathbf{W}_0\mathbf{z}+\mathbf{b}_0$ that maps the features to the width of the network. The trunk of the network is a ReZero block.

In practice, a single ReZero block of depth 3 and width $n_{\mathrm{w}}=64$ was sufficient to represent the displacement field while giving a significant speed-up of the optimisation; smaller networks reduced this gain and bigger networks saw negligible improvement. The global network $\widehat{\bu}_{\mathrm{G}}$ is thus
\begin{equation}
    \widehat{\bu}_{\mathrm{G}}(\mathbf{x})=\mathbf{W}_{\mathrm{out}}\left[\omega_{\mathrm{net}}\mathbf{S}_{\mathrm{net}}(\mathbf{S}_0(\mathbf{x}))+\mathbf{S}_0(\mathbf{x})\right]+\mathbf{b}_{\mathrm{out}}
    \label{eqn:rezero}
\end{equation}
where $\mathbf{S}_{\mathrm{net}}$ is a three-layer multilayer perceptron (MLP) with the self-scaling activation $\tanh(\omega_{\mathrm{a}}x)$, in which $\omega_{\mathrm{a}}$ is a trainable coefficient. The trainable ReZero coefficient $\omega_{\mathrm{net}}$ is initialised at zero, and the linear output layer $\mathbf{W}_{\mathrm{out}},\mathbf{b}_{\mathrm{out}}$ maps the trunk of width $n_{\mathrm{w}}$ to the two displacement components.

\paragraph{Partition-of-unity tiles.} 
Each PoU tile network evaluates the network points $\mathbf{x}$ in its window in local coordinates $\mathbf{x}_{\mathrm{loc},\ell}$. The tile's centre point is denoted $\mathbf{x}_\ell$. The overlap factor $\eta_{\mathrm{over}}$ relates the window size to the tile spacing: in each direction, a window is $\eta_{\mathrm{over}}$ times as wide as the tile-centre spacing $h_{\mathrm{T}}$ on a uniform grid of tiles, or, on graded meshes, where the tiles differ in size, as wide as the region $h_{\ell,1}\times h_{\ell,2}$ that its tile covers. The local coordinates of tile $\ell$ are thus 
\begin{equation}
    \mathbf{x}_{\mathrm{loc},\ell}=\frac{1}{\eta_{\mathrm{over}}}\mathbf{D}_{\ell}^{-1}(\mathbf{x}-\mathbf{x}_{\ell}),
    \qquad
    \mathbf{D}_{\ell}=
    \begin{cases}
        \tfrac12 h_{\mathrm{T}}\mathbf{I}, & \text{uniform grid},\\
        \tfrac12\operatorname{diag}(h_{\ell,1},h_{\ell,2}), & \text{graded meshes},
    \end{cases}
    \label{eqn:tile_local_coordinates}
\end{equation}

The tile networks are plain MLPs with two hidden layers of 12 neurons and eight fixed RFFs, whose wavelengths are log-spaced over a band from the $\Lambda_{\min}$ of the global network to a few tile spacings. The tile features act on the local coordinates of each window, so where the tiles differ in size, the band holds for the median tile and scales with the size of the others. The input to each tile network is the concatenation of its local coordinates and their RFF projection,
\begin{equation}
    \left[
        \mathbf{x}_{\mathrm{loc},\ell}^{T},\
        \sin(\mathbf{G}_{\mathrm{loc}}\mathbf{x}_{\mathrm{loc},\ell}+\mathbf{b}_{\mathrm{loc}})^{T},\
        \cos(\mathbf{G}_{\mathrm{loc}}\mathbf{x}_{\mathrm{loc},\ell}+\mathbf{b}_{\mathrm{loc}})^{T}
    \right]^{T}\in\R^{18},
    \label{eqn:rff_tile}
\end{equation}
where the frequency matrix $\mathbf{G}_{\mathrm{loc}}$ and phase vector $\mathbf{b}_{\mathrm{loc}}$ are fixed and shared across all tiles. The hidden layers of the networks $\mathcal{N}_\ell$ are initialised with random normal weights and zero biases, and the linear output layer, which maps the MLP to the network output $[u_x,u_y]$, is initialised with zero weights and biases, so that the tiles add nothing to the initial displacement. With these settings, each $\mathcal{N}_\ell$ has 410 parameters.

Borrowing from FBPINNs~\cite{moseley2023finite-621}, each tile network $\mathcal{N}_\ell$ is weighted by a $\cos^2$ window, normalised so that the weights sum to one at every network point, 
\begin{equation}
    \hat{w}_\ell(\mathbf{x})=\prod_{i=1}^{d}\cos^2\!\left(\frac{\pi}{2}\big(\mathbf{x}_{\mathrm{loc},\ell}\big)_i\right),
    \qquad
    w_\ell(\mathbf{x})=\frac{\hat{w}_\ell(\mathbf{x})}{\sum_{k}\hat{w}_k(\mathbf{x})},
    \label{eqn:pou_window}
\end{equation}
with $(\mathbf{x}_{\mathrm{loc},\ell})_i$ the local coordinate in direction $i$, which runs over $[-1,1]$ across the window, and $\hat{w}_\ell=0$ outside it.

\paragraph{Tile layout.}\label{sec:tile_layout} 

The tile size is set by the tile network rather than by the mesh. Each tile has $n_{\theta}$ parameters and is fitted only through the $d$ displacement components at the network points inside its window. A tile therefore needs at least as many degrees of freedom in its window as it has parameters, i.e.,\ at least $n^{*}=n_{\theta}/d$ points ($n^{*}=205$ for the tiles used here, $n_{\theta}=410$, $d=2$; $n^{*}=223$ for the notch-enriched tiles of the Kalthoff--Winkler plate, $n_{\theta}=446$). Every window is sized to hold about $n^{*}$ points. 

The windows are placed by one of three rules, chosen automatically from the arrangement of the network points:
\begin{itemize}
\item \emph{Cartesian grid} for tensor-product meshes (branching plate): windows on a regular grid aligned with the control points.
\item \emph{Polar grid} for ring-shaped meshes (cylinder): the same rule in polar coordinates, with the windows periodic in $\theta$.
\item \emph{Recursive bisection} for graded or locally refined meshes, whose points do not lie on a grid (Kalthoff--Winkler). Starting from all network points, a block of points is split in two at the median of its coordinate along its longest side, so that both halves hold the same number of points. A block is split again as long as its window, the bounding box of its points (widths $h_{\ell,1},h_{\ell,2}$) enlarged by $\eta_{\mathrm{over}}$, holds more than about $\sqrt{2}\,n^{*}$ points, or the block is more than three times as long as it is wide; each final block becomes one tile. Since each split halves the number of points, every window ends up with about $n^{*}$ points, and the tiles are small where the mesh is fine and large where it is coarse.
\end{itemize}

The overlap factor $\eta_{\mathrm{over}}$ then sets the spacing of the tiles, and with it their number. The value $\eta_{\mathrm{over}}=1.5$ used in this paper was selected from preliminary sweeps; its cost and accuracy are documented in Section~\ref{sec:ex_branching_param}.

\paragraph{Geometric discontinuities.}
Following Borden et al.~\cite{Borden2012}, the Kalthoff--Winkler notch is modelled in the geometry rather than seeded in the phase field, so that the notch tip, where the crack initiates, is sharp (Section~\ref{sec:ex_kalthoff}). Borden et al.\ built the notch into their spline meshes as a zero-width cut. The THB meshes used here are built on a single tensor-product patch, which cannot separate the two faces of such a cut, so the notch is instead made by removing elements. A cubic basis function spans four elements, so the removed strip must be at least three elements high so that no basis function reaches across it; the slot is therefore three of the finest elements high (\qty{0.29}{\milli\metre}).

Since a network is a smooth function of its inputs, network points that are close in space receive nearly equal displacements. Across the thin slot this is incorrect, because the two faces must be able to move independently. Following XDEM~\cite{Wang2026}, each notch adds an input that jumps across its faces,
\begin{equation}
\label{eqn:cut_channel}
s(\mathbf{x})=\sin\frac{\vartheta}{2},\qquad \vartheta=\operatorname{atan2}\big((\mathbf{x}-\mathbf{x}_{\mathrm{tip}})\cdot\mathbf{e}_{\perp},\,(\mathbf{x}-\mathbf{x}_{\mathrm{tip}})\cdot\mathbf{e}\big)\in(-\pi,\pi],
\end{equation}
where $\mathbf{x}_{\mathrm{tip}}$ is the notch tip, $\mathbf{e}$ the unit vector along the notch pointing ahead of the tip, and $\mathbf{e}_{\perp}$ its normal. The input $s$ switches from $-1$ to $+1$ across the notch faces and is continuous elsewhere. It is appended to the inputs of the global network, $[\mathbf{z},s,s\mathbf{z}]$, and of the tiles, $[\ldots,s,s\,\mathbf{x}_{\mathrm{loc},\ell}]$, so the networks can represent different displacements on the two faces. The new weights start at zero, so the enrichment does not change the initial network. Cracks that grow during the simulation do not need it: a phase-field crack is a damage band several $l_0$ wide, resolved by many network points, across which the displacement varies continuously.

\paragraph{Output map and boundary conditions.}
The network output is the total displacement at $t_{n+1}$, rather than an increment, multiplied by a displacement scale $u_{\mathrm{s}}$. The scale is fixed for the whole run and set per specimen to the order of magnitude of the expected displacements ($u_{\mathrm{s}}=\qtylist{0.001;0.01;0.1}{\milli\metre}$ for the branching plate, the Kalthoff--Winkler plate and the cylinder, respectively). Fixed boundaries are imposed as in our earlier work~\cite{Plunge2026b}, by multiplying the output by $1-w^{\mathrm{F}}_i$, where the window $w^{\mathrm{F}}_i$ equals one on the boundary on which component $i$ is fixed and decays quadratically to zero within $\delta_0$ of it (Section~\ref{sec:traction_windows}),
\begin{equation}
\label{eqn:dirichlet_map}
u_{\boldsymbol{\theta}_u,i}(\mathbf{x}_a;t_{n+1})=u_{\mathrm{s}}\left[1-w^{\mathrm{F}}_{i}(\mathbf{x}_a)\right]\widehat{u}_{i}(\mathbf{x}_a).
\end{equation}
For the velocity-driven Kalthoff--Winkler plate, the impacted nodes have their displacement component set directly to the prescribed value $\bar{\bu}(t_{n+1})$. This value is the Newmark displacement for the acceleration $(\bar{\mathbf{v}}(t_{n+1})-\bar{\mathbf{v}}(t_n))/\Delta t$, with $\bar{\mathbf{v}}$ the prescribed velocity, and the velocity and acceleration of these nodes follow from the time integrator (\EQS{eqn:predictor}--\eqref{eqn:newmark_updates}). The FEM drives these nodes in the same way. The branching plate and the cylinder are loaded by tractions only, with no prescribed displacements.

\subsubsection{Phase field} \label{sec:c_rbf}

The phase field is represented by Gaussian RBFs, with one centre at each network point $\mathbf{x}_a$,
\begin{equation}
\label{eqn:rbf}
c_{\boldsymbol{\theta}_c}(\mathbf{x})=\sum_{a=1}^{n_b}\theta_{c,a}\,\varphi_a(\mathbf{x}),
\qquad
\varphi_a(\mathbf{x})=\exp\!\left[-\frac{\lVert\mathbf{x}-\mathbf{x}_a\rVert^{2}}{2r_a^{2}}\right],
\end{equation}
with widths $r_a=s_{\mathrm{RBF}}h_a$ and $s_{\mathrm{RBF}}=0.5$ (\TAB{tab:solver_params}), as in our earlier work~\cite{Plunge2026b}. Here $h_a$ is the local point spacing, estimated from the density of network points among the 12 nearest neighbours of $\mathbf{x}_a$. For computational efficiency, the span of each kernel is cut off at $6r_a$, where it has decayed to $1.5\times10^{-8}$. Unlike in our earlier work, the centres and widths are fixed, so the field is linear in the weights $\theta_{c,a}$, the entries of $\boldsymbol{\theta}_c$. At the network points
\begin{equation}
\label{eqn:rbf_nodal}
\mathbf{c}=\boldsymbol{\Phi}\boldsymbol{\theta}_c,
\qquad
\Phi_{ab}=\varphi_b(\mathbf{x}_a),
\end{equation}
with $\boldsymbol{\Phi}$ square and invertible, though not symmetric, since the widths differ. As the energy depends only on the nodal values $\mathbf{c}$, the weights and the nodal values are interchangeable, and the kernel width affects only the conditioning of $\boldsymbol{\Phi}$, not the solution. This allows the phase field to be obtained by a direct solve rather than by training (Section~\ref{sec:c_solve}); the phase-field step is then close to a linear solve for the nodal values. The RBF form is nevertheless kept, so that both fields remain learned parameterisations within one DEM framework, with the exact solve taking the place of training for the block that is linear in its parameters.

\subsection{Solution strategy} \label{sec:solution_strategy}

Each time step is solved by alternating between the two fields. In each round $j=1,2,\ldots$ the displacement network is trained with the phase field held fixed, and the phase field is then solved for with the displacement held fixed,
\begin{equation}
\label{eqn:staggered}
\boldsymbol{\theta}_u^{(j)}=\arg\min_{\boldsymbol{\theta}_u}\Pi_{n+1}\big(\bU(\boldsymbol{\theta}_u),\mathbf{c}^{(j-1)}\big),
\qquad
\boldsymbol{\theta}_c^{(j)}=\arg\min_{\boldsymbol{\theta}_c}\Pi_{n+1}\big(\bU^{(j)},\mathbf{c}(\boldsymbol{\theta}_c)\big),
\end{equation}
until the coupled convergence criterion of Section~\ref{sec:residual_gate} is met. The displacement is updated first, so that the phase field is driven by the current wave state. Both fields start each step from the solution of the previous step. At the first step the global network starts from its random initialisation and the tiles from zero output, and no pretraining is used. The displacement block is solved by ENGD (Section~\ref{sec:engd}) and the phase-field block directly (Section~\ref{sec:c_solve}). Algorithm~\ref{alg:dem_dynamic} summarises one time step: the generalised-$\alpha$ predictor, the alternating blocks with the coupled convergence criterion of Section~\ref{sec:residual_gate}, and the generalised-$\alpha$ update, which commits the converged phase field. Each $\bu$ block and $c$ block in the algorithm is one training block of \FIG{fig:method_diagram}, repeated until its own stopping criterion holds; the algorithm adds the alternation between the two blocks and the time stepping around them.

\begin{algorithm2e}[htbp!]
\caption{Time-stepping DEM for dynamic phase-field fracture.}
\label{alg:dem_dynamic}
\SetAlgoLined
\KwIn{$\bU_0,\mathbf{V}_0,\mathbf{A}_0$, initial phase field $c_0$, $\Delta t$, number of steps $N_{\mathrm{steps}}=T/\Delta t$, $\rho_\infty$}
compute $\alpha_m,\alpha_f,\beta,\gamma$ \EQ{eqn:genalpha_params} and $\chi_{\mathrm{eff}}$ \EQ{eqn:chi_eff}\;
\For{$n=0,1,\ldots,N_{\mathrm{steps}}-1$}{
  predictor $\tbU_{n+1}$ \EQ{eqn:predictor}; effective load $\mathbf{F}^{\mathrm{eff}}_{n+1}$ \EQ{eqn:chi_eff}; prescribed $\bar{\bu}(t_{n+1})$ on the driven nodes\;
  reference residuals $\mathbf{R}_{u,0},\mathbf{R}_{c,0}$ at $(\tbU_{n+1},\mathbf{c}_n)$; warm start $\boldsymbol{\theta}_u,\boldsymbol{\theta}_c$ from step $n$\;
  \For{$j=1,2,\ldots,40$}{
    $\bu$ block: ENGD on $\Pi_{n+1}(\cdot,\mathbf{c}^{(j-1)})$ until \EQ{eqn:engd_stop} or the residual target\;
    \lIf{\EQ{eqn:residual_gate} holds}{break}
    \lIf{$\lVert\mathbf{R}_c\rVert/\lVert\mathbf{R}_{c,0}\rVert>0.1\,\mathrm{tol}_R$}{$c$ block: semismooth Newton on \EQ{eqn:c_normal_eq} at $\bU^{(j)}$; $\Delta\boldsymbol{\theta}_c=\boldsymbol{\Phi}^{-1}\Delta\mathbf{c}$}
    \lIf{\EQ{eqn:residual_gate} holds, or $\lVert\mathbf{R}_u\rVert/\lVert\mathbf{R}_{u,0}\rVert\le\mathrm{tol}_R$ and $\max\lvert\Delta c\rvert\le\mathrm{tol}_{\Delta c}$, or the residual ratios have not changed for two rounds}{break}
  }
  update $\mathbf{A}_{n+1},\mathbf{V}_{n+1},\mathbf{q}_{n+1}$ \EQ{eqn:state_update}; $c_{n}\leftarrow c_{n+1}$\;
}
\end{algorithm2e}

\subsubsection{Displacement block: energy natural gradient descent} \label{sec:engd}

Any optimisation error in the displacement is amplified in the acceleration, $\mathbf{A}_{n+1}=(\bU_{n+1}-\tbU_{n+1})/(\beta\Delta t^{2})$, so each step needs an accurate solve, which first-order optimisers such as the RPROP used in our earlier work~\cite{Plunge2026b} do not provide. The displacement block is therefore solved by the ENGD method of Müller and Zeinhofer~\cite{Muller2023}, a damped Gauss--Newton method with the Hessian of the physical energy as metric. With $\mathbf{J}_{\boldsymbol{\theta}}=\partial\bU/\partial\boldsymbol{\theta}_u$ the Jacobian of the network, $\mathbf{R}_u=\partial\Pi_{n+1}/\partial\bU$ the displacement residual and $\mathbf{H}=\partial^{2}\Pi_{n+1}/\partial\bU^{2}$ the tangent stiffness plus inertia, each iteration $k$ solves
\begin{equation}
\label{eqn:engd_system}
\left(\mathbf{J}_{\boldsymbol{\theta}}^{T}\mathbf{H}\mathbf{J}_{\boldsymbol{\theta}}+\zeta_k\mathbf{I}\right)\mathbf{p}_k=-\mathbf{J}_{\boldsymbol{\theta}}^{T}\mathbf{R}_u,
\qquad
\boldsymbol{\theta}_u\leftarrow\boldsymbol{\theta}_u+\tau_k\mathbf{p}_k,
\end{equation}
for the update direction $\mathbf{p}_k$ of the network parameters, where $\zeta_k$ is a damping parameter, adapted as described below, and the step length $\tau_k$ is found by a backtracking line search on the energy. In effect, each iteration projects the Newton step of the FEM onto the directions that the network can represent.

\paragraph{Solving the ENGD system.} The system \EQ{eqn:engd_system} has as many unknowns as the network has parameters, so its matrix is never formed explicitly. It is solved by the conjugate gradient (CG) method, in which each matrix--vector product costs one forward and one backward pass through the network and one product with $\mathbf{H}$. The preconditioner follows the structure of the network: K-FAC~\cite{Martens2015} for the global network, and the exact Gauss--Newton block of each tile, which is small and local and can be factorised directly. The couplings between the global network and the tiles, and between overlapping tiles, are left to the CG. The preconditioner makes the CG about five times faster. The CG is stopped on an estimate of the energy error, which is the quantity that the minimisation controls, and its tolerance is tightened as the outer iterations converge.

\paragraph{Damping and stopping.} The damping $\zeta_k$ is adapted in the Levenberg--Marquardt manner: it is decreased after a successful step and increased after a backtracked one. The block stops in one of three cases: when the predicted energy decrease $\Delta\Pi_k$ has fallen below a fraction $\mathrm{tol}_{E}$ of $\Delta\Pi_{\mathrm{ref}}$, its value at the first iteration of the block,
\begin{equation}
\label{eqn:engd_stop}
\Delta\Pi_k=-(\mathbf{J}_{\boldsymbol{\theta}}^{T}\mathbf{R}_u)^{T}\mathbf{p}_k\le\mathrm{tol}_{E}\,\Delta\Pi_{\mathrm{ref}},
\qquad \mathrm{tol}_{E}=10^{-6},
\end{equation}
when the displacement residual already meets the coupled convergence criterion, or after 40 iterations; in the last case, the coupled criterion decides whether the step is accepted. At the first time step, where $\Delta\Pi_{\mathrm{ref}}$ mostly measures the removal of the random initial output, an absolute threshold replaces the relative one.

\subsubsection{Phase-field block: exact solve for the RBF weights} \label{sec:c_solve}

With the displacement fixed, the driving energy $\mathcal{H}_{eg}=\psi^{+}(\eps(\bU^{(j)}))_{eg}$ at each quadrature point is known, and the incremental energy is quadratic in the phase field. The subproblem is nevertheless constrained: the phase field must stay within $[0,1]$ and must not heal, $c\le c_n$. Since $\boldsymbol{\Phi}$ in \EQ{eqn:rbf_nodal} is invertible, minimising over the RBF weights is the same as minimising over the nodal values $\mathbf{c}$ and mapping back, $\boldsymbol{\theta}_c=\boldsymbol{\Phi}^{-1}\mathbf{c}$. The phase field is therefore obtained directly as the minimiser of the subproblem, without iterative training. The stationarity condition is
\begin{equation}
\label{eqn:c_normal_eq}
\left(\mathbf{K}_c+\mathbf{K}_{\mathcal{S}}\right)\mathbf{c}=\mathbf{f}_c+\mathbf{f}_{\mathcal{S}},
\end{equation}
with
\begin{equation}
\label{eqn:c_matrices}
\mathbf{K}_c=\assem_{e}\sum_{g}\left[\left(2\mathcal{H}_{eg}+\frac{\Gc}{l_0}\right)\mathbf{N}_{eg}^{T}\mathbf{N}_{eg}+\Gc l_0\,\mathbf{B}_{eg}^{T}\mathbf{B}_{eg}\right]w_g\lvert\det\mathbf{J}_{eg}\rvert,
\qquad
\mathbf{f}_c=\assem_{e}\sum_{g}\frac{\Gc}{l_0}\mathbf{N}_{eg}^{T}w_g\lvert\det\mathbf{J}_{eg}\rvert,
\end{equation}
and $\mathbf{K}_{\mathcal{S}},\mathbf{f}_{\mathcal{S}}$ the terms that enforce these constraints. Here $\mathbf{N}_{eg}$ and $\mathbf{B}_{eg}$ hold the basis functions and their gradients at quadrature point $g$ of element $e$, and $\assem_e$ denotes assembly over the elements. Both constraints are imposed by the penalty of \EQ{eqn:irr_penalty}, which acts only where a bound is violated, i.e.,\ on the active set $\mathcal{S}$ of nodes where the phase field would heal and of quadrature points where it would leave $[0,1]$.

Because the active set depends on $\mathbf{c}$, \EQ{eqn:c_normal_eq} is solved by a semismooth Newton (active-set) iteration, which updates the active set and solves the resulting linear system in turn. Each Newton system is solved on the GPU by Jacobi-preconditioned CG, and each nodal update is mapped to the weights by solving $\boldsymbol{\Phi}\,\Delta\boldsymbol{\theta}_c=\Delta\mathbf{c}$, also on the GPU, with the biconjugate gradient stabilised (BiCGSTAB) method. The phase-field step thus reduces to linear solves for the nodal values; the RBF form adds only this second, well-conditioned solve per update. The solve is kept on the GPU alongside the networks: on the CPU, a sparse direct solve made the phase-field step about five times slower, largely due to data transfer between the devices. The solve stops when the gradient has fallen to $10^{-7}$ of its initial value. If this tolerance is not reached, the best iterate is kept, and the coupled convergence criterion of Section~\ref{sec:residual_gate} decides whether another round is needed.

\subsubsection{Coupled convergence: residual criterion} \label{sec:residual_gate}

Following Borden et al.~\cite{Borden2012}, a step is accepted when the residuals of both fields have decreased to a fraction $\mathrm{tol}_{R}$ of their values at the predictor,
\begin{equation}
\label{eqn:residual_gate}
\max\left(\frac{\lVert\mathbf{R}_u^{(j)}\rVert_2}{\lVert\mathbf{R}_{u,0}\rVert_2},\ \frac{\lVert\mathbf{R}_c^{(j)}\rVert_2}{\lVert\mathbf{R}_{c,0}\rVert_2}\right)\le\mathrm{tol}_{R}=10^{-4},
\qquad
\mathbf{R}_u=\frac{\partial\Pi_{n+1}}{\partial\bU},\quad
\mathbf{R}_c=\frac{\partial\Pi_{n+1}}{\partial\mathbf{c}},
\end{equation}
with $\mathbf{R}_{u,0},\mathbf{R}_{c,0}$ evaluated at $(\tbU_{n+1},\mathbf{c}_n)$. Each field is normalised by its own reference, so the criterion does not depend on their relative scales. The check is made after every block, so a step can end after a displacement block, and the phase-field block is skipped when its residual is already well below the tolerance. A round also ends the step when the displacement test passes and the phase field has changed by at most $10^{-3}$ over the round; this is needed before damage initiates, when the phase-field reference residual is close to zero and its test cannot pass. Typically 2--3 rounds are needed, with a cap of 40. Since a round is a deterministic map of the state, the rounds also stop when both residual ratios have changed by a relative amount of less than $10^{-6}$ in two consecutive rounds, as every later round would repeat them; the step then ends unconverged, as at the cap. The FEM reference uses the same criterion on its displacement residual, with the phase field solved to Newton tolerance in each round, so both methods use the same displacement test. The energy-based criterion of Ambati et al.~\cite{Ambati2015a}, used in our earlier work~\cite{Plunge2026b}, was about an order of magnitude less accurate in our tests.

\subsection{Loading by tractions: boundary windows} \label{sec:traction_windows}

Applied tractions are spread over a thin band next to the loaded boundary and enter only through the external work in \EQ{eqn:incremental_potential}. Each loaded segment $m$ has a window
\begin{equation}
\label{eqn:window}
w_m(\mathbf{x})=\left\langle1-\frac{\delta_m(\mathbf{x})}{\delta_0}\right\rangle_{+}^{2},
\end{equation}
where $\delta_m(\mathbf{x})$ is the distance to the segment and $\delta_0$ the decay length. Window values below $0.5$ are set to zero, so the load acts within $0.29\,\delta_0$ of the boundary. The fixed-boundary window $w^{\mathrm{F}}_i$ of \EQ{eqn:dirichlet_map}, used on the symmetry edge of the Kalthoff--Winkler plate, has the same form, as in our earlier work~\cite{Plunge2026b}, with $\delta_0=\qty{0.05}{\milli\metre}$ and without the cut-off, and acts on $u_y$ only. Each traction is thus applied as a body-force density concentrated in a thin band next to the loaded boundary, a regularisation of the boundary traction rather than a physical body force; it acts in the load direction $\hat{\mathbf{e}}_m$ and is scaled so that its integral equals the prescribed force $\bar F_m$ times the load factor $\xi(t)$:
\begin{equation}
\label{eqn:nodal_force}
\mathbf{F}_{a}(t)=\xi(t)\sum_{m}\frac{\bar F_m}{\int_{\Omega}w_{m}\dV}\int_{\Omega}N_a\,w_{m}\dV\;\hat{\mathbf{e}}_m,
\qquad
\mathcal{W}^{\mathrm{ext}}\approx\bU^{T}\mathbf{F}(t).
\end{equation}
The branching plate is loaded by a step, $\xi=1$ for $t>0$, on its top and bottom edges ($\bar F_m=\bar h\times\qty{100}{\milli\metre}$ with $\bar h=1$ or \qty{2.3}{\mega\pascal}, $\delta_0=\qty{0.2}{\milli\metre}$). The cylinder is loaded on its inner surface by a full-circle window in the outward radial direction, with $\xi(t)=\exp(-t/t_d)$ and $\bar F_m=2\pi R_{\mathrm{in}}p_0$ (Section~\ref{sec:ex_cylinder}); there the resultant vanishes, which is why the scaling uses the integral of the window rather than the resultant. The Kalthoff--Winkler plate is loaded by a prescribed velocity instead (Section~\ref{sec:u_net}).

\section{Numerical results} \label{sec:num_results}

The three benchmarks outlined in the introduction are considered in turn: the crack-branching plate (Section~\ref{sec:ex_branching}), the Kalthoff--Winkler plate on a locally refined mesh (Section~\ref{sec:ex_kalthoff}) and the thick cylinder (Section~\ref{sec:ex_cylinder}). The DEM predictions are compared with in-house FEM reference solutions that use the same spline space, quadrature, consistent mass matrix, time step and generalised-$\alpha$ integrator ($\rho_\infty=0.5$). The comparison covers the energy evolution, the crack paths and speeds, and the stress fields; for the first two benchmarks the results are also compared with those of Borden et al.~\cite{Borden2012}. Settings common to all DEM simulations are summarised in \TAB{tab:solver_params}; the geometry, material parameters and loading of each specimen are given in their corresponding subsections.

The FEM reference solutions are obtained with a staggered scheme, in which the displacement and phase-field problems are each solved by Newton's method to a tolerance of $10^{-6}$ and coupled by the same residual criterion as the DEM (Section~\ref{sec:residual_gate}). The linear systems are solved with the MUMPS sparse direct solver through PETSc. Irreversibility is enforced by a history field for the reproduction of Borden et al.\ and by the nodal penalty \EQ{eqn:irr_penalty} in every FEM--DEM comparison, so that both methods solve the same problem.

The FEM computations were performed on 20 cores of a dual-socket AMD EPYC 7742 node, whereas each DEM simulation ran on a single NVIDIA A100 \qty{40}{\giga\byte} GPU. Because the two methods ran on different hardware, the reported wall-clock times are computational costs on the stated hardware rather than a hardware-normalised comparison. Per time step, the DEM performs more floating-point operations than the FEM, but almost all of them are dense network evaluations and matrix--vector products, which GPUs execute efficiently, whereas the sparse direct factorisations of the FEM are much harder to accelerate in this way. The wall-clock times therefore reflect how well each method suits the hardware rather than the amount of computation.

All specimens are analysed in two dimensions under plane-strain conditions. Each benchmark uses a constant time step, the same for the FEM and the DEM. The DEM simulations use a single random seed, except for the branching plate at \qty{1}{\mega\pascal} on the fine mesh, which is run with five seeds to assess sensitivity to the network initialisation (Section~\ref{sec:ex_seed_invariance}).

The code, inputs, meshes and post-processed data used to generate the FEM and DEM results, together with the scripts that produce the figures, are archived on Zenodo~\cite{Plunge2026code}.

\begin{table}[htbp!]
\centering
\caption{Solver and representation parameters common to all DEM simulations in this section; specimen-dependent values (wavelength bands, output scale) are in the specimen tables. Full settings are in the input files of the code repository.}
\label{tab:solver_params}\label{tab:common_settings}
\small
\begin{tabular}{lll}
\toprule
\textbf{Category} & \textbf{Parameter} & \textbf{Value}\\
\midrule
Time integration & Generalised-$\alpha$, spectral radius $\rho_\infty$ & $0.5$\\
\midrule
\multirow{4}{*}{Global displacement net} & Residual blocks / layers per block / width & $1$ / $3$ / $64$\\
 & Activation & $\tanh(\omega_{\mathrm{a}}x)$, trainable $\omega_{\mathrm{a}}$\\
 & Initialisation & Xavier normal, ReZero gate $\omega_{\mathrm{net}}=0$\\
 & Fourier features $N_{\mathrm{RFF}}$ & $256$\\
\midrule
\multirow{3}{*}{PoU tiles} & Window / overlap & $\cos^2$ / $1.5$\\
 & Tile net / Fourier features & $2\times12$ MLP / $8$\\
 & Parameters per tile $n_{\theta}$ & $410$ ($446$ with the notch enrichment)\\
\midrule
\multirow{2}{*}{Phase-field RBF} & Width coefficient $s_{\mathrm{RBF}}$ & $0.5$\\
 & Nearest neighbours / truncation & $12$ / $6r_a$\\
\midrule
\multirow{6}{*}{ENGD ($\bu$ block)} & Initial damping $\zeta_0$ & $10^{-3}$\\
 & Relative energy tolerance & $10^{-6}$\\
 & Max.\ outer iterations & $40$\\
 & CG max.\ iterations & $400$\\
 & CG relative tolerance & $\sqrt{\Delta\Pi_{k-1}/\Delta\Pi_{\mathrm{ref}}}$, limited to $[10^{-10},0.5]$\\
 & Preconditioner & K-FAC + exact tile blocks\\
\midrule
\multirow{4}{*}{$c$ block} & Max.\ Newton iterations & $30$\\
 & Gradient tolerance (rel.\ / abs.) & $10^{-7}$ / $10^{-10}$\\
 & Step tolerance & $10^{-6}$\\
 & Linear solver & Jacobi-preconditioned CG (sparse direct fallback)\\
\midrule
\multirow{5}{*}{Coupling} & Order & displacement first, cyclic\\
 & Residual tolerance $\mathrm{tol}_R$ & $10^{-4}$\\
 & Phase-field change tolerance $\mathrm{tol}_{\Delta c}$ & $10^{-3}$\\
 & Irreversibility & nodal penalty, $\mathrm{tol}_{\mathrm{irr}}=10^{-3}$\\
 & Max.\ rounds $N_{\max}$ & $40$\\
\bottomrule
\end{tabular}
\end{table}

\subsection{Post-processing} \label{sec:postprocessing}

\paragraph{Energies.} The kinetic, elastic and fracture energies of \EQ{eqn:kinetic_energy} and \EQ{eqn:continuum_potential} are reported at every time step,
\begin{equation}
\label{eqn:energies}
\mathcal{K}_n=\tfrac12\mathbf{V}_n^{T}\bM\mathbf{V}_n,\qquad
\Psi^{\mathrm{e}}_n,\ \Psi^{\mathrm{f}}_n\ \text{from \EQ{eqn:continuum_potential}}.
\end{equation}
As in Borden et al.~\cite{Borden2012}, the dissipated energy is $\Psi^{\mathrm{f}}_n-\Psi^{\mathrm{f}}_0$, so that the initial crack is not counted. DEM--FEM differences are given as a percentage of the peak FEM value of each energy.

\paragraph{Stress fields.} The branching and Kalthoff--Winkler field plots show the hydrostatic stress $\sigma_h=\tfrac13\operatorname{tr}\boldsymbol{\sigma}$, computed from the degraded stress of the spectral split and including the out-of-plane component $\sigma_{33}$ under plane strain. For the cylinder the plots show the hoop stress $\sigma_{\theta\theta}$, the circumferential tension that opens the radial cracks, computed from the displacement in polar coordinates with the same spectral split. Material with $c<0.05$ is left out of the plots, so that the cracks appear as voids. The branching and Kalthoff--Winkler plates are symmetric about $y=0$, so their field plots show the FEM in the upper half of each panel and the DEM in the lower half (mirrored for the Kalthoff--Winkler plate, of which only the upper half is modelled), divided by a dashed line; differences between the two solvers appear as an asymmetry about this line.

\paragraph{Crack tip and speed.} Following Borden et al.~\cite{Borden2012}, the crack tip is the farthest point of the $c=0.25$ contour along each branch (for the Kalthoff--Winkler plate, the contour point farthest from the notch tip), and the tip speed is reported relative to the Rayleigh wave speed $v_R$, the root of the Rayleigh equation
\begin{equation}
\label{eqn:rayleigh}
\Big(2-\frac{v_R^2}{v_s^2}\Big)^2=4\sqrt{1-\frac{v_R^2}{v_s^2}}\,\sqrt{1-\frac{v_R^2}{v_p^2}},\qquad v_s=\sqrt{\mu/\rho},\quad v_p=\sqrt{(\lambda+2\mu)/\rho},
\end{equation}
where $v_s$ and $v_p$ are the shear and pressure wave speeds, \qtylist{2333;3810}{\metre\per\second} for the branching plate and \qtylist{3022;5654}{\metre\per\second} for the maraging steel of the Kalthoff--Winkler plate. It gives $v_R=\qty{2125}{\metre\per\second}$ for the branching plate, as in Borden et al.~\cite{Borden2012}, and \qty{2803}{\metre\per\second} for the Kalthoff--Winkler plate.
For the branching plate the speed is the forward difference of the tip position over \qty{0.9}{\micro\second}. For the Kalthoff--Winkler plate it is the rate of change of the crack path length, smoothed over about \qty{2}{\micro\second}, which follows the curved crack path. FEM and DEM are post-processed identically.

\paragraph{Cost.} The reported wall-clock times cover the whole run, including output. Both solvers hand their outputs to background writer threads, so writing the files does not add to the step time. For the DEM, the time per step is the training time of the step, excluding the work between steps (diagnostics and preparing the outputs for the writers), which takes at most a few seconds; for the FEM, it is the time of the whole step, which includes that preparation.

\subsection{Dynamic crack branching} \label{sec:ex_branching}

The crack-branching plate of Borden et al.~\cite{Borden2012} is a standard benchmark for dynamic phase-field fracture: a single crack accelerates under a step traction and branches. The published energies and crack patterns allow a direct comparison. The example also tests traction loading and long runs in which stress waves reflect repeatedly from the boundaries. A second, higher load adds multiple branching, complete separation and the flight of the resulting fragments.

\begin{figure}[htbp!]
    \centering
    \setlength{\tabcolsep}{7pt}
    \begin{tabular}{>{\centering\arraybackslash}m{0.415\textwidth}
                    >{\centering\arraybackslash}m{0.285\textwidth}
                    >{\centering\arraybackslash}m{0.21\textwidth}}
        \subfloat[\label{fig:bc_geometry:a}]{
            \includegraphics[width=0.41\textwidth]{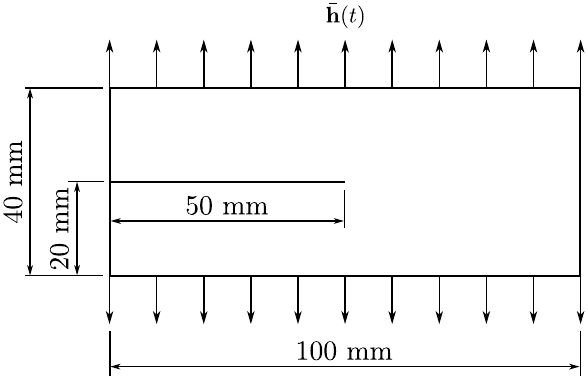}} &
        \subfloat[\label{fig:bc_geometry:b}]{
            \includegraphics[width=0.28\textwidth]{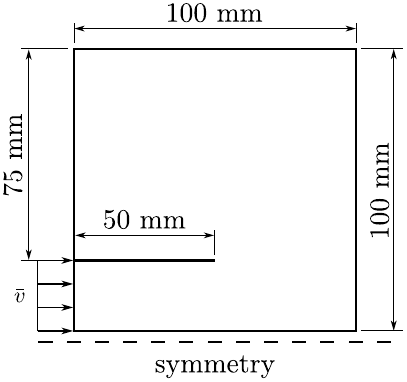}} &
        \subfloat[\label{fig:bc_geometry:c}]{
            \includegraphics[width=0.205\textwidth]{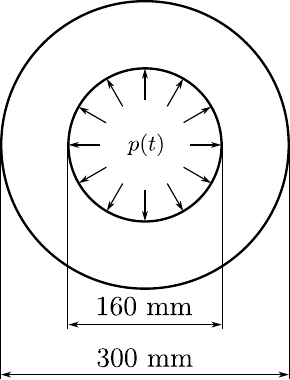}}
    \end{tabular}
    \caption[]{Geometry and boundary conditions for the dynamic examples:
    \subref{fig:bc_geometry:a} branching plate under a step traction on the top and bottom edges,
    \subref{fig:bc_geometry:b} Kalthoff--Winkler plate (upper half) under an impact velocity $\bar{v}(t)$, and
    \subref{fig:bc_geometry:c} thick cylinder (plane-strain cross-section) under an internal pressure $p(t)$.}
    \label{fig:bc_geometry}
\end{figure}

A \qtyproduct{100 x 40}{\milli\metre} plate with a \qty{50}{\milli\metre} pre-crack from the left edge at mid-height is loaded by a step traction $\bar h$ on its top and bottom edges. The geometry and boundary conditions are shown in \FIG{fig:bc_geometry:a}, and the material parameters are given in \TAB{tab:branching_material}. No displacements are prescribed: the tractions on the two edges balance, and the plate is held only by its inertia.

The pre-crack is introduced as in Borden et al.~\cite{Borden2012}, by an initial driving field $\mathcal{H}_0=B\,\Gc/(2l_0)\,(1-2\delta/l_0)$ within a distance $\delta\le l_0/2$ of the segment $y=0$, $x\in[0,50]$\,mm, where $B=1/c-1=999$ gives $c=10^{-3}$ on the crack line. A phase-field solve then gives the initial crack, identical for FEM and DEM.

A coarse and a fine mesh are used, matching meshes 1 and 2 of Borden et al. Both are uniform quadratic $C^1$ B-spline meshes with $3\times3$ Gauss points per element. The coarse mesh has $400\times160$ elements of size $h=\qty{0.25}{\milli\metre}$ ($h/l_0=0.5$, about $6.5\times10^{4}$ basis functions), and the fine mesh has $800\times320$ elements of size $h=\qty{0.125}{\milli\metre}$ ($h/l_0=0.25$, about $2.6\times10^{5}$ basis functions). Both use $l_0=\qty{0.5}{\milli\metre}$ and $\Delta t=\qty{0.1}{\micro\second}$. Borden et al.\ halved the time step on the finer mesh; here it is kept at \qty{0.1}{\micro\second}, a value that Borden et al.\ still report as stable, so that the time-integration error stays the same as the mesh is refined. The \qty{1}{\mega\pascal} case is run on both meshes (Section~\ref{sec:ex_branching_1MPa}) and the \qty{2.3}{\mega\pascal} case on the fine mesh only (Section~\ref{sec:ex_branching_2p3MPa}).

\begin{table}[htbp!]
\centering
\caption{Material, loading and DEM parameters of the branching plate.}
\label{tab:branching_material}
\begin{tabular}{llll}
\toprule
\textbf{Parameter} & \textbf{Notation} & \textbf{Value} & \textbf{Unit}\\
\midrule
Young's modulus & $E$ & $32\,000$ & \unit{\mega\pascal}\\
Poisson's ratio & $\nu$ & $0.2$ & --\\
Density & $\rho$ & $2450$ & \unit{\kilo\gram\per\cubic\metre}\\
Critical energy release rate & $\Gc$ & $3\times10^{-3}$ & \unit{\newton\per\milli\metre}\\
Phase-field length scale & $l_0$ & $0.5$ & \unit{\milli\metre}\\
Traction & $\bar h$ & $1$ and $2.3$ & \unit{\mega\pascal}\\
Time step / steps & $\Delta t$ & $0.1$ / 800 (\qty{1}{\mega\pascal}), 1480 (\qty{2.3}{\mega\pascal}) & \unit{\micro\second}\\
\midrule
\multicolumn{4}{l}{\textit{DEM displacement network}}\\
Wavelength band (global net) & $[\Lambda_{\min},\Lambda_{\max}]$ & $[0.25,40]$ & \unit{\milli\metre}\\
Wavelength band (tiles) & & $[0.25,2.5]$ & \unit{\milli\metre}\\
Output scale & $u_{\mathrm{s}}$ & $10^{-3}$ & \unit{\milli\metre}\\
\bottomrule
\end{tabular}
\end{table}

\subsubsection{Load $\bar h=\qty{1}{\mega\pascal}$: comparison with Borden et al.\ and the FEM} \label{sec:ex_branching_1MPa}

At \qty{1}{\mega\pascal} the crack accelerates, branches once, and the two branches run towards the right edge. This case serves three purposes: to verify that the FEM reproduces the results of Borden et al.\ on matching meshes, to assess how the treatment of irreversibility and the mesh size affect the response, and to confirm that the DEM follows the FEM on both meshes.

Each run covers \qty{80}{\micro\second} in 800 steps. On the coarse mesh, the FEM took \qty{10.0}{\hour} with the history field and \qty{13.1}{\hour} with the penalty, and the DEM \qty{1.6}{\hour}, with 2.9 rounds per step on average. On the fine mesh, the FEM took \qty{14.5}{\hour} and \qty{17.9}{\hour}, and the five DEM seeds \qtyrange{4.3}{5.8}{\hour} (mean \num{5.1 +- 0.6}\,\unit{\hour}), with 3.2 rounds per step. No step reached the 40-round cap. Compared with the FEM penalty run, the DEM was $8.2\times$ faster on the coarse mesh and $3.5\times$ faster on the fine mesh on the stated hardware.

\begin{figure}[htbp!]
    \centering
    \captionsetup[subfloat]{farskip=2pt,captionskip=1pt}
    \newcommand{\colhead}[2]{\hspace*{#1}\makebox[2.83in]{\fontsize{9}{11}\selectfont #2}}
    \newcommand{\rowlabel}[2]{\raisebox{#2}{\rotatebox{90}{\fontsize{9}{11}\selectfont #1}}}
    \begin{tabular}{@{}>{\centering\arraybackslash}m{11pt}@{\hspace{3pt}}
                    >{\raggedright\arraybackslash}m{232.3bp}@{\hspace{9pt}}
                    >{\raggedright\arraybackslash}m{211.8bp}@{}}
        & \colhead{0.34in}{Coarse mesh} & \colhead{0.055in}{Fine mesh} \\
        \rowlabel{Elastic energy $\Psi^{\mathrm{e}}$ [J/m]}{12pt} &
        \subfloat[\label{fig:br1_global:a}]{\includegraphics[scale=\figscale]{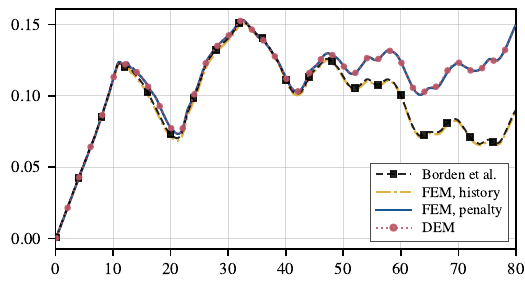}} &
        \subfloat[\label{fig:br1_global:b}]{\includegraphics[scale=\figscale]{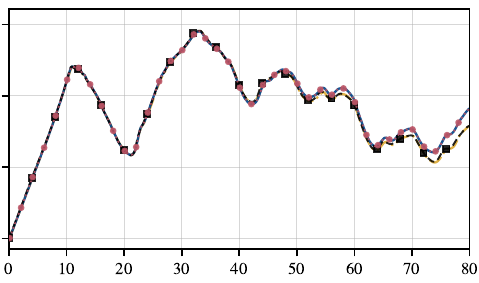}} \\
        \rowlabel{Dissipated energy $\Psi^{\mathrm{f}}$ [J/m]}{12pt} &
        \subfloat[\label{fig:br1_global:c}]{\includegraphics[scale=\figscale]{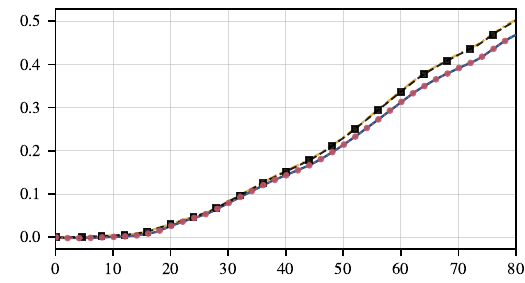}} &
        \subfloat[\label{fig:br1_global:d}]{\includegraphics[scale=\figscale]{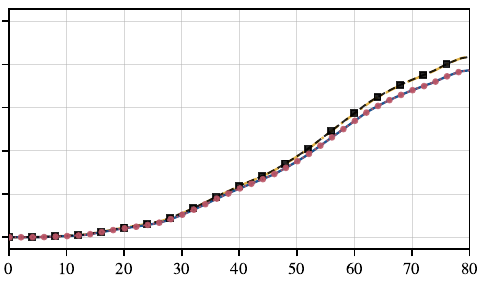}} \\
        \rowlabel{Crack-tip speed [\unit{\metre\per\second}]}{18.5pt} &
        \subfloat[\label{fig:br1_global:e}]{\includegraphics[scale=\figscale]{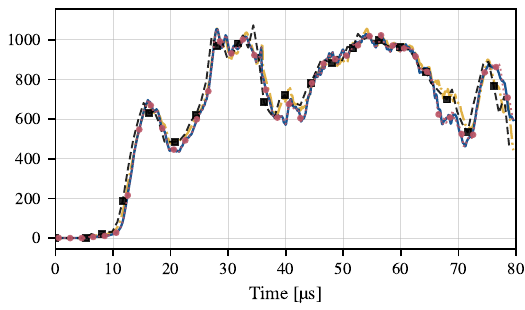}} &
        \subfloat[\label{fig:br1_global:f}]{\includegraphics[scale=\figscale]{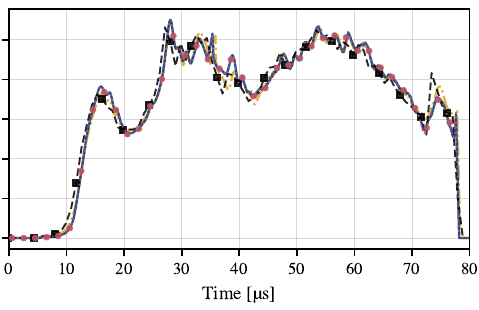}} \\
        &
        \subfloat[\label{fig:br1_global:g}]{\hspace*{0.34in}\includegraphics[width=2.83in]{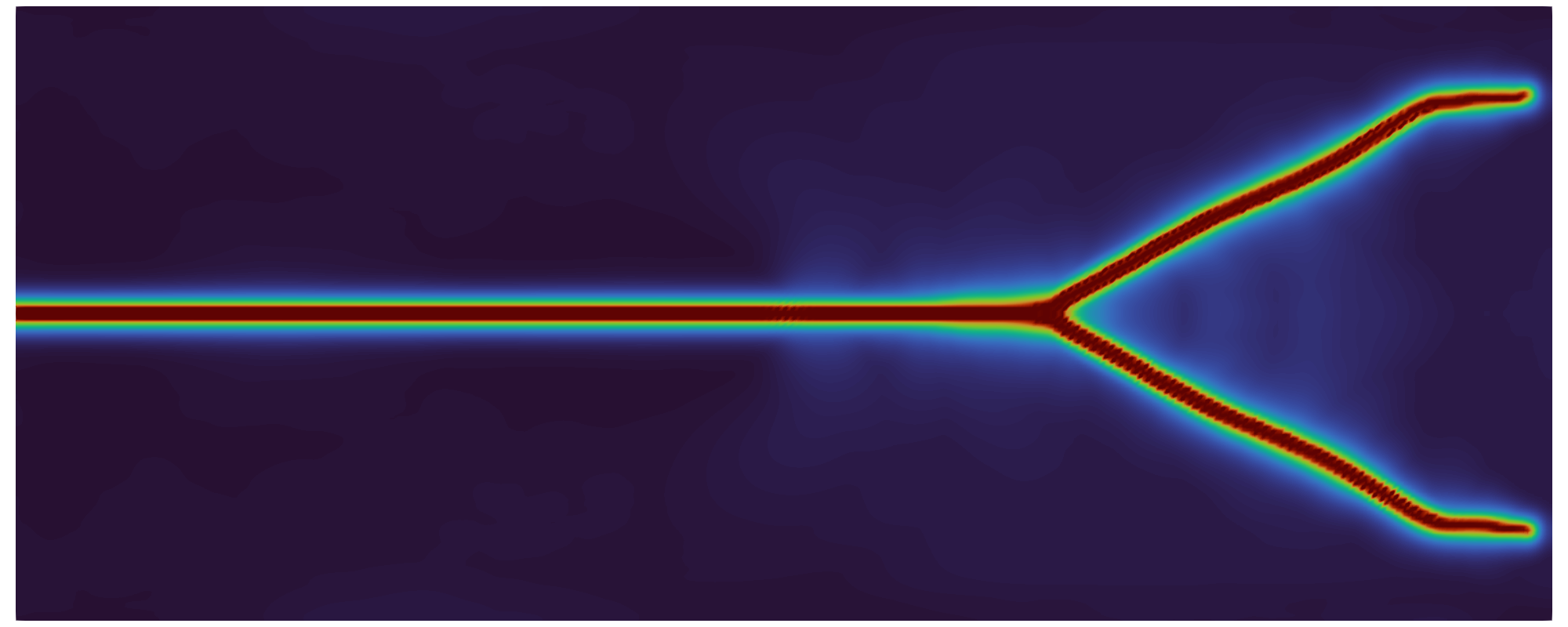}\hspace*{0.055in}} &
        \subfloat[\label{fig:br1_global:h}]{\hspace*{0.055in}\includegraphics[width=2.83in]{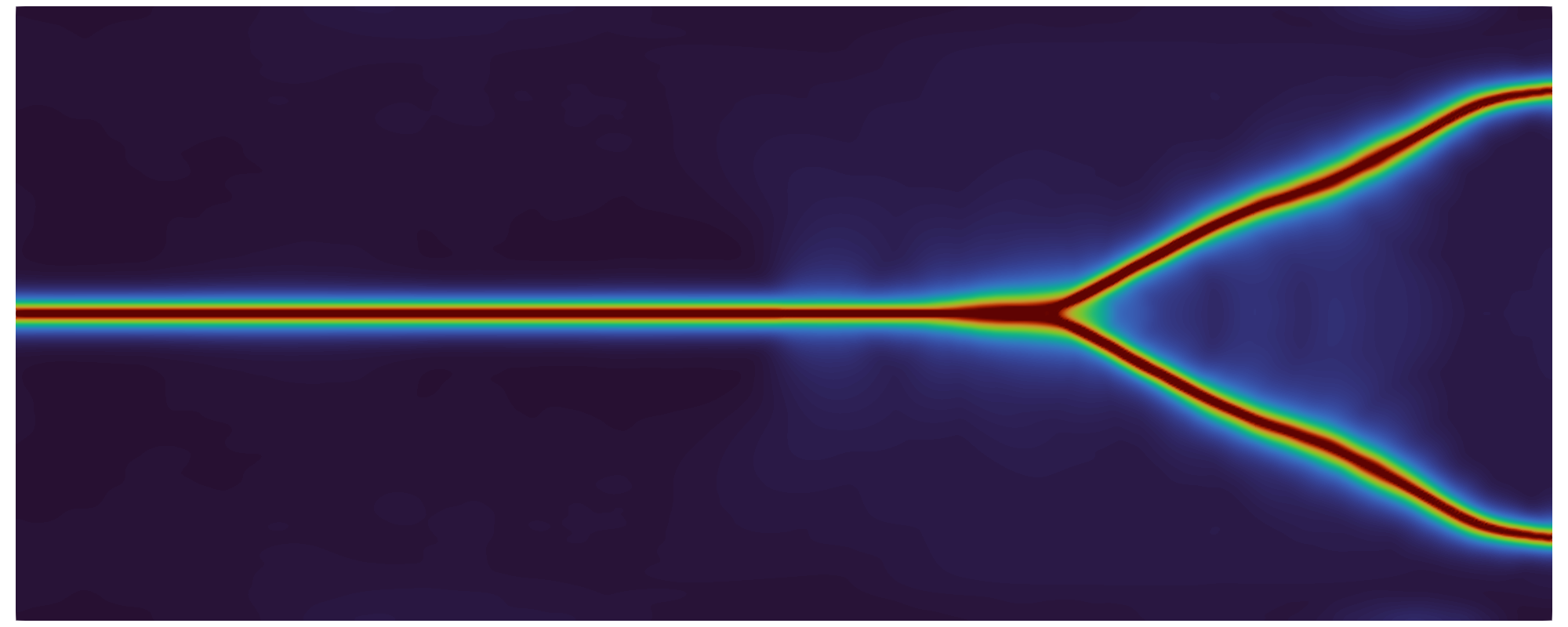}\hspace*{0.055in}} \\
        \multicolumn{3}{c}{\hspace*{36pt}\includegraphics[width=0.3\textwidth]{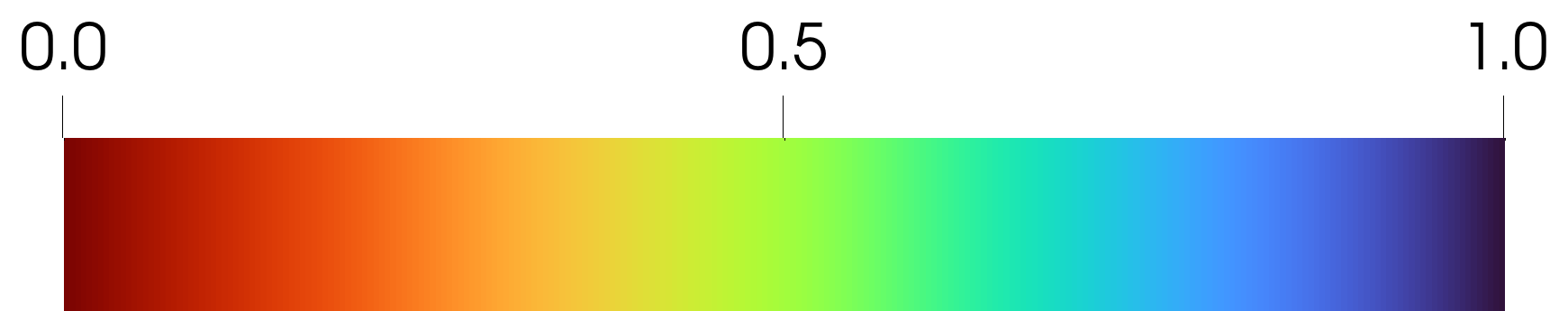}}
    \end{tabular}
    \caption[]{Branching plate, $\bar h=\qty{1}{\mega\pascal}$, on the coarse mesh (left) and the fine mesh (right): \subref{fig:br1_global:a}, \subref{fig:br1_global:b} elastic energy; \subref{fig:br1_global:c}, \subref{fig:br1_global:d} dissipated energy (initial crack not counted); \subref{fig:br1_global:e}, \subref{fig:br1_global:f} speed of the upper crack tip, set to zero once the tip reaches the right edge; \subref{fig:br1_global:g}, \subref{fig:br1_global:h} DEM phase field at $t=\qty{80}{\micro\second}$. Results of Borden et al.~\cite{Borden2012} (digitised, meshes 1 and 2), the FEM with the history field and with the penalty, and the DEM (penalty).}
    \label{fig:br1_global}
\end{figure}

The energies and tip speeds are compared in \FIG{fig:br1_global}. The FEM with the history field reproduces Borden et al.\ closely: over \qtyrange{0}{80}{\micro\second}, the relative $L_2$ difference from their mesh~2 is \qty{0.8}{\percent} in the elastic and \qty{0.3}{\percent} in the dissipated energy on the fine mesh, and that from their mesh~1 is \qty{1.2}{\percent} and \qty{0.5}{\percent} on the coarse mesh. As in Borden et al., the coarse mesh over-predicts the dissipated energy, here by \qty{20}{\percent} at \qty{80}{\micro\second}. The penalty treatment of irreversibility dissipates about \qty{7}{\percent} less energy than the history field on both meshes and retains more elastic energy at late times (0.15 against \qty{0.09}{\joule\per\metre} at \qty{80}{\micro\second} on the coarse mesh). The DEM is compared with the FEM using the same penalty, so that both solve the same problem. The largest DEM--FEM difference, as a percentage of the FEM peak, is \qtylist{0.80;0.13;0.029}{\percent} in the elastic, dissipated and kinetic energy on the coarse mesh, and \qtylist{0.22;0.074;0.0072}{\percent} on the fine mesh: the agreement improves with mesh refinement.

The crack paths agree closely. On the fine mesh the crack branches at \qty{37.6}{\micro\second} at $x=\qty{69.39}{\milli\metre}$ in the DEM, against \qty{37.5}{\micro\second} and $x=\qty{69.31}{\milli\metre}$ in the FEM, and both branches reach the right edge at \qty{78.2}{\micro\second}. The peak tip speed is \qty{1100}{\metre\per\second} ($0.52\,v_R$) on the fine mesh and \qty{1055}{\metre\per\second} ($0.50\,v_R$) on the coarse mesh, the same in the DEM and the FEM.

\subsubsection{Load $\bar h=\qty{2.3}{\mega\pascal}$: multiple branching and fragmentation} \label{sec:ex_branching_2p3MPa}

At \qty{2.3}{\mega\pascal} the crack branches repeatedly, the plate is cut through, and the fragments fly apart. This case tests the DEM through complete separation and free flight of the fragments, during which the kinetic energy grows from about 100 to 1000 times the elastic energy (from $90$ to \qty{148}{\micro\second}). The DEM is compared with the FEM (penalty) on the fine mesh only.

\begin{figure}[htbp!]
    \centering
    \captionsetup[subfloat]{farskip=2pt,captionskip=1pt}
    \begin{tabular}{@{}l@{\hspace{4pt}}l@{}}
        \subfloat[\label{fig:br23_global:a}]{\includegraphics[scale=\figscale]{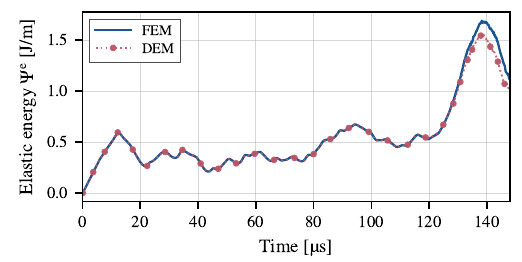}} &
        \subfloat[\label{fig:br23_global:b}]{\includegraphics[scale=\figscale]{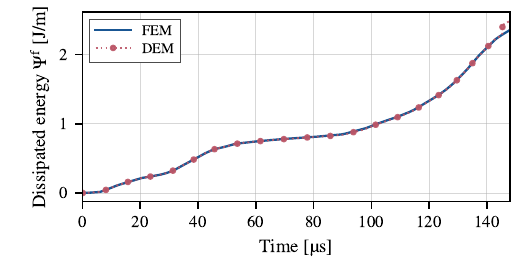}} \\
        \subfloat[\label{fig:br23_global:c}]{\includegraphics[scale=\figscale]{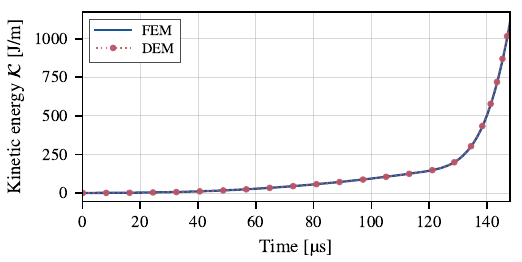}} &
        \subfloat[\label{fig:br23_global:d}\label{fig:br23_cost}]{\includegraphics[scale=\figscale]{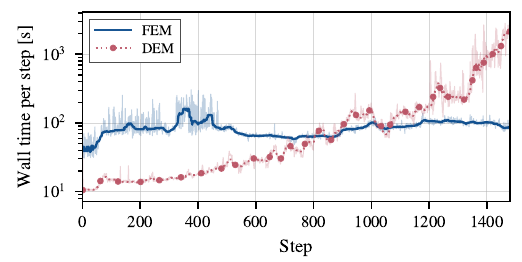}} \\
        \multicolumn{2}{@{}l@{}}{\subfloat[\label{fig:br23_global:e}]{\includegraphics[scale=\figscale]{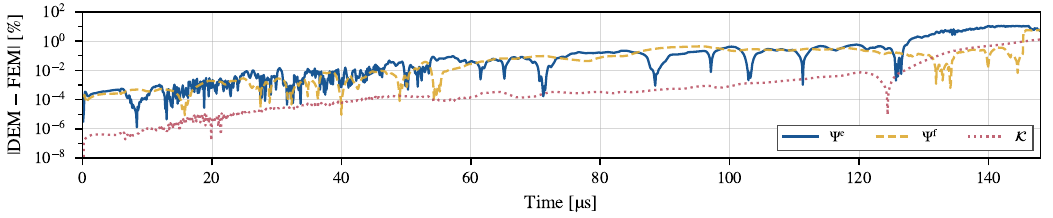}}}
    \end{tabular}
    \caption[]{Branching plate, $\bar h=\qty{2.3}{\mega\pascal}$, fine mesh, FEM (penalty) and DEM, up to $t=\qty{148}{\micro\second}$ (step 1480):
    \subref{fig:br23_global:a} elastic energy $\Psi^{\mathrm{e}}$,
    \subref{fig:br23_global:b} dissipated energy $\Psi^{\mathrm{f}}$ (initial crack not counted),
    \subref{fig:br23_global:c} kinetic energy $\mathcal{K}$,
    \subref{fig:br23_global:d} time per step (Section~\ref{sec:postprocessing}; thin: each step; thick: running median over 25 steps) and
    \subref{fig:br23_global:e} $|$DEM $-$ FEM$|$ of the three energies, in \unit{\percent} of the peak FEM value of each energy.}
    \label{fig:br23_global}
\end{figure}

The comparison covers \qty{148}{\micro\second} (1480 steps) of the planned 1600 steps, because the DEM simulation was stopped there, as explained at the end of this section. Up to step 1480, the step times sum to \qty{36.3}{\hour} for the FEM (\qty{39.4}{\hour} of wall-clock time for all 1600 steps) and \qty{75.2}{\hour} for the DEM. The cost of the DEM grows as the plate fragments (\FIG{fig:br23_global:d}). The median time per step is \qty{18}{\second} for the DEM against \qty{74}{\second} for the FEM over the first 800 steps, \qty{287}{\second} against \qty{103}{\second} over steps 1200--1400, and \qty{1320}{\second} against \qty{94}{\second} over steps 1400--1480. The DEM is thus about $4\times$ faster than the FEM before the plate fragments and $14\times$ slower at the end. In the late steps, the displacement solve takes about \qty{80}{\percent} of the time, and the number of rounds per step grows from about 3 to 14--19.

\begin{figure}[htbp!]
    \centering
    \newlength{\panelw}\setlength{\panelw}{205.6pt}
    \newcommand{\lbl}[1]{{\fontsize{9}{11}\selectfont #1}}
    \newcommand{\solvers}{%
        \rlap{\raisebox{\dimexpr0.1\panelw-11.5pt}[0pt][0pt]{\lbl{FEM}}}%
        \raisebox{\dimexpr-0.1\panelw+1.3pt}[0pt][0pt]{\lbl{DEM}}}
    \begin{tabular}{@{}>{\raggedleft\arraybackslash}m{26pt}@{\hspace{4pt}}
                    >{\centering\arraybackslash}m{\panelw}@{\hspace{6pt}}
                    >{\centering\arraybackslash}m{\panelw}@{\hspace{3pt}}
                    >{\raggedright\arraybackslash}m{20pt}@{}}
        & \lbl{Phase field $c$} & \lbl{Hydrostatic stress $\sigma_h$ [\unit{\mega\pascal}]} & \\
        \lbl{\qty{20}{\micro\second}} &
        \includegraphics[width=\panelw]{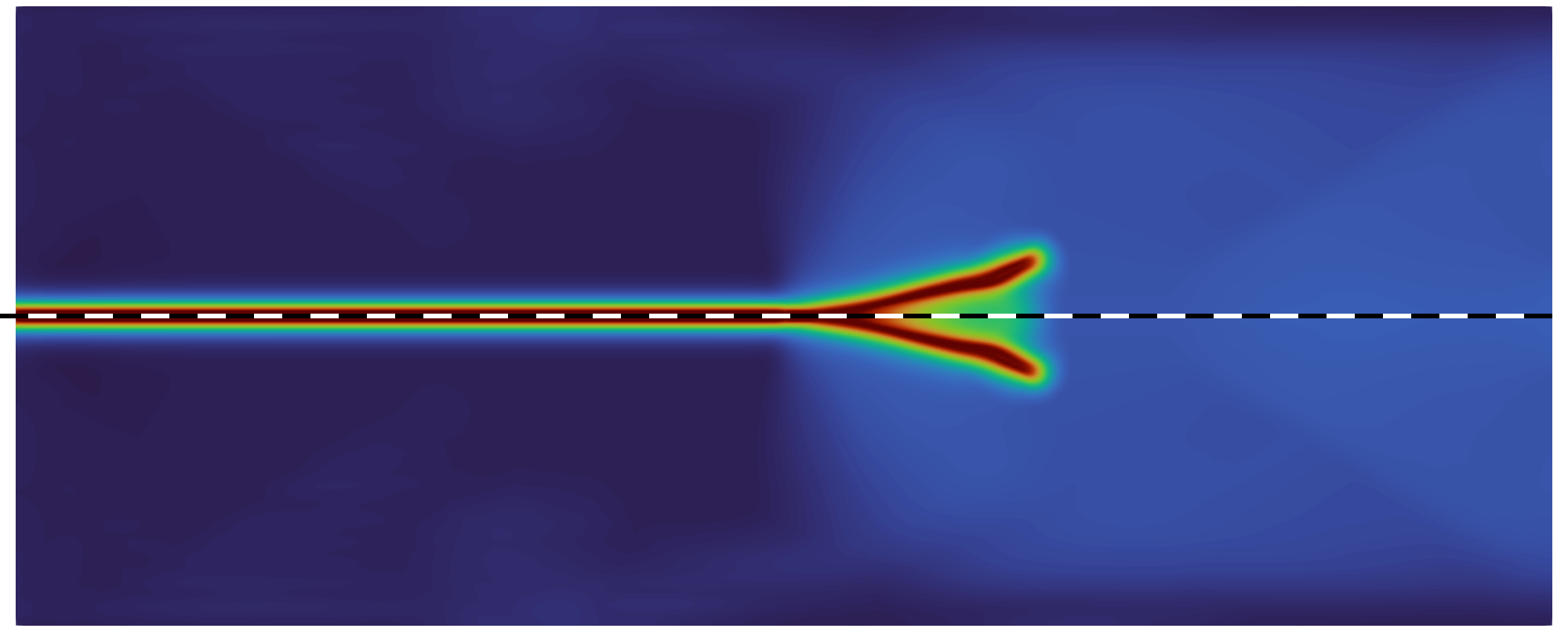} &
        \includegraphics[width=\panelw]{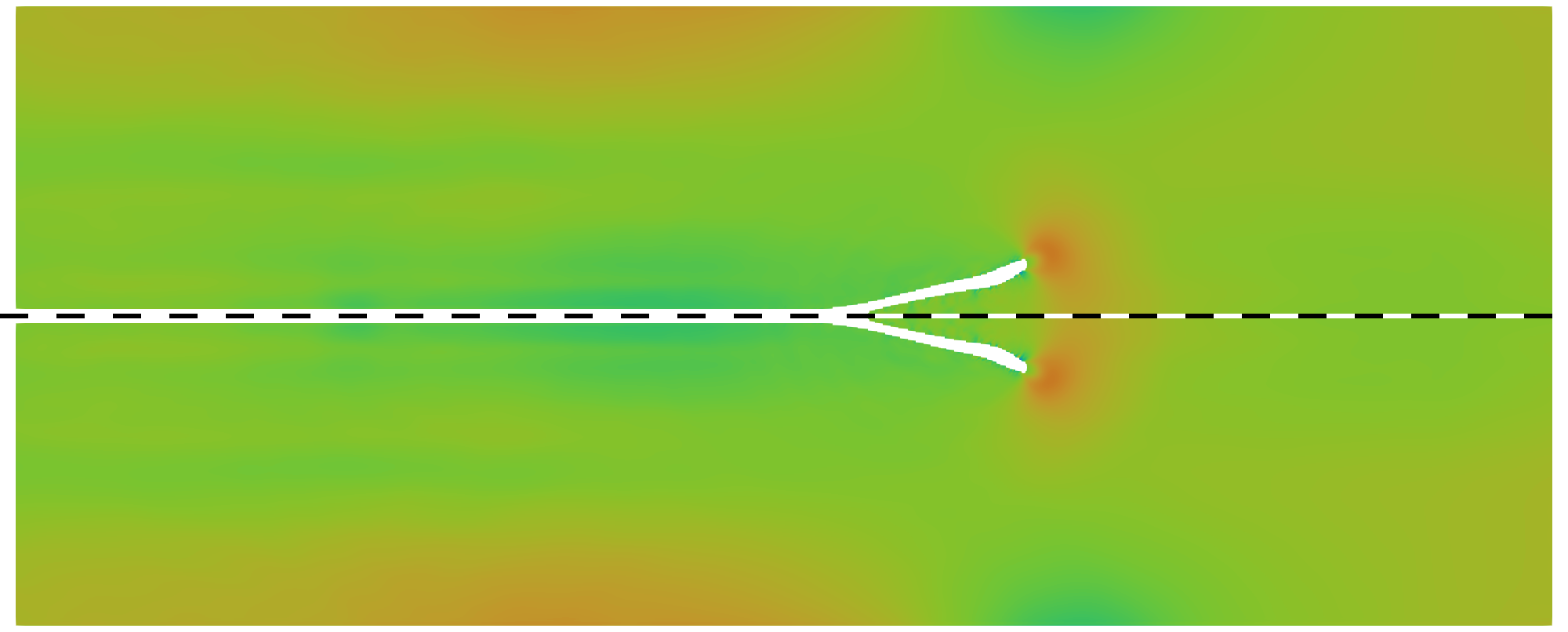} & \solvers \\[2pt]
        \lbl{\qty{50}{\micro\second}} &
        \includegraphics[width=\panelw]{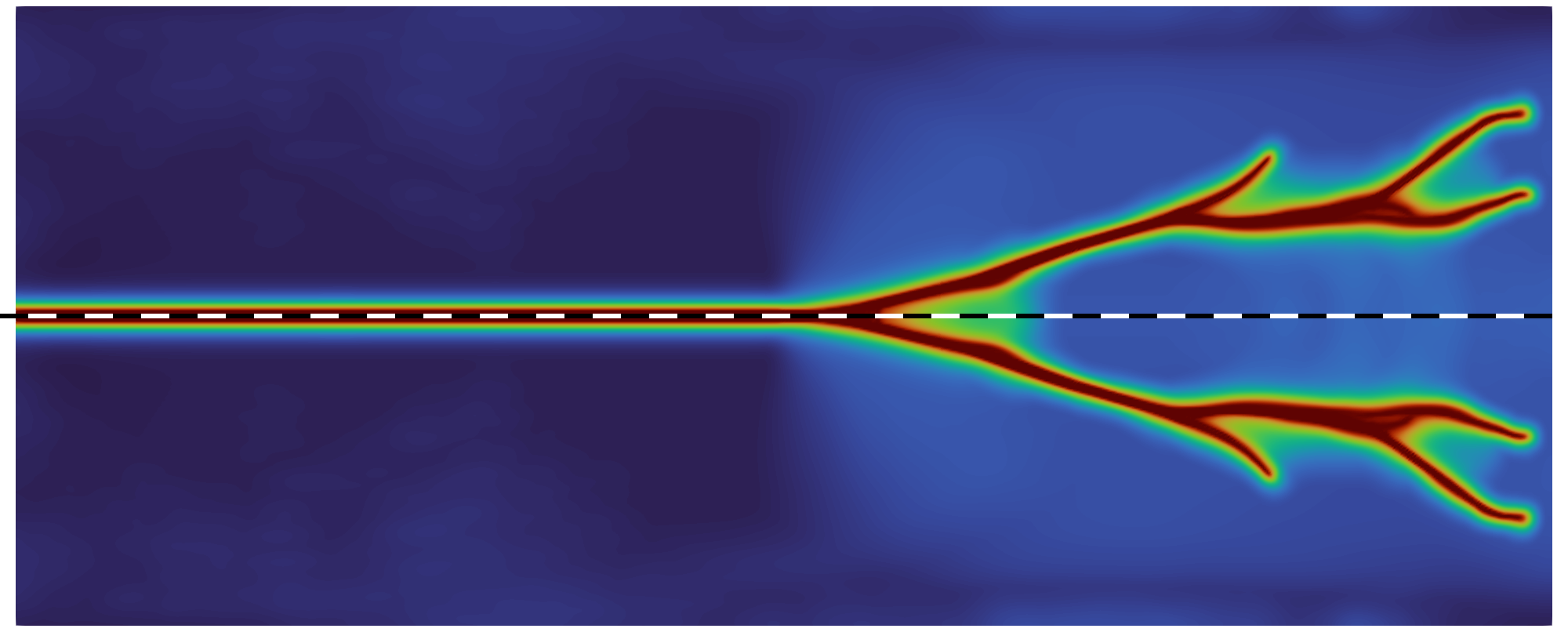} &
        \includegraphics[width=\panelw]{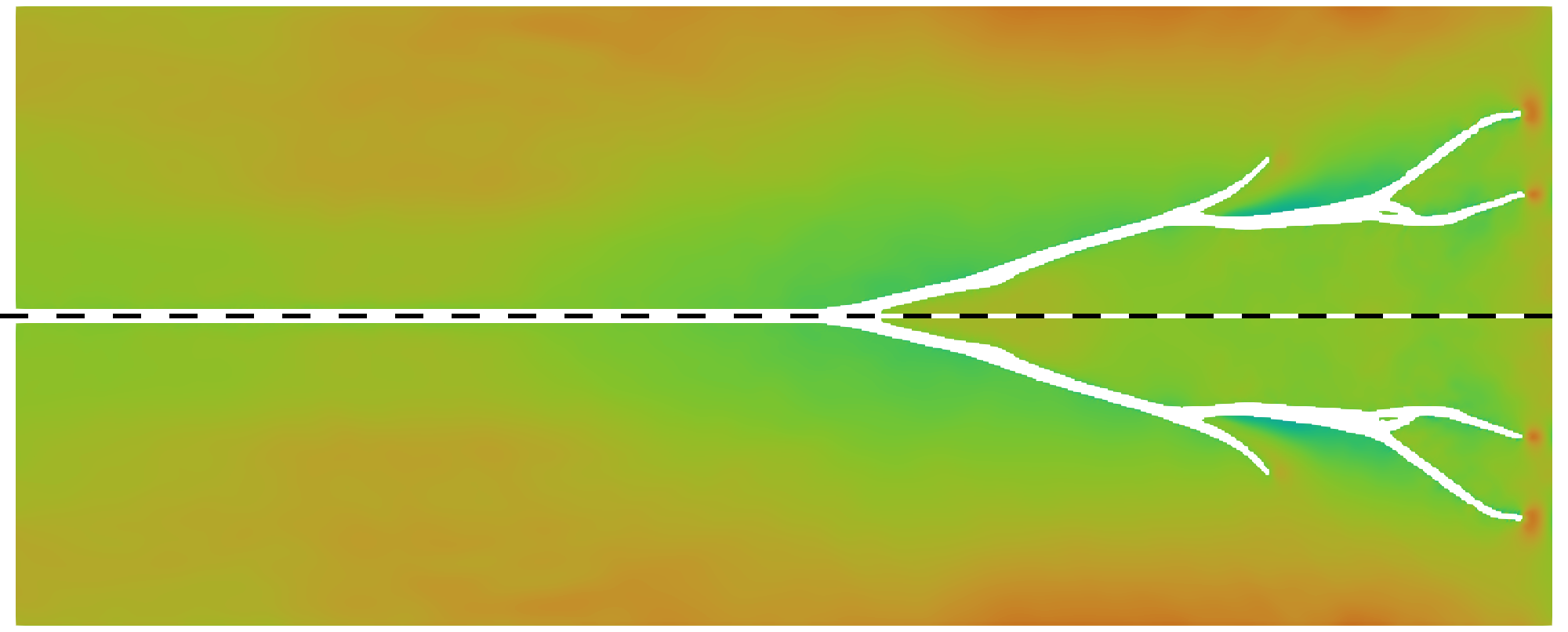} & \solvers \\[2pt]
        \lbl{\qty{80}{\micro\second}} &
        \includegraphics[width=\panelw]{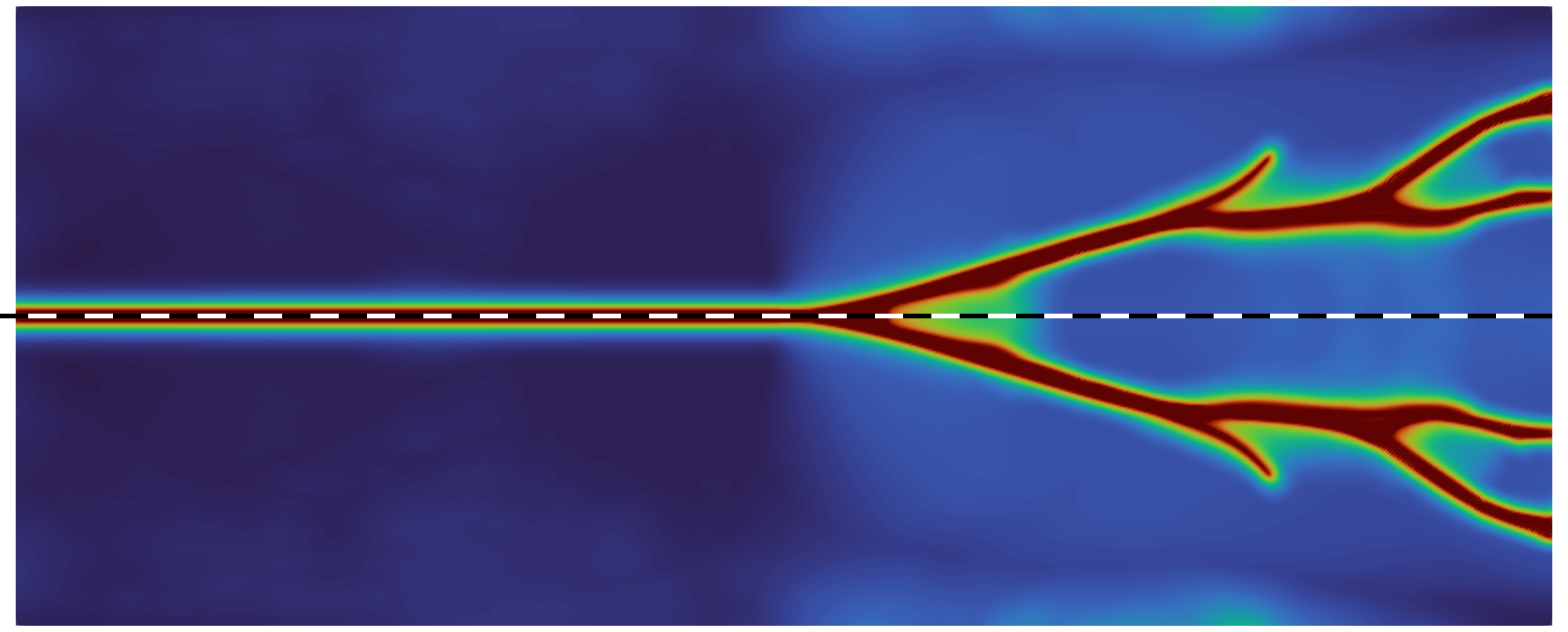} &
        \includegraphics[width=\panelw]{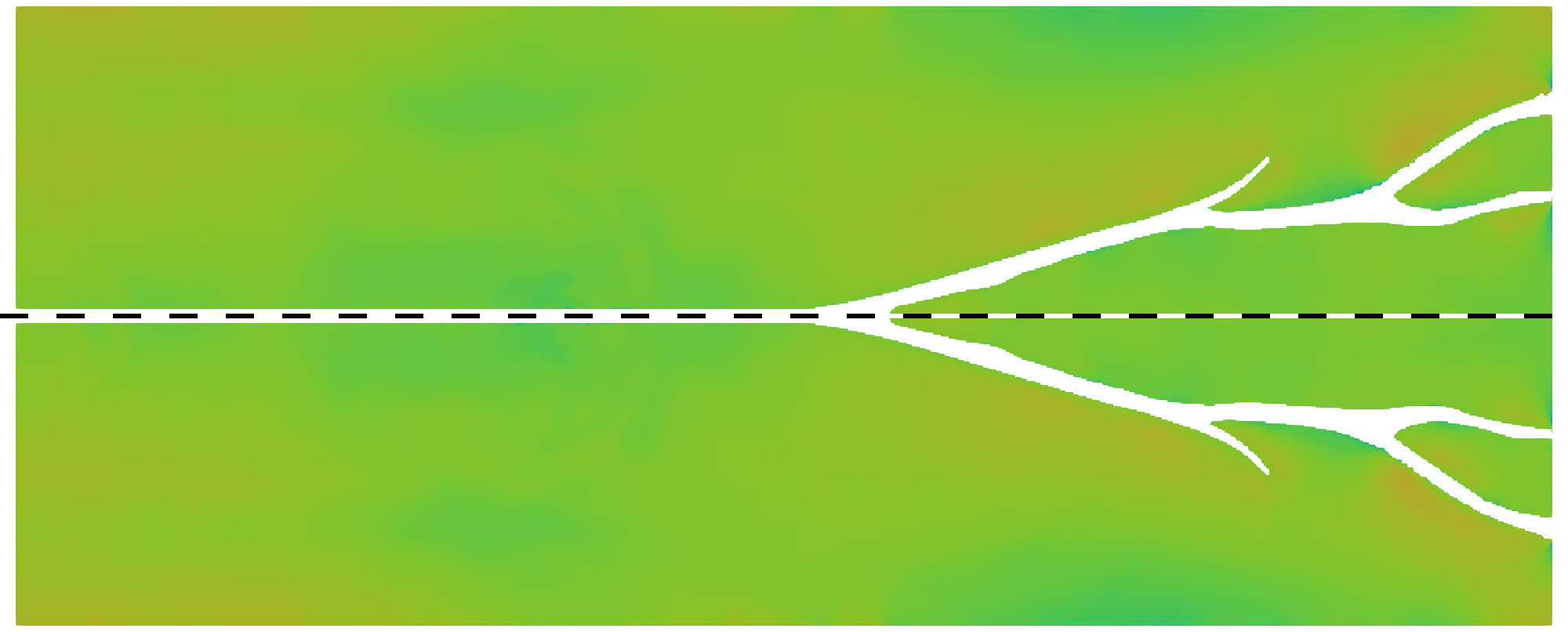} & \solvers \\[2pt]
        \lbl{\qty{120}{\micro\second}} &
        \includegraphics[width=\panelw]{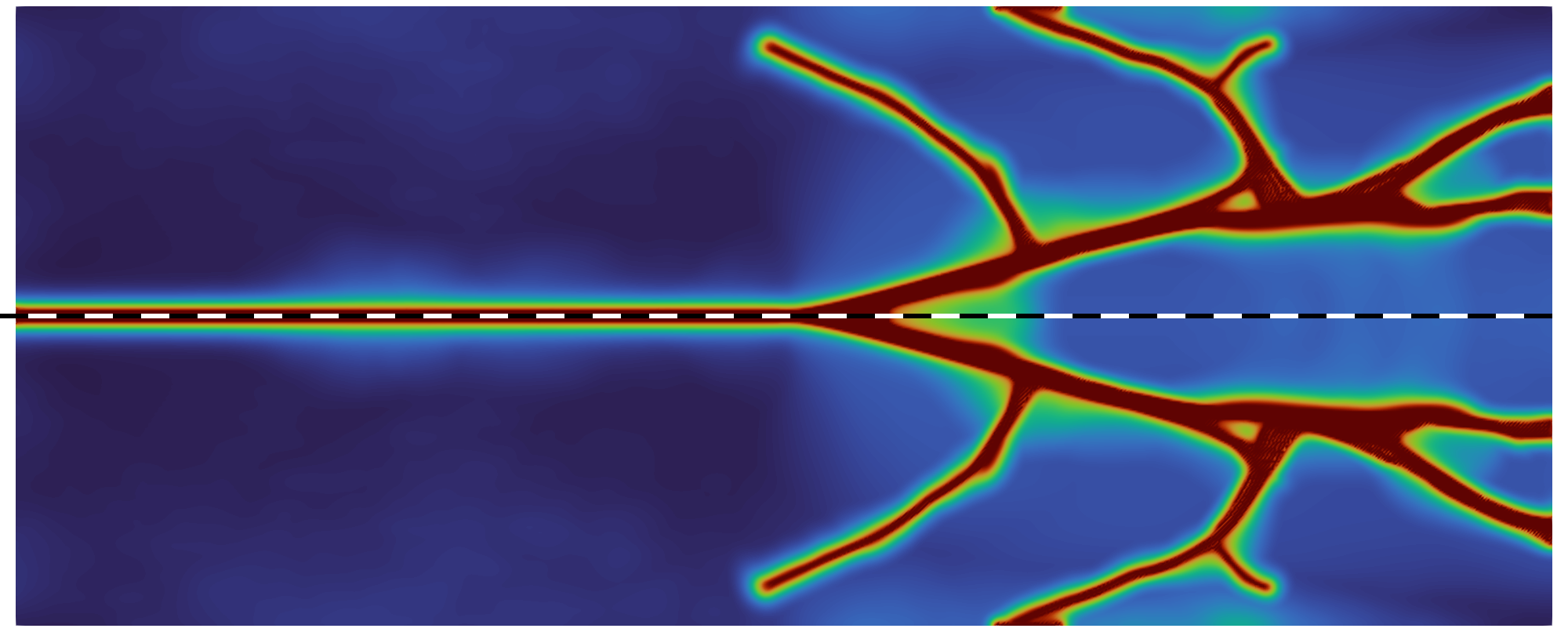} &
        \includegraphics[width=\panelw]{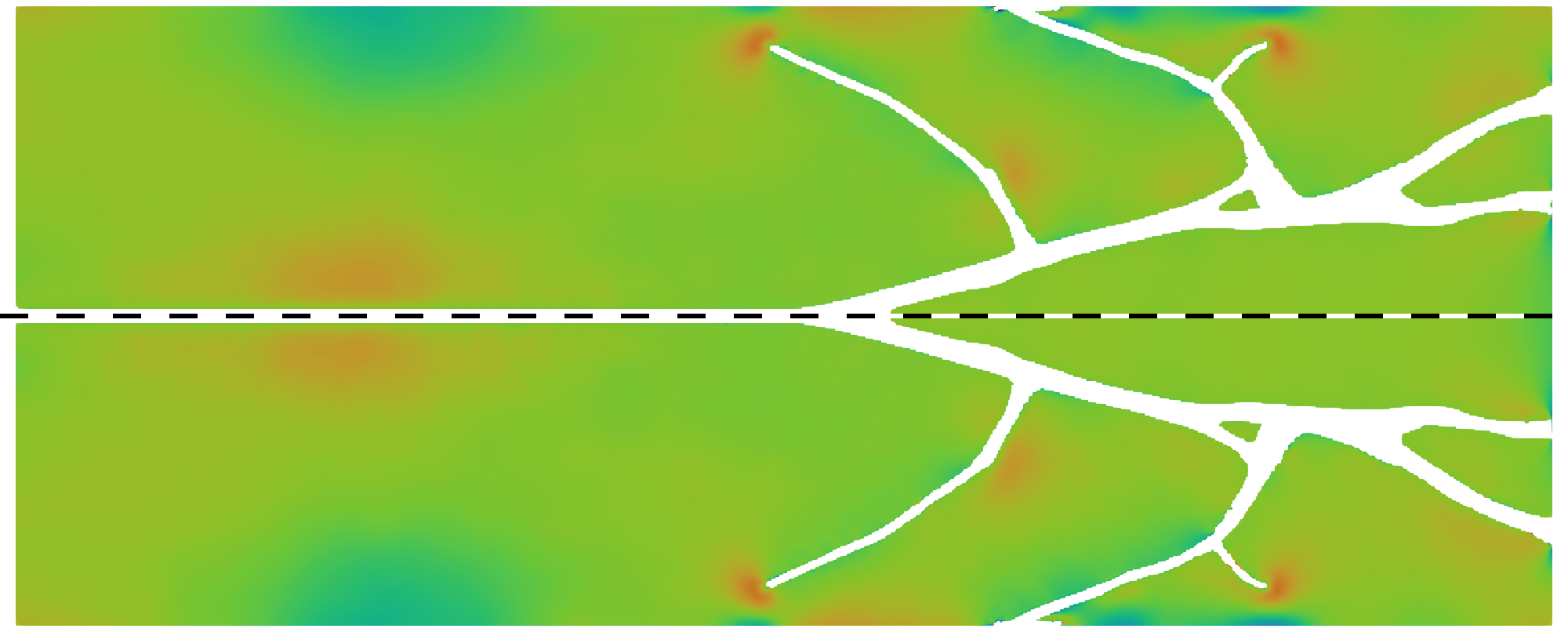} & \solvers \\[2pt]
        \lbl{\qty{148}{\micro\second}} &
        \includegraphics[width=\panelw]{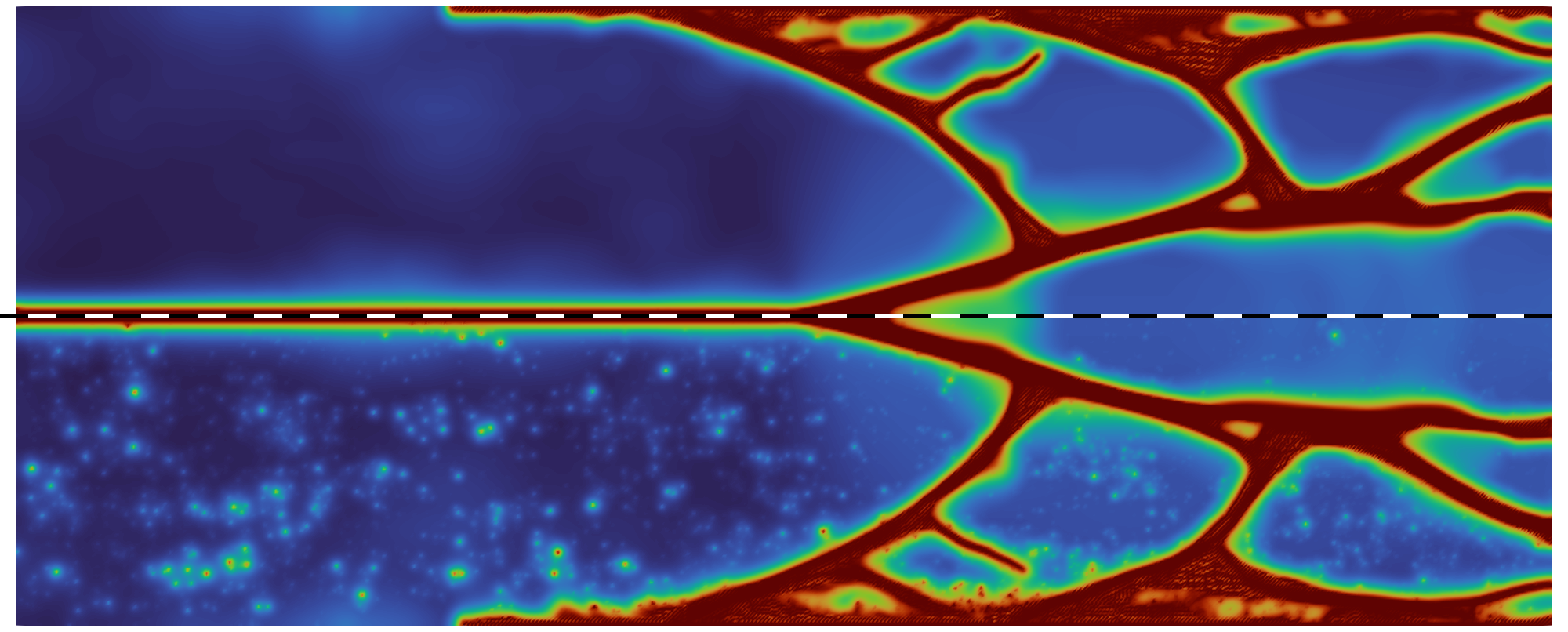} &
        \includegraphics[width=\panelw]{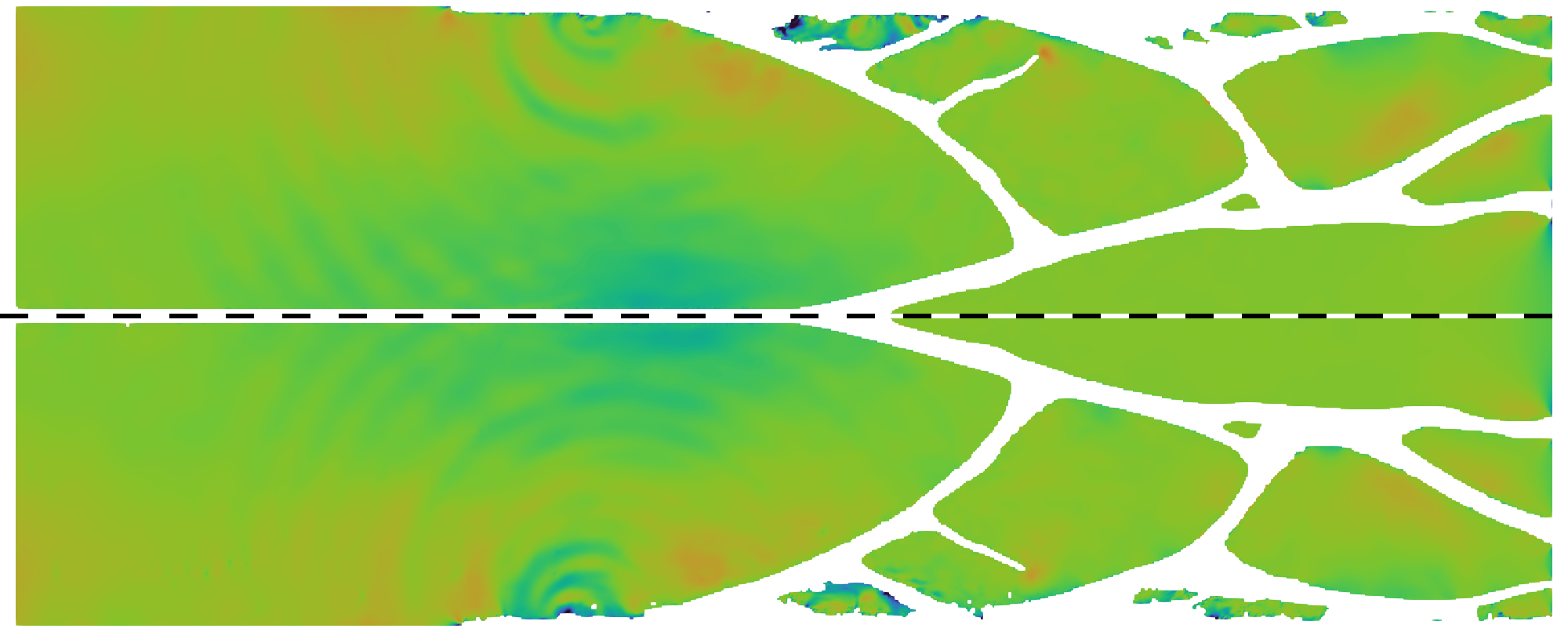} & \solvers \\[2pt]
        & \includegraphics[width=0.6\panelw]{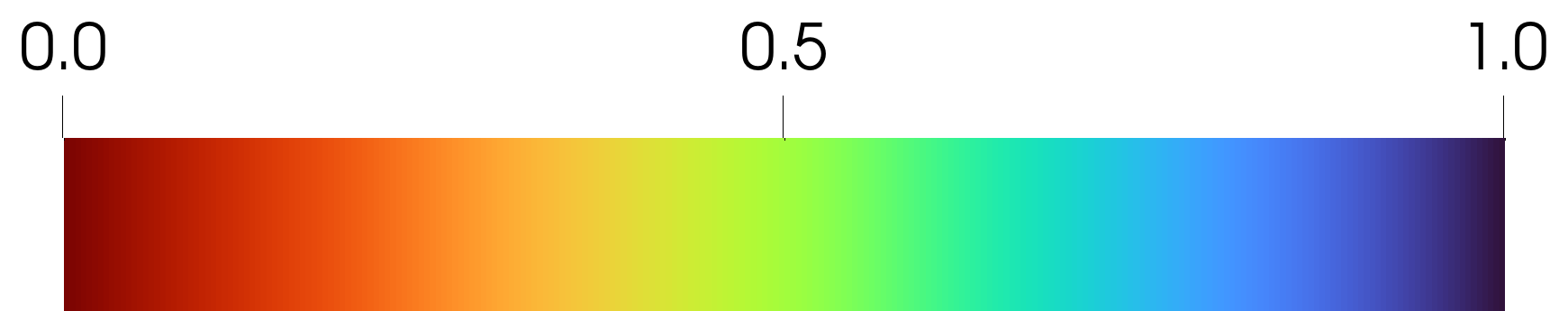}
        & \includegraphics[width=0.6\panelw]{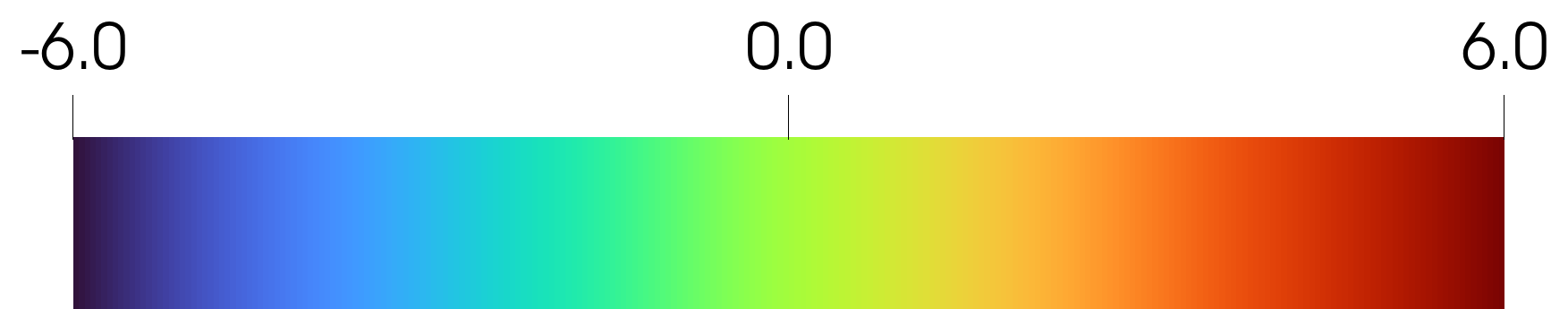} &
    \end{tabular}
    \caption{Branching plate, $\bar h=\qty{2.3}{\mega\pascal}$, fine mesh: phase field $c$ (left) and hydrostatic stress $\sigma_h$ (right) at $t=\qtylist{20;50;80;120;148}{\micro\second}$ (the last step compared); FEM (penalty) in the upper half of each panel, DEM in the lower half.
    The small damage spots in the DEM half at \qty{148}{\micro\second} are left by a displacement step that did not converge fully.
    The frames shown are the stored states one time step (\qty{0.1}{\micro\second}) after the stated times.}
    \label{fig:br23_fields}
\end{figure}

The energies are compared in \FIG{fig:br23_global}. Up to \qty{90}{\micro\second} they agree closely, with largest differences of \qtylist[list-units = repeat]{0.22;0.36;0.0005}{\percent} in the elastic, dissipated and kinetic energy. After the plate has separated the differences grow, as small differences in the motion of the fragments accumulate: the elastic energy differs by up to \qty{11.7}{\percent} (at \qty{142}{\micro\second}) and the kinetic energy by up to \qty{1.3}{\percent}. The dissipated energy differs by \qty{5.7}{\percent} at the end, mostly because of spurious damage in the DEM, discussed below. The fields in \FIG{fig:br23_fields} show the same crack pattern in both methods up to \qty{120}{\micro\second}. The last snapshot, at \qty{148}{\micro\second}, shows the state after a step in which the DEM displacement solve could not converge fully: the remaining strain errors drive the phase field and leave scattered small damage spots in the DEM half.

The late DEM steps become difficult for two reasons. First, fully broken material along the loaded edges is torn off by the constant traction at \qtyrange{450}{500}{\metre\per\second}. Second, broken material next to intact material makes the displacement problem ill-conditioned. At step $1453$ the displacement solve reaches its iteration cap far from equilibrium ($\lVert\mathbf{R}_u\rVert/\lVert\mathbf{R}_{u,0}\rVert=4.4$). The phase-field solve that follows, against this unequilibrated displacement, nucleates small damage spots in the intact material, since the AT2 model has no damage threshold, and the irreversibility constraint preserves them. The DEM simulation was stopped shortly afterwards, and the comparison ends at step $1480$. Enriching the input basis of the displacement network for the sharp fields around the broken material might help, but it would tailor the representation to this particular problem, so it was not attempted here.

\subsubsection{Parametric studies: demonstration of seed invariance}\label{sec:ex_seed_invariance}

\begin{figure}[htbp!]
    \centering
    \captionsetup[subfloat]{farskip=2pt,captionskip=1pt}
    \begin{tabular}{@{}c@{\hspace{3pt}}c@{}}
        \raisebox{18pt}{\rotatebox[origin=c]{90}{\fontsize{9}{11}\selectfont Error [\unit{\percent}]}} &
        \begin{tabular}{@{}c@{}}
            \subfloat[\label{fig:br1_seeds:a}]{\includegraphics[scale=\figscale]{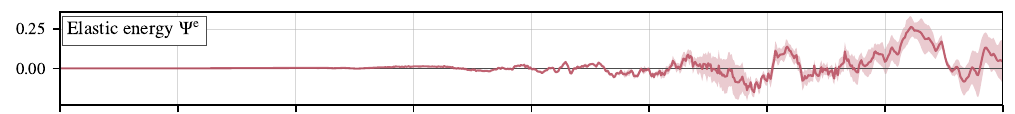}}\\
            \subfloat[\label{fig:br1_seeds:b}]{\includegraphics[scale=\figscale]{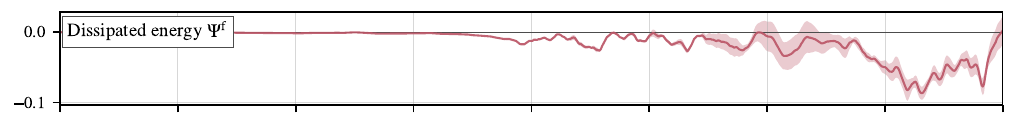}}\\
            \subfloat[\label{fig:br1_seeds:c}]{\includegraphics[scale=\figscale]{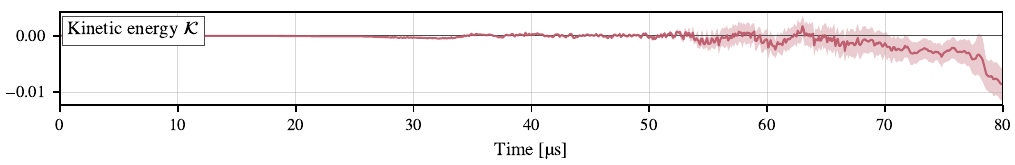}}
        \end{tabular}
    \end{tabular}
    \caption[]{Branching plate, $\bar h=\qty{1}{\mega\pascal}$, fine mesh: seed invariance of the DEM. Error of the DEM against the FEM (penalty), DEM $-$ FEM, in \unit{\percent} of the peak FEM value of each energy, for
    \subref{fig:br1_seeds:a} the elastic energy $\Psi^{\mathrm{e}}$,
    \subref{fig:br1_seeds:b} the dissipated energy $\Psi^{\mathrm{f}}$ (initial crack not counted) and
    \subref{fig:br1_seeds:c} the kinetic energy $\mathcal{K}$: mean over five network seeds (line) and mean $\pm$ one standard deviation over the seeds (shaded).}
    \label{fig:br1_seeds}
\end{figure}

With first-order optimisers, a DEM solution typically depends on the random initialisation of the networks, and different seeds can give visibly different results~\cite{Manav2024,Plunge2026,Plunge2026b}. Here every step is solved to the same tight coupled tolerance as the FEM (Section~\ref{sec:residual_gate}), so the solution should be set by the physics and not by the initialisation. To test this, the \qty{1}{\mega\pascal} case on the fine mesh is repeated with five network seeds (S1--S5), with all other settings unchanged, and each run is compared with the FEM (penalty). \FIG{fig:br1_seeds} shows the error in each energy as the mean over the seeds and its spread.

Up to \qty{40}{\micro\second}, which includes the branching at \qty{37.6}{\micro\second}, the seeds are practically identical: their standard deviation is below \qty{0.01}{\percent} of the peak FEM value of each energy. The spread grows after branching but stays small. The mean error lies between \qtylist{-0.15;+0.26}{\percent} for the elastic energy, between \qtylist{-0.09;0}{\percent} for the dissipated energy and between \qtylist{-0.009;+0.002}{\percent} for the kinetic energy, with standard deviations of at most \qtylist{0.14;0.023;0.004}{\percent}. The crack path is the same for all seeds: the crack branches at \qty{37.6}{\micro\second} at $x=\qty{69.39}{\milli\metre}$ in every run and reaches the right edge between \qtylist{77.9;78.2}{\micro\second}. The seed therefore changes the energies by a fraction of a percent at most and leaves the crack path unchanged, so in practice the result does not depend on it. The run times of the seeds are given in Section~\ref{sec:ex_branching_1MPa}.

\subsubsection{Parametric studies: tile overlap} \label{sec:ex_branching_param}

\begin{figure}[htbp!]
    \centering
    \captionsetup[subfloat]{farskip=2pt,captionskip=1pt}
    \begin{tabular}{@{}l@{\hspace{4pt}}l@{}}
        \multicolumn{2}{@{}l@{}}{\subfloat[\label{fig:br_overlap:a}]{\makebox[465.7bp]{%
            \includegraphics[scale=\figscale]{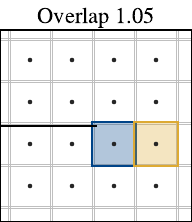}\hfill
            \includegraphics[scale=\figscale]{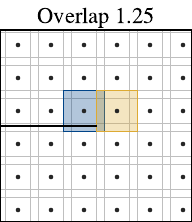}\hfill
            \includegraphics[scale=\figscale]{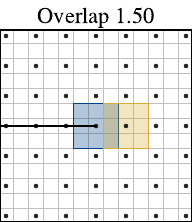}\hfill
            \includegraphics[scale=\figscale]{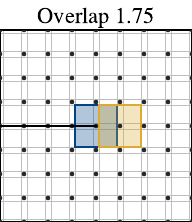}\hfill
            \includegraphics[scale=\figscale]{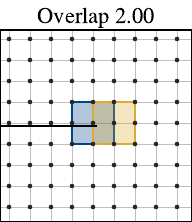}}}} \\
        \subfloat[\label{fig:br_overlap:b}]{\includegraphics[scale=\figscale]{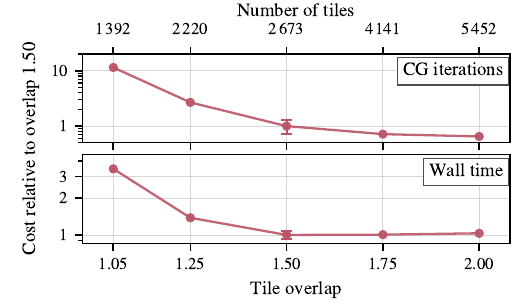}} &
        \subfloat[\label{fig:br_overlap:c}]{\includegraphics[scale=\figscale]{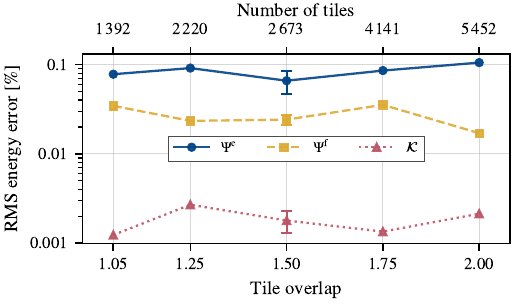}}
    \end{tabular}
    \caption[]{Branching plate, $\bar h=\qty{1}{\mega\pascal}$, fine mesh: effect of the tile overlap on the DEM.
    \subref{fig:br_overlap:a} Tile windows near the pre-crack tip (\qtyproduct{8 x 8}{\milli\metre}, pre-crack in black): window outlines (grey), tile centres (dots) and two neighbouring windows filled to show their overlap;
    \subref{fig:br_overlap:b} total CG iterations (top) and summed step time (bottom) over the run, relative to overlap 1.5;
    \subref{fig:br_overlap:c} RMS over the run of the DEM $-$ FEM (penalty) error of the three energies, in \unit{\percent} of the peak FEM value of each energy. Top axes of \subref{fig:br_overlap:b} and \subref{fig:br_overlap:c}: number of tiles.
    One network seed per overlap, except at 1.5: mean over five network seeds, with mean $\pm$ one standard deviation as a bar.}
    \label{fig:br_overlap}
\end{figure}

The overlap factor $\eta_{\mathrm{over}}$ is the one free parameter of the tile layout (Section~\ref{sec:tile_layout}). The number of network points per window is fixed, so a larger overlap gives more closely spaced tiles of the same size. The value $\eta_{\mathrm{over}}=1.5$ used in all examples was selected from preliminary sweeps. To document this choice, the \qty{1}{\mega\pascal} case on the fine mesh is run with overlaps of 1.05, 1.25, 1.5, 1.75 and 2.0, giving 1392 to 5452 tiles (\FIG{fig:br_overlap:a}), with all other settings unchanged.

All overlaps meet the same convergence criterion at every step, with 3.2 rounds per step on average, so they differ mainly in cost (\FIG{fig:br_overlap:b}). A small overlap leaves thin blending zones between the tiles, which make the displacement problem harder to solve. With an overlap of 1.05, the CG needs about nine times as many iterations per step as at 1.5 even in the first steps, before any crack forms, and eleven times as many over the whole run; the summed step time is 3.5 times longer. At 1.25 the CG iterations are 2.7 times and the step time 1.4 times those at 1.5. A larger overlap reduces the CG iterations further, to 0.72 and 0.65 times at 1.75 and 2.0, but each iteration is more expensive and needs more memory (a peak of \qty{28.3}{\giga\byte} on the GPU at 1.75 against \qty{22.6}{\giga\byte} at 1.5), so the step time no longer decreases. An overlap of 1.5 is thus the smallest at which the cost has levelled off.

The accuracy does not depend on the overlap. For all overlaps, the root-mean-square (RMS) energy errors against the FEM are of the same magnitude as the spread between the five seeds at 1.5 (\FIG{fig:br_overlap:c}), and the crack path is the same: every run branches at \qty{37.6}{\micro\second} at $x=\qty{69.39}{\milli\metre}$, reaches the right edge between \qtylist{77.9;78.4}{\micro\second} and has a peak tip speed of \qty{1100}{\metre\per\second}.

\subsection{Kalthoff--Winkler impact} \label{sec:ex_kalthoff}

In the Kalthoff--Winkler test~\cite{KalthoffWinkler1988,Kalthoff2000}, a plate with two parallel edge notches is struck between the notches by a projectile. At the impact speed considered here, a crack grows from each notch tip at about \qty{70}{\degree} to the notch. Compared with the branching plate, this example adds four features: loading by a prescribed velocity instead of a traction; a geometric notch, which needs the notch enrichment of Section~\ref{sec:u_net}; a crack driven by shear loading, which relies on the spectral split to avoid cracking on the compressive side; and a locally refined mesh. The results are compared with the experiment, with Borden et al.~\cite{Borden2012} and with the FEM.

Following Borden et al.~\cite{Borden2012}, the impact is idealised as a prescribed horizontal velocity on the impact edge. By symmetry, the upper half (\qtyproduct{100 x 100}{\milli\metre}, $u_y=0$ on $y=0$) is modelled, with the notch as a void slot of width \qty{0.29}{\milli\metre} at $y=\qty{25}{\milli\metre}$, $x<\qty{50}{\milli\metre}$ (\FIG{fig:bc_geometry:b}). The impact edge below the notch, $x=0$, $0\le y\lesssim\qty{25}{\milli\metre}$, is loaded as described in Section~\ref{sec:u_net}, by
\begin{equation}
\label{eqn:kalthoff_velocity}
\bar{v}(t)=
\begin{cases}
v_0\,t/t_0, & t\le t_0,\\
v_0, & t>t_0,
\end{cases}
\qquad
\bar{u}(t)=
\begin{cases}
v_0t^{2}/(2t_0), & t\le t_0,\\
v_0\left(t-t_0/2\right), & t>t_0,
\end{cases}
\end{equation}
with $v_0=\qty{16.5}{\metre\per\second}$, half the projectile speed of \qty{33}{\metre\per\second} as in Borden et al., and $t_0=\qty{1}{\micro\second}$. The $\bar u(t)$ of \EQ{eqn:kalthoff_velocity} is the continuous history; the value imposed at each step is its Newmark counterpart (Section~\ref{sec:u_net}). The material parameters are given in \TAB{tab:kalthoff_material}.

\begin{figure}[htbp!]
    \centering
    \includegraphics[scale=\figscale]{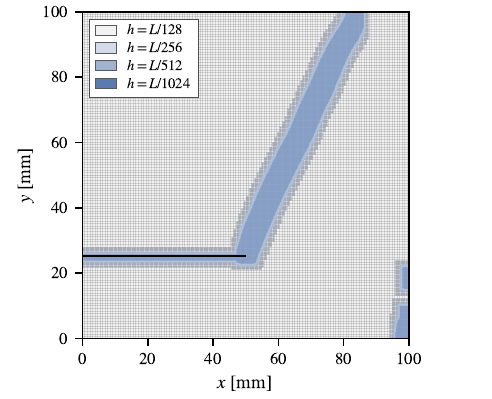}
    \caption{Kalthoff--Winkler plate: the THB mesh used for the FEM and DEM runs, refined along the crack path of an adaptive FEM run (101\,428 elements, 97\,903 basis functions). Elements are shaded by refinement level, from $h=L/128$ to $L/1024\approx\qty{0.098}{\milli\metre}$ ($L=\qty{100}{\milli\metre}$, the plate side); the notch slot is shown in black. The refined strip at the right edge follows diffuse damage that develops there in both solvers.}
    \label{fig:kalthoff_mesh}
\end{figure}

The mesh follows the adaptive study of Borden et al.~\cite{Borden2012}: a $128\times128$ cubic spline mesh, refined locally along the crack path, with THB-splines in place of their T-splines. Together with the quadratic tensor-product meshes of the branching plate and the cylinder, the examples thus cover two spline degrees and both uniform and locally refined meshes. The refined mesh (\FIG{fig:kalthoff_mesh}) was taken from an adaptive FEM run, refined in three levels down to $h=\qty{0.098}{\milli\metre}$ ($\approx l_0/4$), and then kept fixed. Both the FEM and the DEM use this mesh (Section~\ref{sec:quadrature}), so that they are compared on the same discretisation, with penalty irreversibility, $\Delta t=\qty{0.0625}{\micro\second}$ and $T=\qty{90}{\micro\second}$ (1440 steps).

\begin{table}[htbp!]
\centering
\caption{Material, loading and DEM parameters of the Kalthoff--Winkler plate (maraging steel).}
\label{tab:kalthoff_material}
\begin{tabular}{llll}
\toprule
\textbf{Parameter} & \textbf{Notation} & \textbf{Value} & \textbf{Unit}\\
\midrule
Young's modulus & $E$ & $190\,000$ & \unit{\mega\pascal}\\
Poisson's ratio & $\nu$ & $0.3$ & --\\
Density & $\rho$ & $8000$ & \unit{\kilo\gram\per\cubic\metre}\\
Critical energy release rate & $\Gc$ & $22.13$ & \unit{\newton\per\milli\metre}\\
Phase-field length scale & $l_0$ & $0.39$ & \unit{\milli\metre}\\
Impact velocity (edge) & $v_0$ & $16.5$ & \unit{\metre\per\second}\\
Ramp time & $t_0$ & $1$ & \unit{\micro\second}\\
Time step / steps & $\Delta t$ & $0.0625$ / 1440 & \unit{\micro\second}\\
\midrule
\multicolumn{4}{l}{\textit{DEM displacement network}}\\
Wavelength band (global net) & $[\Lambda_{\min},\Lambda_{\max}]$ & $[0.25,100]$ & \unit{\milli\metre}\\
Wavelength band (tiles) & & $[0.25,2.5]$ & \unit{\milli\metre}\\
Output scale & $u_{\mathrm{s}}$ & $10^{-2}$ & \unit{\milli\metre}\\
\bottomrule
\end{tabular}
\end{table}

The FEM took \qty{46.6}{\hour} and the DEM \qty{45.2}{\hour} for the 1440 steps. Every DEM step met the coupled convergence criterion, with 2.9 rounds per step on average and at most 6.

\begin{figure}[htbp!]
    \centering
    \captionsetup[subfloat]{farskip=2pt,captionskip=1pt}
    \begin{tabular}{@{}l@{\hspace{4pt}}l@{}}
        \subfloat[\label{fig:k33_global:a}]{\includegraphics[scale=\figscale]{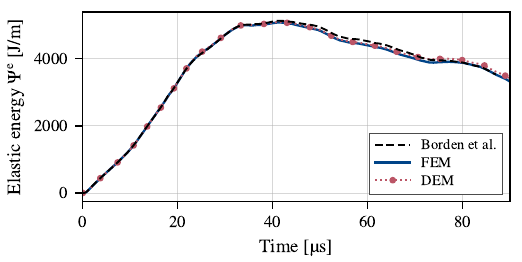}} &
        \subfloat[\label{fig:k33_global:b}]{\includegraphics[scale=\figscale]{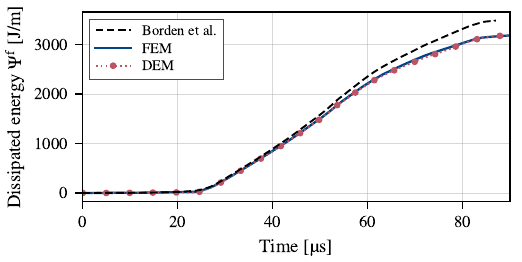}} \\
        \subfloat[\label{fig:k33_global:c}]{\includegraphics[scale=\figscale]{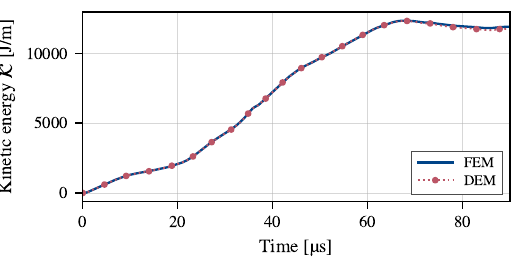}} &
        \subfloat[\label{fig:k33_global:d}]{\includegraphics[scale=\figscale]{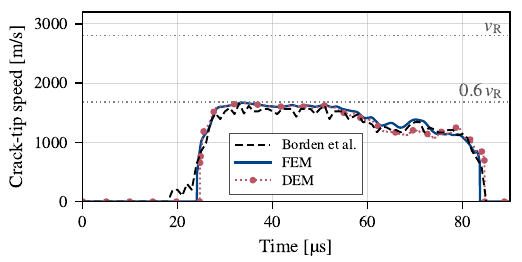}} \\
        \multicolumn{2}{@{}l@{}}{\subfloat[\label{fig:k33_global:e}]{\includegraphics[scale=\figscale]{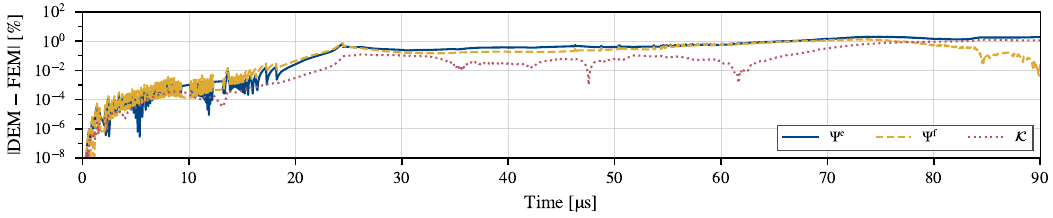}}}
    \end{tabular}
    \caption[]{Kalthoff--Winkler plate, FEM (penalty) and DEM on the refined mesh, with Borden et al.~\cite{Borden2012} (dashed):
    \subref{fig:k33_global:a} elastic energy $\Psi^{\mathrm{e}}$ and
    \subref{fig:k33_global:b} dissipated energy $\Psi^{\mathrm{f}}$ (Borden et al.: uniform reference mesh),
    \subref{fig:k33_global:c} kinetic energy $\mathcal{K}$,
    \subref{fig:k33_global:d} crack-tip speed (dotted guide lines: Rayleigh wave speed $v_R$ and $0.6\,v_R$) and
    \subref{fig:k33_global:e} $|$DEM $-$ FEM$|$ of the three energies, in \unit{\percent} of the peak FEM value of each energy.}
    \label{fig:k33_global}
\end{figure}

The energies and the crack-tip speed are compared in \FIG{fig:k33_global}. The FEM and the DEM agree closely throughout the run: the largest differences are \qtylist{2.1;1.4;1.3}{\percent} in the elastic, dissipated and kinetic energy, and the RMS differences over the run \qtylist{0.9;0.5;0.45}{\percent}. Both are close to Borden et al.~\cite{Borden2012}. The peak elastic energy, at \qty{41}{\micro\second}, is \qty{5078}{\joule\per\metre} in the FEM and \qty{5097}{\joule\per\metre} in the DEM, against \qty{5133}{\joule\per\metre} in Borden et al. The final dissipated energy is \qty{3185}{\joule\per\metre} in the FEM and \qty{3184}{\joule\per\metre} in the DEM, \qty{9}{\percent} below the \qty{3484}{\joule\per\metre} of Borden et al.\ on their uniform reference mesh; their adaptive meshes give between \qtylist{3464;4613}{\joule\per\metre}, so this quantity depends noticeably on the mesh.

\begin{figure}[htbp!]
    \centering
    \newlength{\kpanelw}\setlength{\kpanelw}{103.3pt}
    \newcommand{\lbl}[1]{{\fontsize{9}{11}\selectfont #1}}
    \newcommand{\ksolvers}{%
        \rlap{\raisebox{\dimexpr0.5\kpanelw-8pt}[0pt][0pt]{\lbl{FEM}}}%
        \raisebox{\dimexpr-0.5\kpanelw+5pt}[0pt][0pt]{\lbl{DEM}}}
    \begin{tabular}{@{}>{\raggedleft\arraybackslash}m{22pt}@{\hspace{4pt}}
                    >{\centering\arraybackslash}m{\kpanelw}@{\hspace{3pt}}
                    >{\centering\arraybackslash}m{\kpanelw}@{\hspace{10pt}}
                    >{\centering\arraybackslash}m{\kpanelw}@{\hspace{3pt}}
                    >{\centering\arraybackslash}m{\kpanelw}@{}}
        & \multicolumn{2}{c@{\hspace{10pt}}}{\lbl{Phase field $c$}}
        & \multicolumn{2}{c@{}}{\lbl{Hydrostatic stress $\sigma_h$ [\unit{\mega\pascal}]}} \\
        & \lbl{\qty{45}{\micro\second}} & \lbl{\qty{90}{\micro\second}} & \lbl{\qty{45}{\micro\second}} & \lbl{\qty{90}{\micro\second}} \\
        \ksolvers &
        \includegraphics[width=\kpanelw]{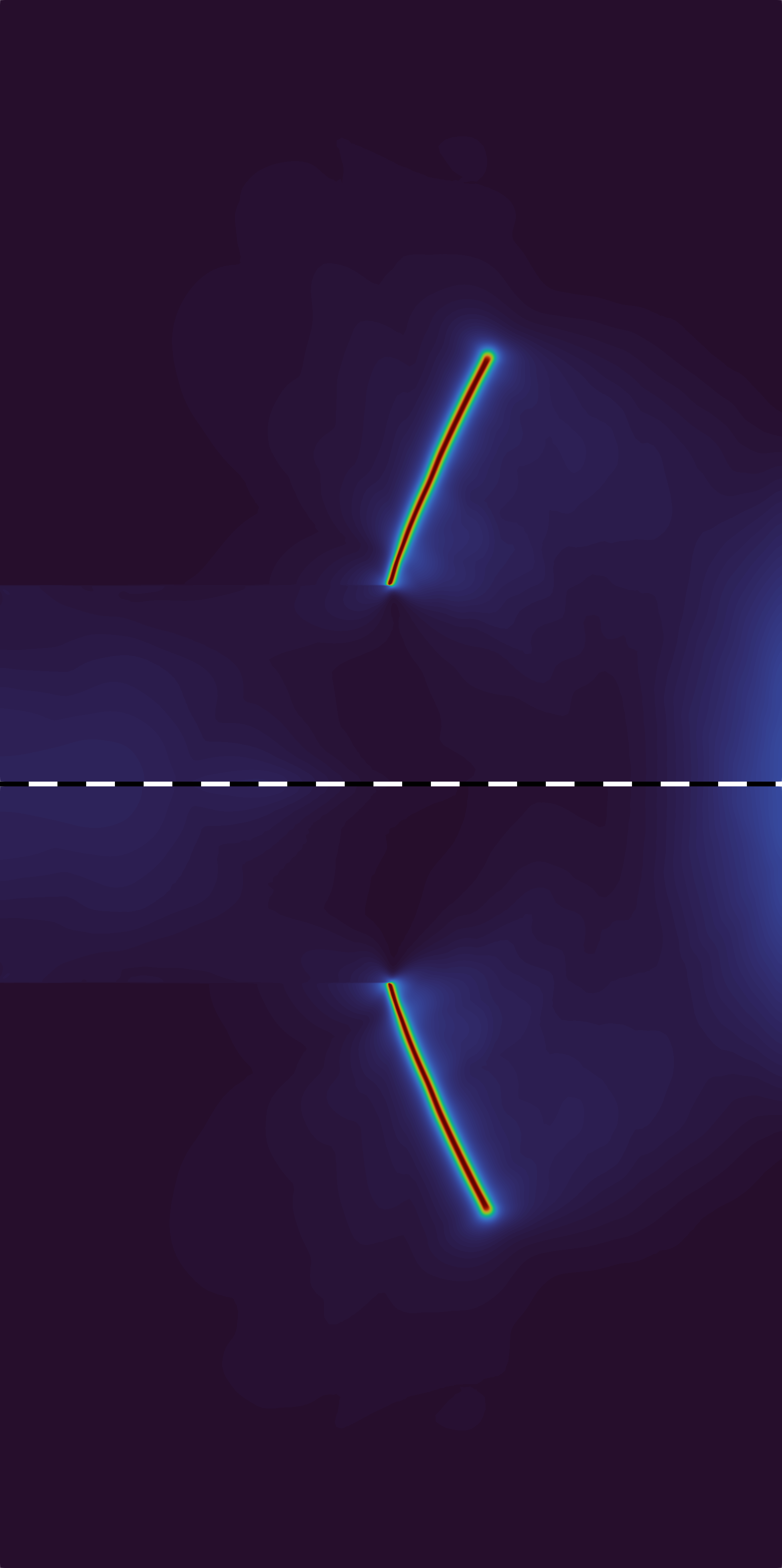} &
        \includegraphics[width=\kpanelw]{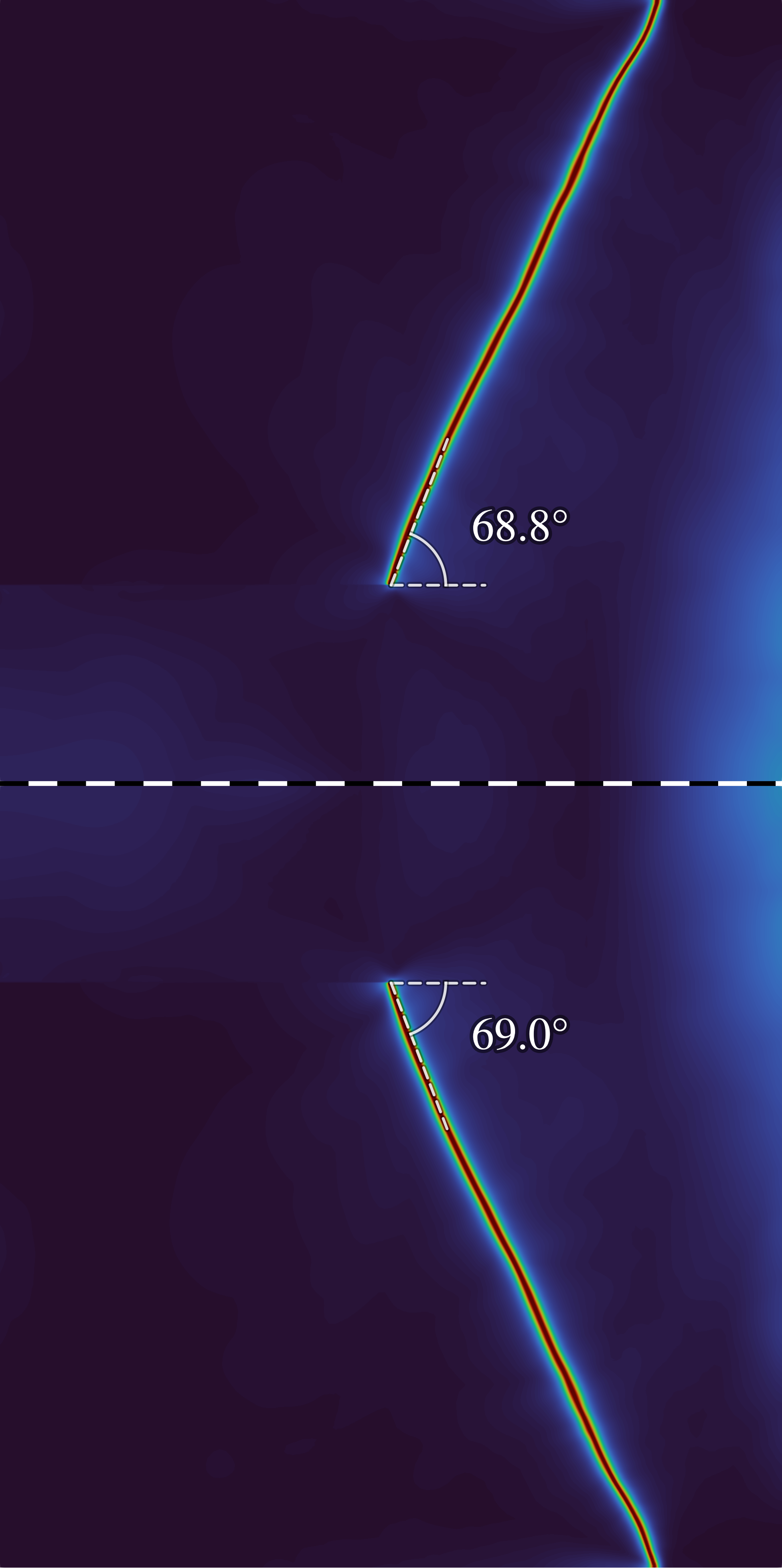} &
        \includegraphics[width=\kpanelw]{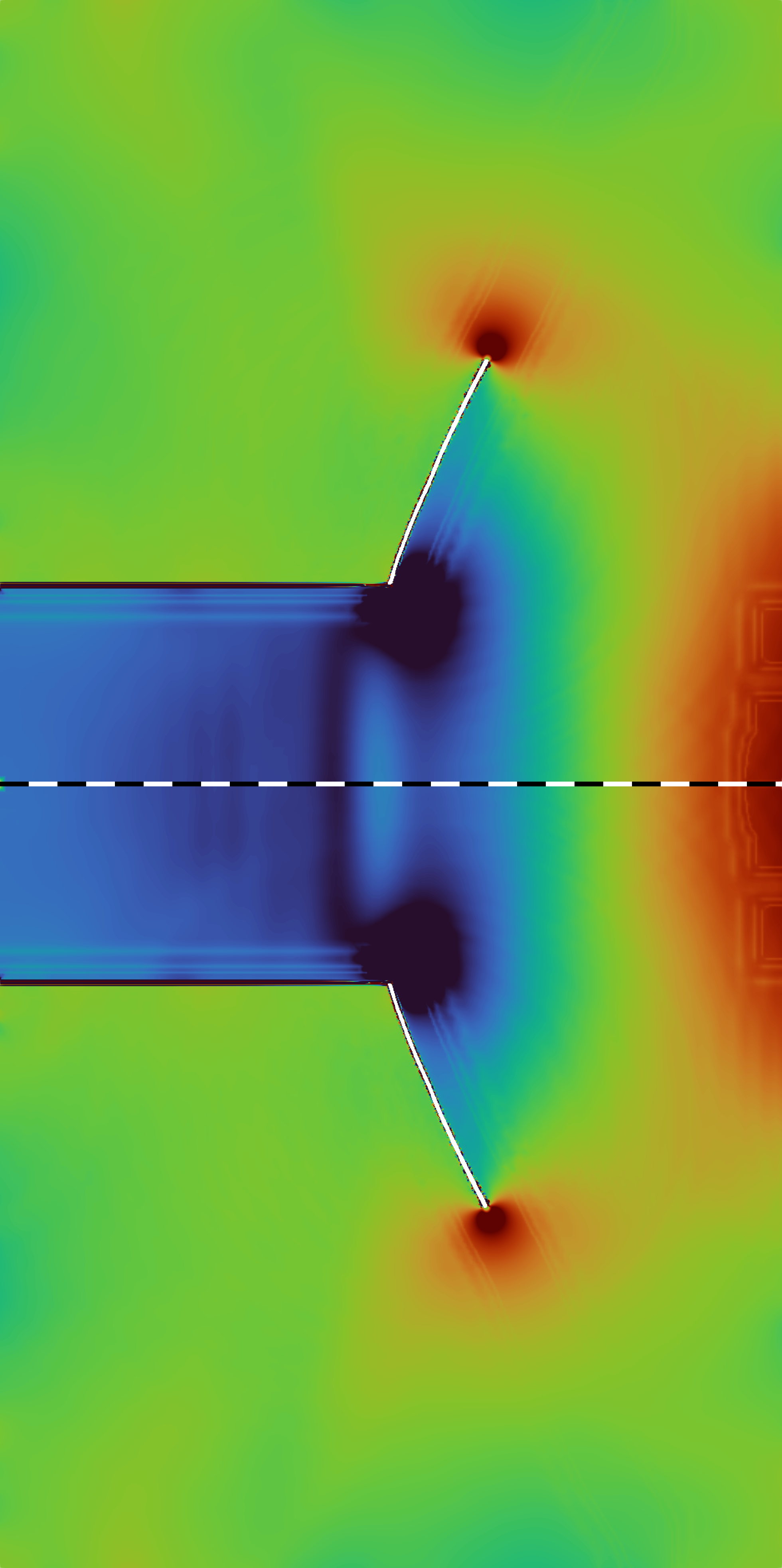} &
        \includegraphics[width=\kpanelw]{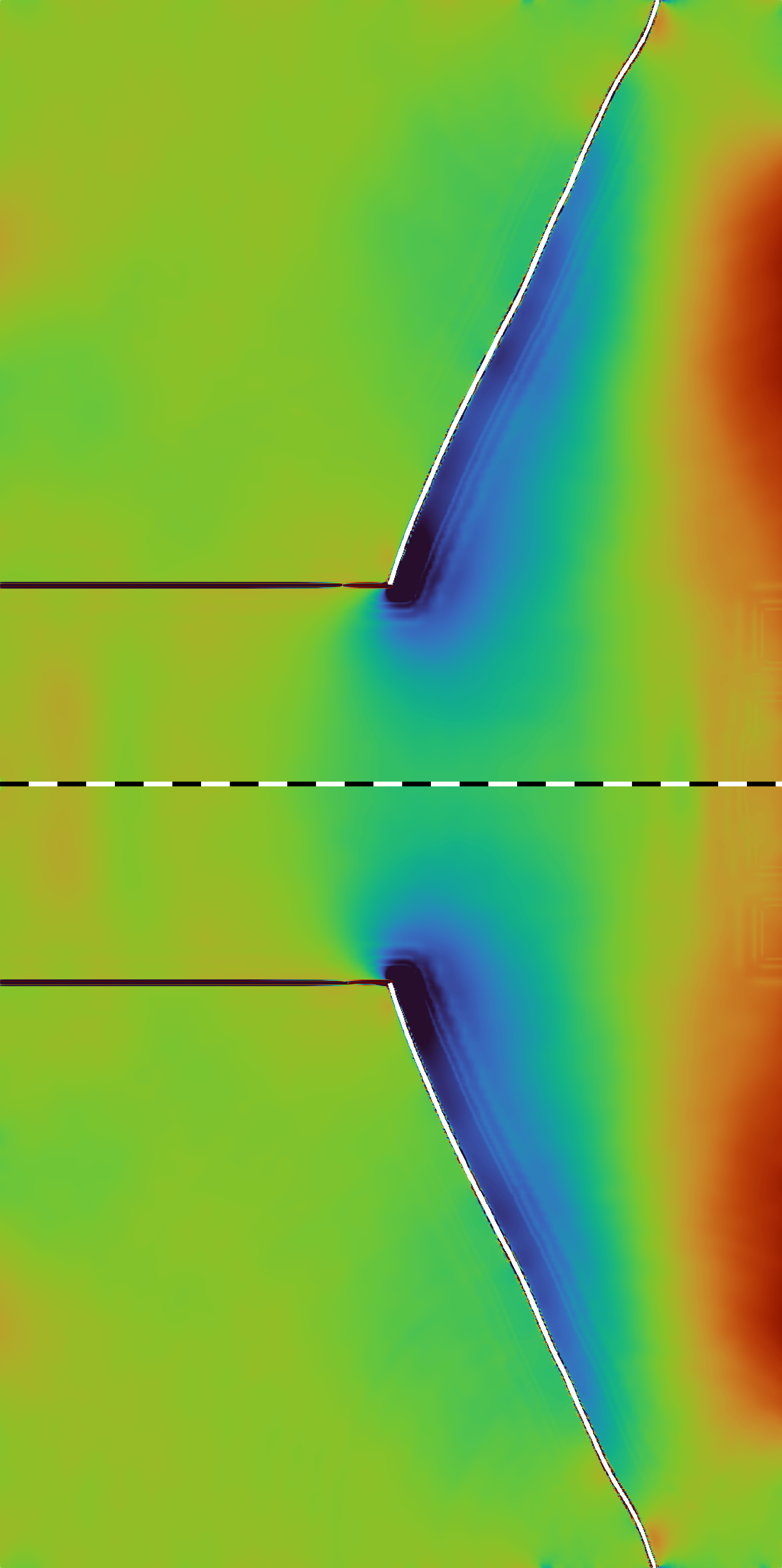} \\[2pt]
        & \multicolumn{2}{c@{\hspace{10pt}}}{\includegraphics[width=1.5\kpanelw]{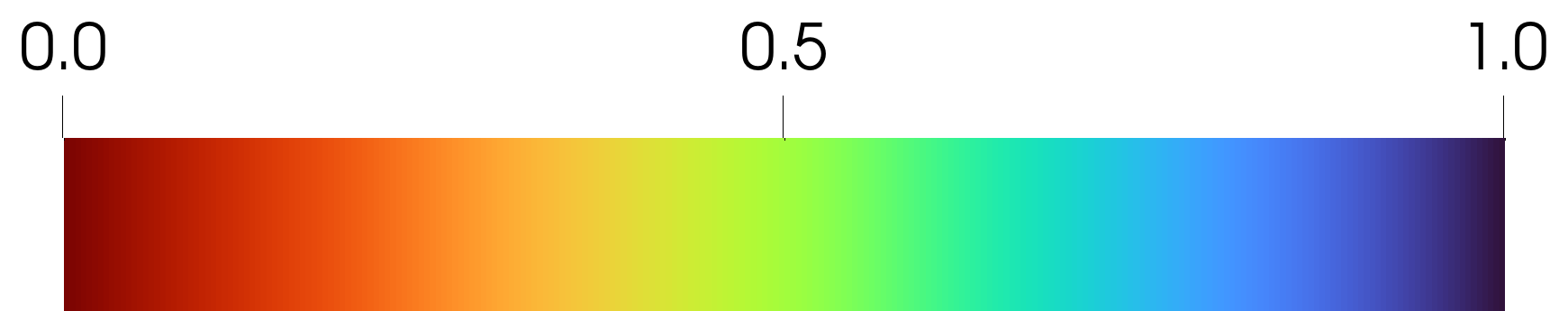}}
        & \multicolumn{2}{c@{}}{\includegraphics[width=1.5\kpanelw]{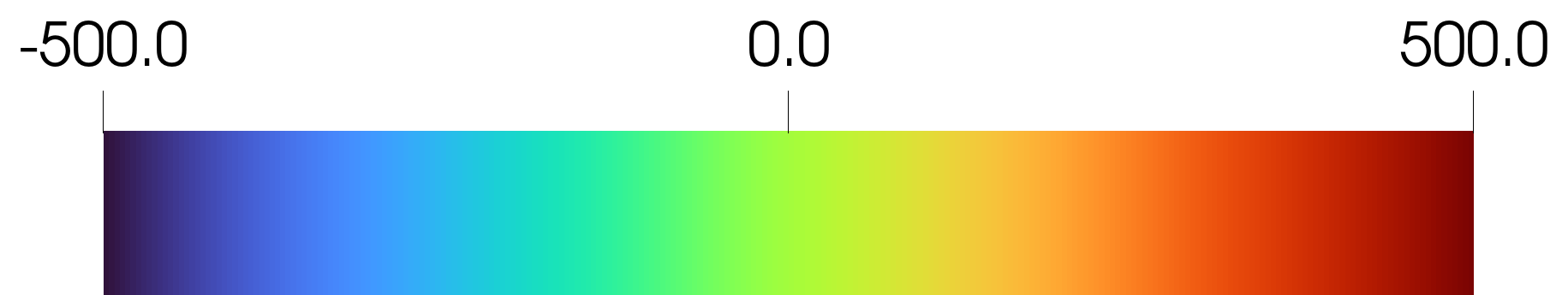}}
    \end{tabular}
    \caption{Kalthoff--Winkler plate: phase field $c$ and hydrostatic stress $\sigma_h$ at $t=\qty{45}{\micro\second}$ (crack about halfway) and \qty{90}{\micro\second} (final crack path); FEM (penalty) in the upper half of each panel, DEM mirrored into the lower half.
    The phase-field panel at \qty{90}{\micro\second} shows the measured crack angle of each solver (dashed lines).
    The DEM frames are one time step (\qty{0.0625}{\micro\second}) after the FEM frames.}
    \label{fig:k33_fields}
\end{figure}

The crack starts at the notch tip at \qty{24.1}{\micro\second} in the FEM and \qty{24.8}{\micro\second} in the DEM, later than in Borden et al.\ (about \qty{19}{\micro\second}). Its direction is measured as the angle between the notch direction and the chord from the notch tip to the crack tip once the tip is a given distance from it (\FIG{fig:k33_fields}). This angle is \qty{73.4}{\degree} (FEM) and \qty{73.3}{\degree} (DEM) over the first \qty{5}{\milli\metre} and \qty{68.8}{\degree} and \qty{69.0}{\degree} over the first \qty{20}{\milli\metre}, close to the experimental angle of about \qty{70}{\degree}. The tip speed reaches about \qty{1600}{\metre\per\second} ($0.6\,v_R$) between \qtylist{30;50}{\micro\second} and then falls to about \qty{1300}{\metre\per\second}, as in Borden et al. The crack reaches the top edge at \qty{83.7}{\micro\second} at $x=\qty{84.0}{\milli\metre}$ in the FEM and at \qty{84.7}{\micro\second} at $x=\qty{83.6}{\milli\metre}$ in the DEM.

The phase field and the hydrostatic stress at \qtylist{45;90}{\micro\second} (\FIG{fig:k33_fields}) are nearly symmetric about the dividing line of the mirrored panels: the two methods produce the same crack path and the same stress field around it.

\subsection{Fragmentation of a thick cylinder} \label{sec:ex_cylinder}

The last example considers the dynamic fragmentation of a thick cylinder, as simulated by Leng et al.~\cite{Leng2025}. There is no pre-crack: many radial cracks start from a random distribution of $\Gc$ and interact as they grow through the wall. The example also tests a curved, periodic mesh with polar tiles.

The cylinder has inner radius $R_{\mathrm{in}}=\qty{80}{\milli\metre}$ and outer radius $R_{\mathrm{out}}=\qty{150}{\milli\metre}$, is modelled in plane strain and is loaded on its inner surface by the pressure $p(t)=p_0\exp(-t/t_d)$ from $t=0$ (\FIG{fig:bc_geometry:c}). The pressure is applied as a traction through a window along the whole inner circle (Section~\ref{sec:traction_windows}), directed radially outward and scaled so that the total magnitude of the applied force is $2\pi R_{\mathrm{in}}p$, since the resultant of a pressure on a ring is zero. As in Leng et al., the critical energy release rate is random, $\Gc=\Gc^{0}(-\ln Z)^{1/m_{\mathrm{W}}}$ with $Z$ uniform on $(0,1)$, drawn once per element; the FEM and the DEM use the same draw. The material parameters are given in \TAB{tab:cyl_material}. The mesh is a periodic quadratic B-spline ring of $140\times1885$ elements, with $h=\qty{0.5}{\milli\metre}$ through the wall. Both methods use penalty irreversibility, $\Delta t=\qty{0.1}{\micro\second}$ and $T=\qty{90}{\micro\second}$ (900 steps). The displacement network uses $171\times18=3078$ polar tiles with a spacing of \qty{4.2}{\milli\metre} (Section~\ref{sec:tile_layout}).

Leng et al.\ use a fourth-order phase-field model with a length scale of \qty{0.75}{\milli\metre} in the notation of Borden et al. Here, the second-order AT2 model is used with $l_0=\qty{1.5}{\milli\metre}$, which gives the same crack width, since $l_0$ in this work is twice the length scale of Borden et al.~\cite{Borden2012}. As the regularisations differ, the comparison with Leng et al.\ is qualitative (the number and pattern of cracks), and the quantitative comparison is with the FEM.

\begin{table}[htbp!]
\centering
\caption{Material, loading and DEM parameters of the thick cylinder.}
\label{tab:cyl_material}
\begin{tabular}{llll}
\toprule
\textbf{Parameter} & \textbf{Notation} & \textbf{Value} & \textbf{Unit}\\
\midrule
Young's modulus & $E$ & $210\,000$ & \unit{\mega\pascal}\\
Poisson's ratio & $\nu$ & $0.3$ & --\\
Density & $\rho$ & $7850$ & \unit{\kilo\gram\per\cubic\metre}\\
Critical energy release rate scale & $\Gc^{0}$ & $20$ & \unit{\newton\per\milli\metre}\\
Weibull modulus & $m_{\mathrm{W}}$ & $2$ & --\\
Phase-field length scale & $l_0$ & $1.5$ & \unit{\milli\metre}\\
Peak pressure / decay time & $p_0,\ t_d$ & $400$ / $100$ & \unit{\mega\pascal} / \unit{\micro\second}\\
Time step / steps & $\Delta t$ & $0.1$ / 900 & \unit{\micro\second}\\
\midrule
\multicolumn{4}{l}{\textit{DEM displacement network}}\\
Wavelength band (global net) & $[\Lambda_{\min},\Lambda_{\max}]$ & $[0.75,300]$ & \unit{\milli\metre}\\
Wavelength band (tiles) & & $[0.75,13]$ & \unit{\milli\metre}\\
Output scale & $u_{\mathrm{s}}$ & $0.1$ & \unit{\milli\metre}\\
\bottomrule
\end{tabular}
\end{table}

The FEM took \qty{16.8}{\hour} and the DEM \qty{4.6}{\hour} for the 900 steps, 3.7 times less on the stated hardware. Every DEM step met the coupled convergence criterion, with 2.4 rounds per step on average and at most 4.

\begin{figure}[htbp!]
    \centering
    \captionsetup[subfloat]{farskip=2pt,captionskip=1pt}
    \begin{tabular}{@{}l@{\hspace{4pt}}l@{}}
        \subfloat[\label{fig:cyl_global:a}]{\includegraphics[scale=\figscale]{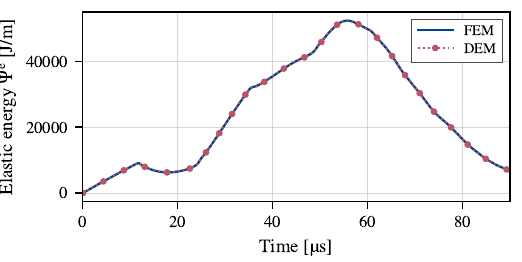}} &
        \subfloat[\label{fig:cyl_global:b}]{\includegraphics[scale=\figscale]{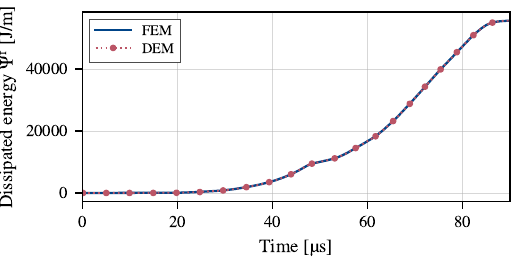}} \\
        \subfloat[\label{fig:cyl_global:c}]{\includegraphics[scale=\figscale]{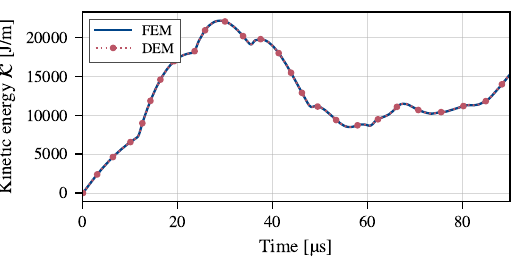}} &
        \subfloat[\label{fig:cyl_global:d}]{\includegraphics[scale=\figscale]{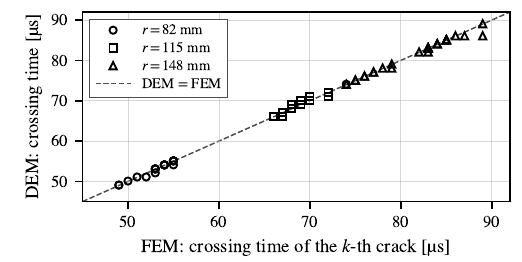}} \\
        \multicolumn{2}{@{}l@{}}{\subfloat[\label{fig:cyl_global:e}]{\includegraphics[scale=\figscale]{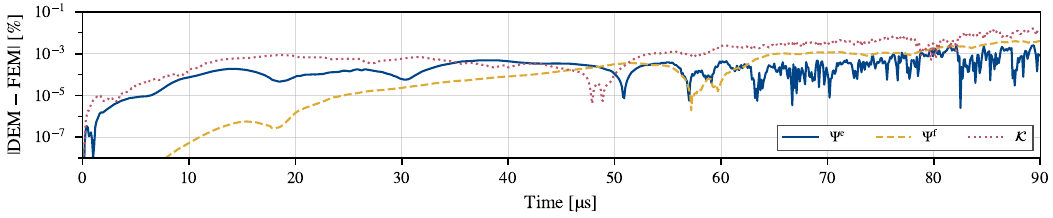}}}
    \end{tabular}
    \caption[]{Thick cylinder, FEM (penalty) and DEM:
    \subref{fig:cyl_global:a} elastic energy $\Psi^{\mathrm{e}}$,
    \subref{fig:cyl_global:b} dissipated energy $\Psi^{\mathrm{f}}$,
    \subref{fig:cyl_global:c} kinetic energy $\mathcal{K}$,
    \subref{fig:cyl_global:d} time at which the $k$-th radial crack crosses each of three circles through the wall, DEM against FEM (dashed: equal times), and
    \subref{fig:cyl_global:e} $|$DEM $-$ FEM$|$ of the three energies, in \unit{\percent} of the peak FEM value of each energy.}
    \label{fig:cyl_global}
\end{figure}

The energies agree more closely than in any other example (\FIG{fig:cyl_global}): the largest differences are \qtylist[list-units = repeat]{0.0025;0.0041;0.016}{\percent} in the elastic, dissipated and kinetic energy. The cracks agree as well (\FIG{fig:cyl_global:d}). The first cracks start at the inner surface at \qty{49}{\micro\second} and twenty have started by \qty{55}{\micro\second}. They cross mid-wall between \qtylist{66;72}{\micro\second}, reach the outer surface from \qty{74}{\micro\second} and branch there. At \qty{90}{\micro\second}, both methods have 21, 22 and 31 cracks near the inner surface, at mid-wall and near the outer surface, respectively. The times at which the $k$-th crack crosses each of these three radii also agree. The cracks are counted every \qty{1}{\micro\second}, as the separate arcs with $c<0.5$ on circles of radius \qtylist{82;115;148}{\milli\metre}, with the DEM sampled one time step (\qty{0.1}{\micro\second}) after the FEM; of the 74 crossing times, 61 fall in the same sampling interval, 12 in adjacent ones and one, a late branch near the outer surface, three intervals apart. Leng et al.\ count 16 cracks that have grown through more than half of the wall at \qty{90}{\micro\second}, against 22 here, which is reasonable agreement for a different phase-field model.

\begin{figure}[htbp!]
    \centering
    \newlength{\rpanelw}\setlength{\rpanelw}{103.3pt}
    \newcommand{\lbl}[1]{{\fontsize{9}{11}\selectfont #1}}
    \begin{tabular}{@{}>{\raggedleft\arraybackslash}m{26pt}@{\hspace{4pt}}
                    >{\centering\arraybackslash}m{\rpanelw}@{\hspace{3pt}}
                    >{\centering\arraybackslash}m{\rpanelw}@{\hspace{10pt}}
                    >{\centering\arraybackslash}m{\rpanelw}@{\hspace{3pt}}
                    >{\centering\arraybackslash}m{\rpanelw}@{}}
        & \multicolumn{2}{c@{\hspace{10pt}}}{\lbl{Phase field $c$}}
        & \multicolumn{2}{c@{}}{\lbl{Hoop stress $\sigma_{\theta\theta}$ [\unit{\mega\pascal}]}} \\
        & \lbl{FEM} & \lbl{DEM} & \lbl{FEM} & \lbl{DEM} \\
        \lbl{\qty{70}{\micro\second}} &
        \includegraphics[width=\rpanelw]{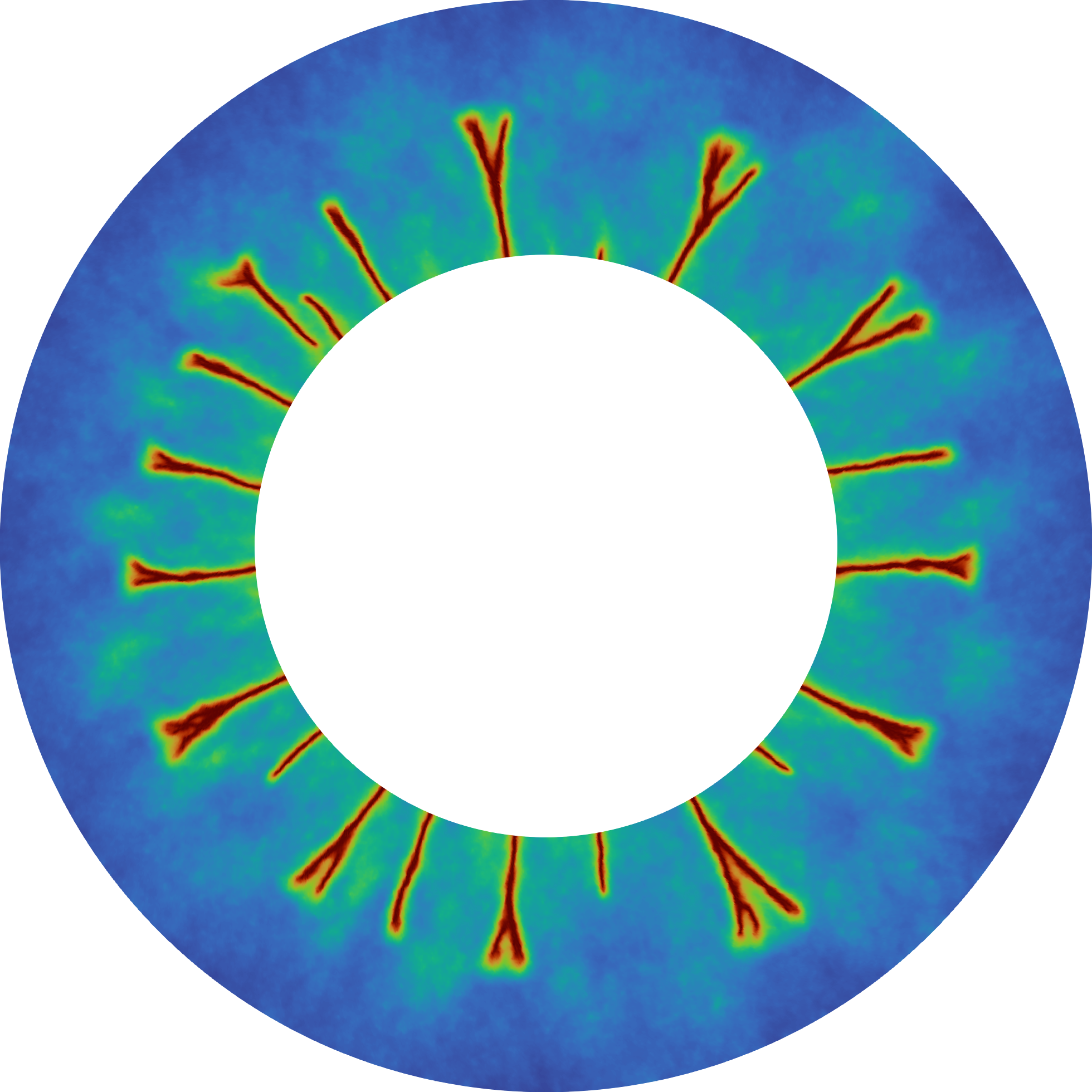} &
        \includegraphics[width=\rpanelw]{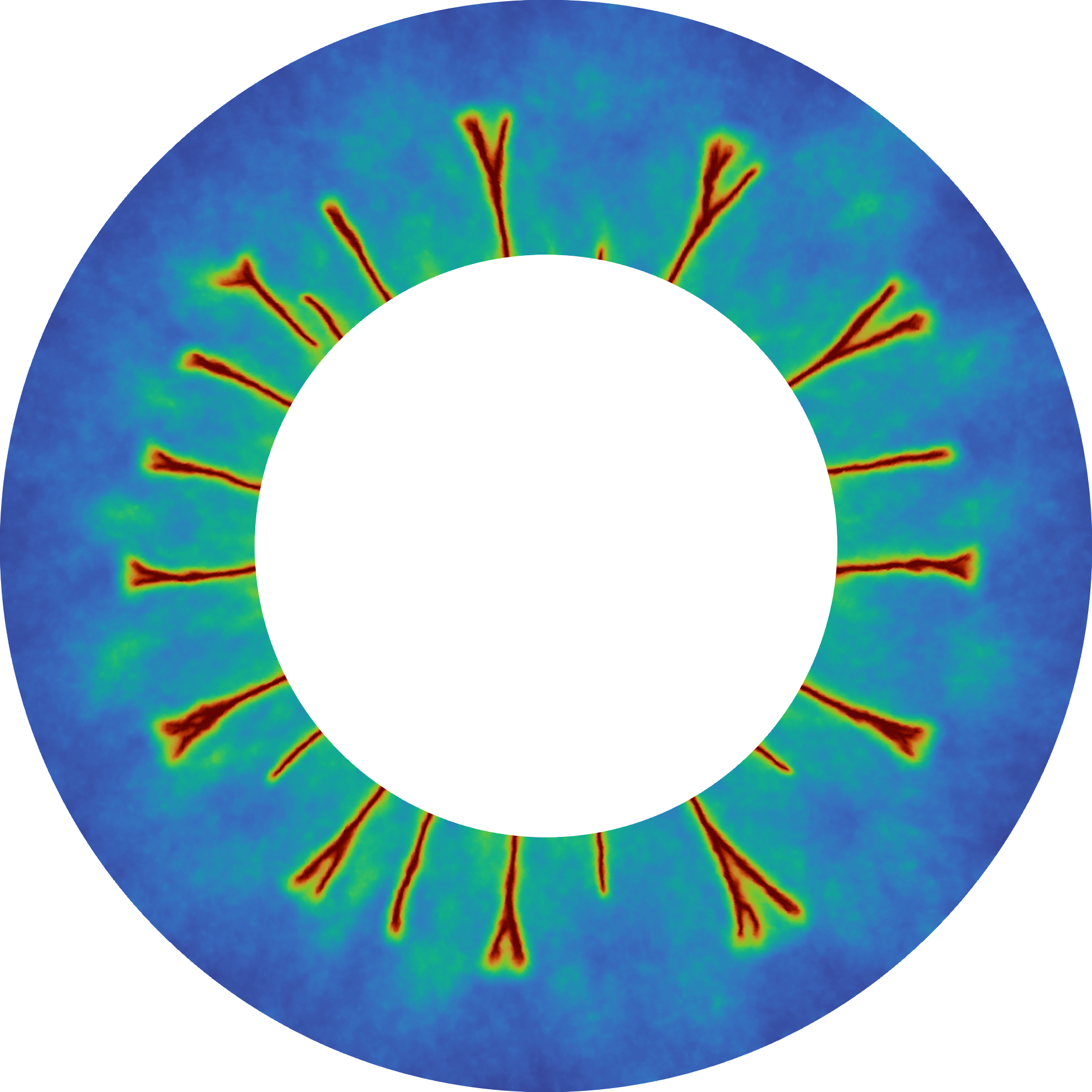} &
        \includegraphics[width=\rpanelw]{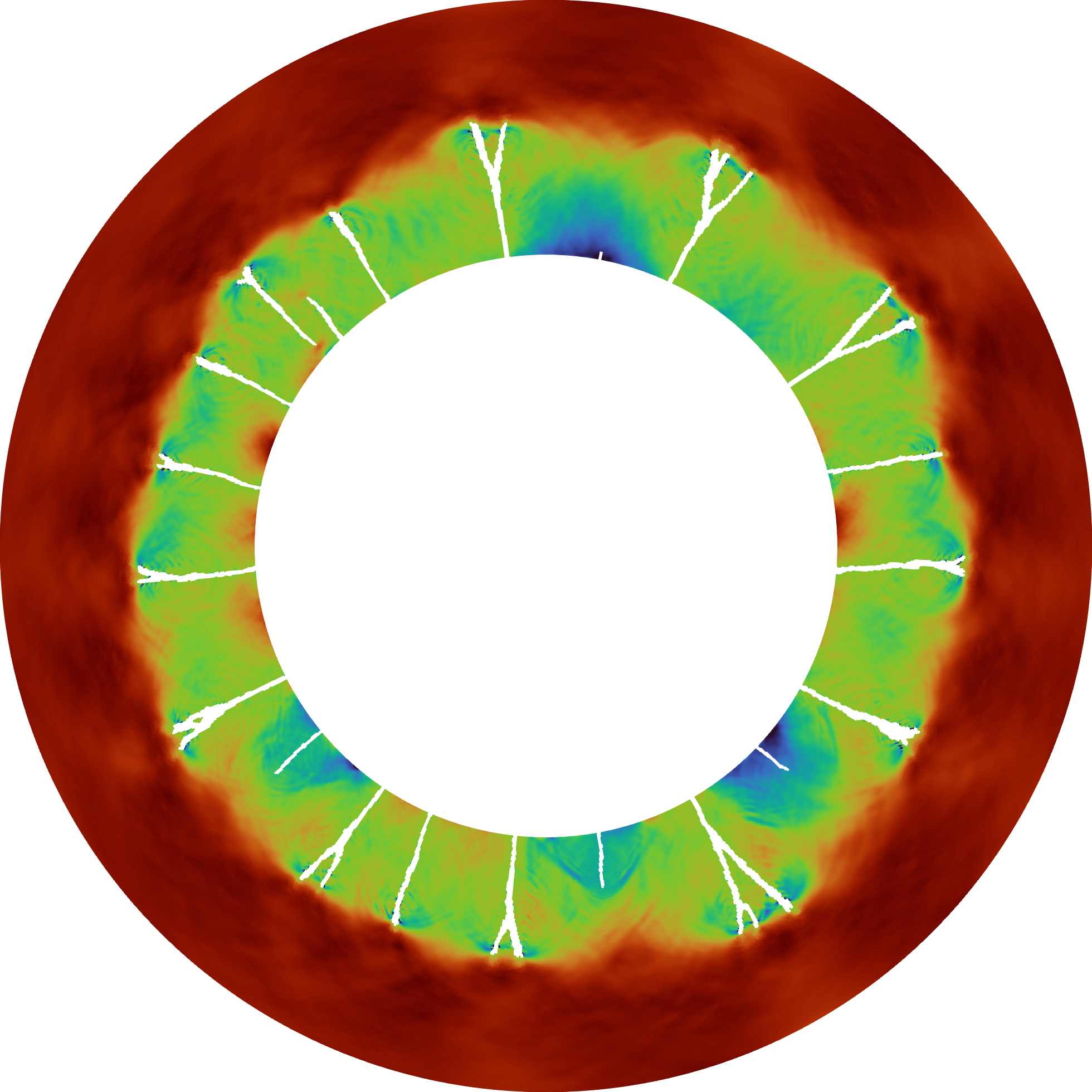} &
        \includegraphics[width=\rpanelw]{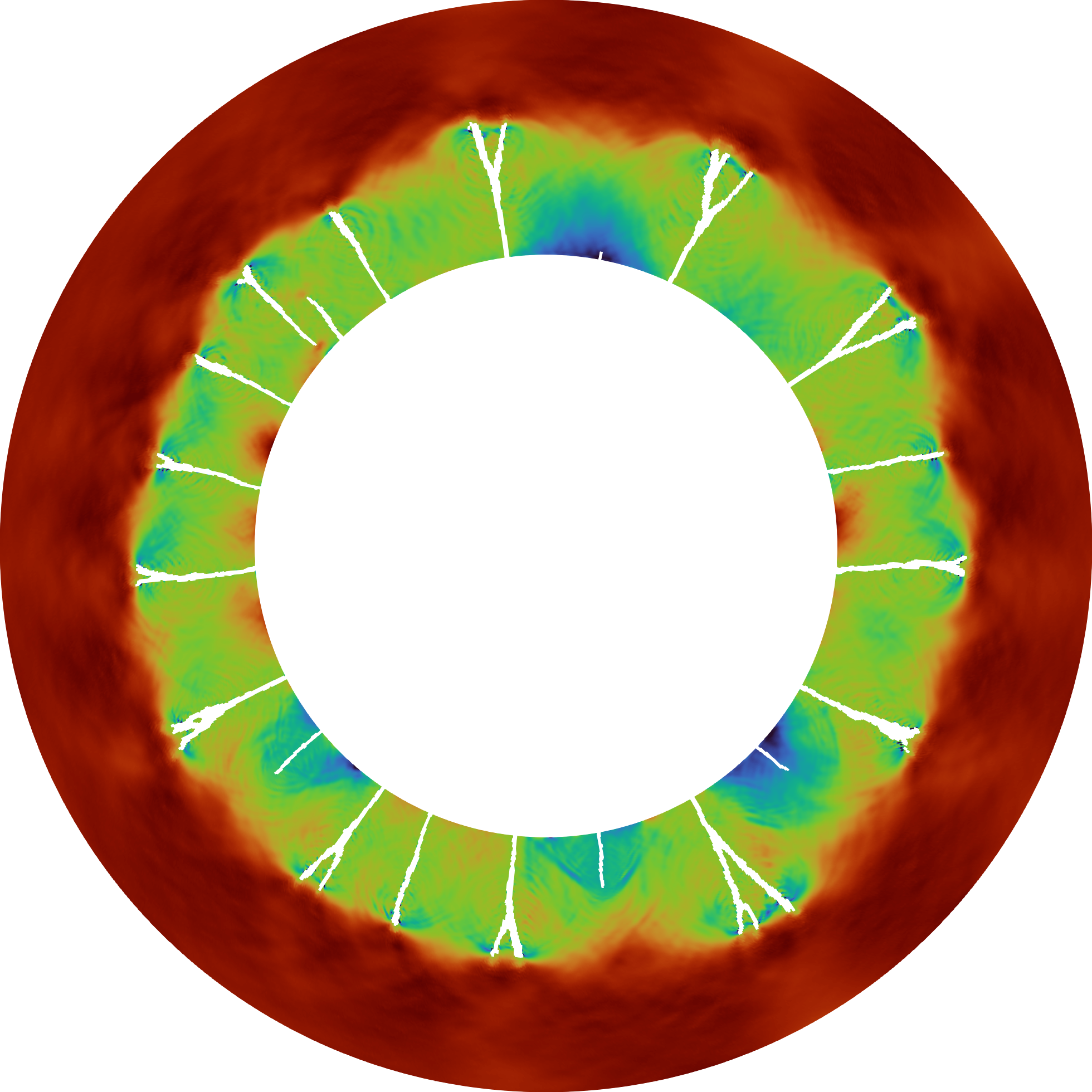} \\[3pt]
        \lbl{\qty{90}{\micro\second}} &
        \includegraphics[width=\rpanelw]{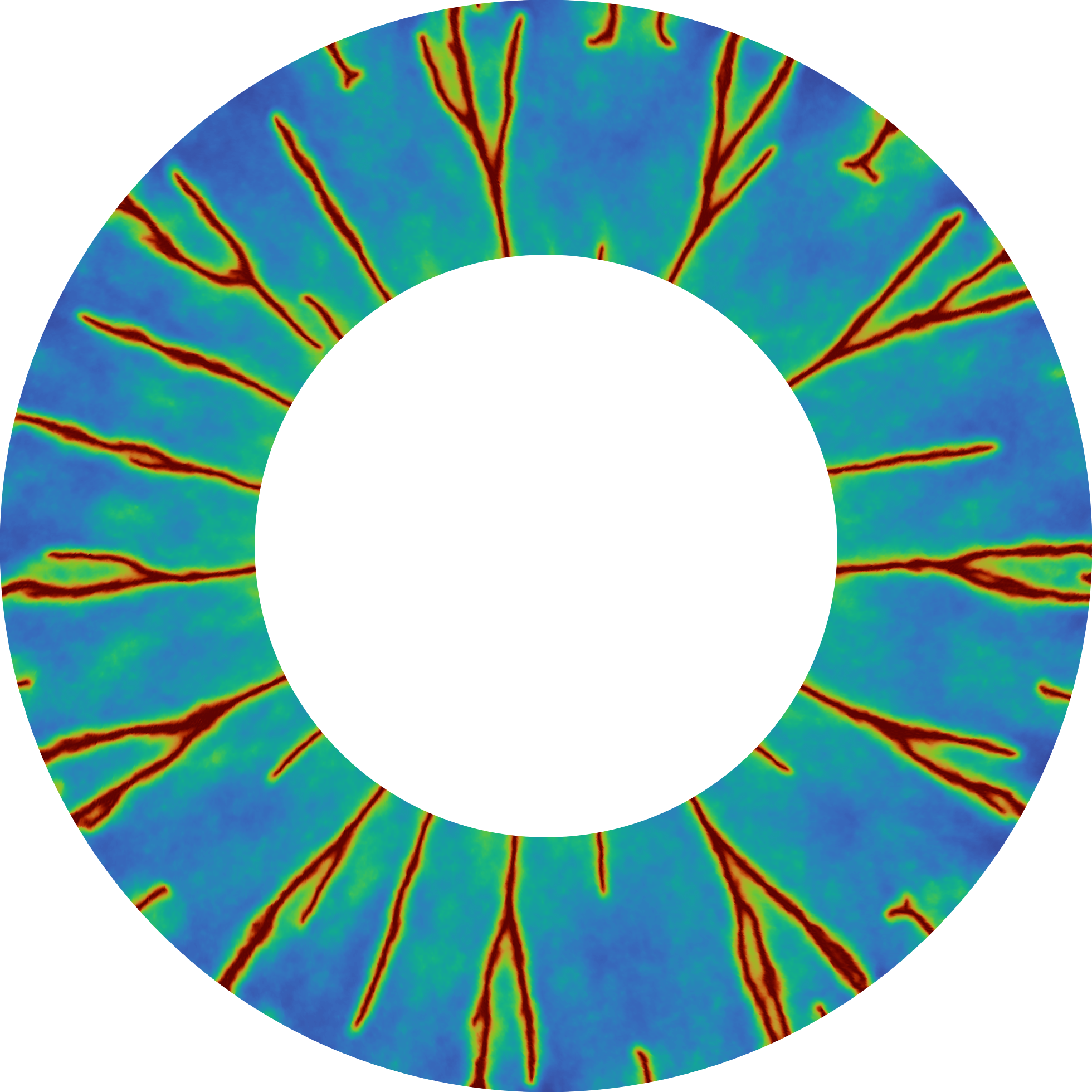} &
        \includegraphics[width=\rpanelw]{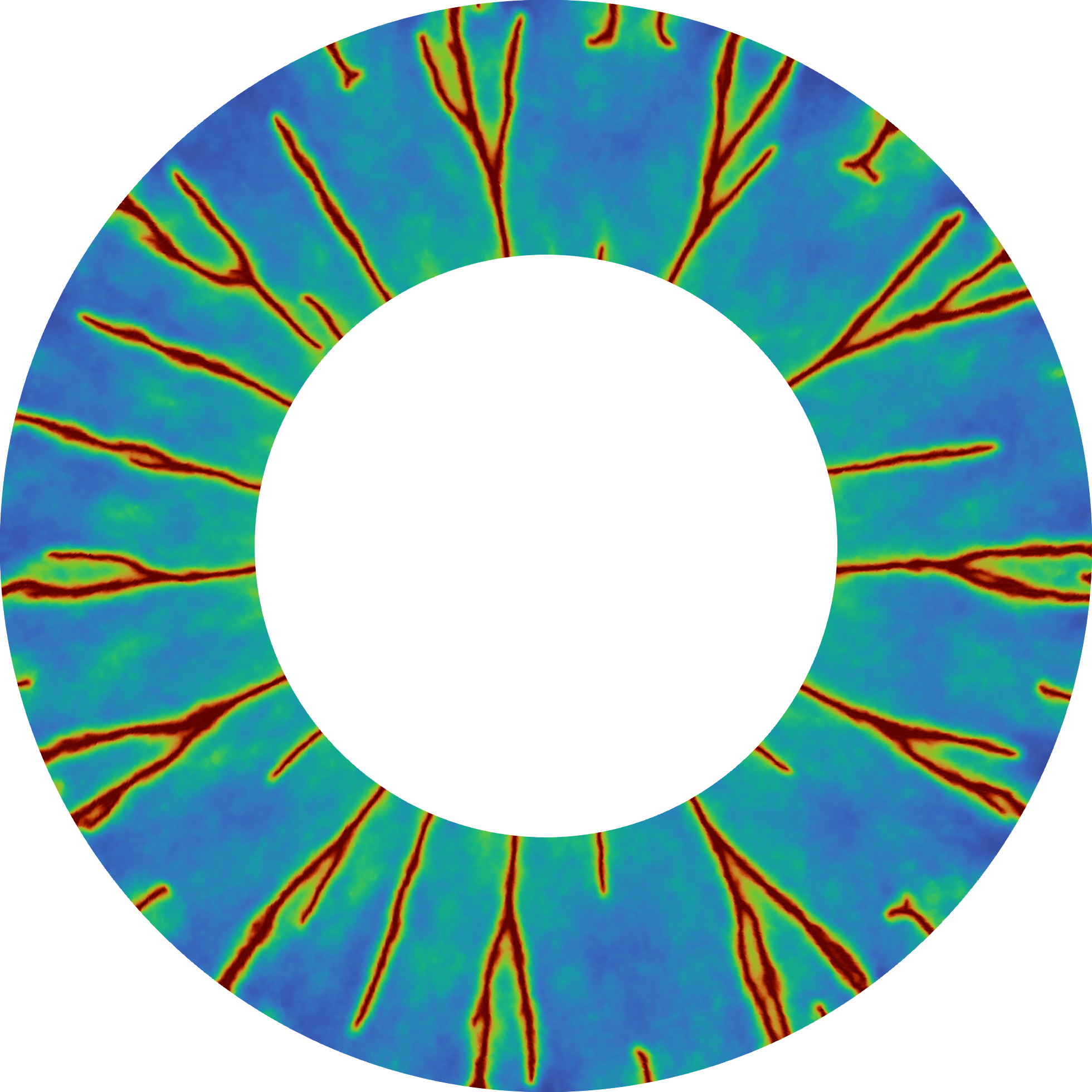} &
        \includegraphics[width=\rpanelw]{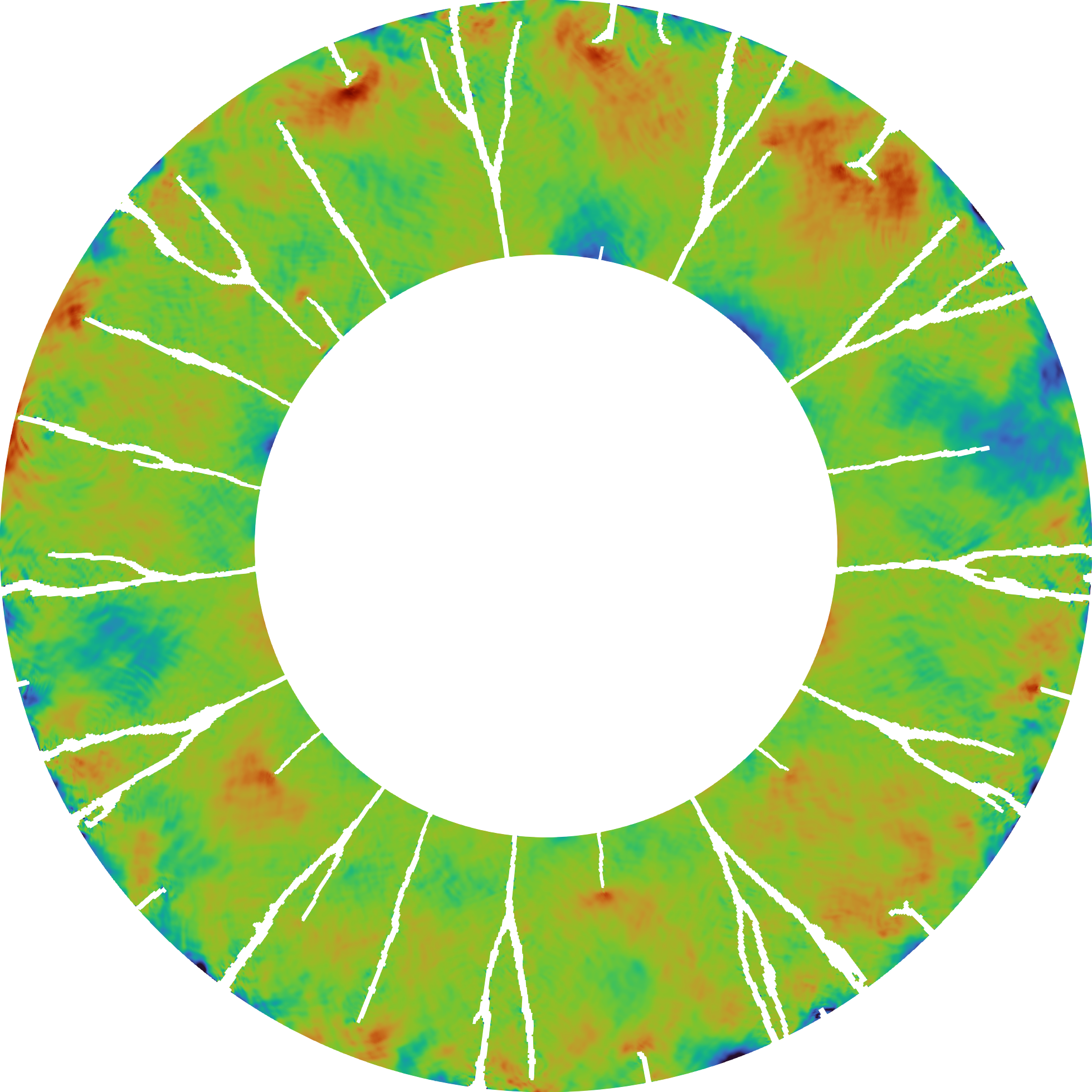} &
        \includegraphics[width=\rpanelw]{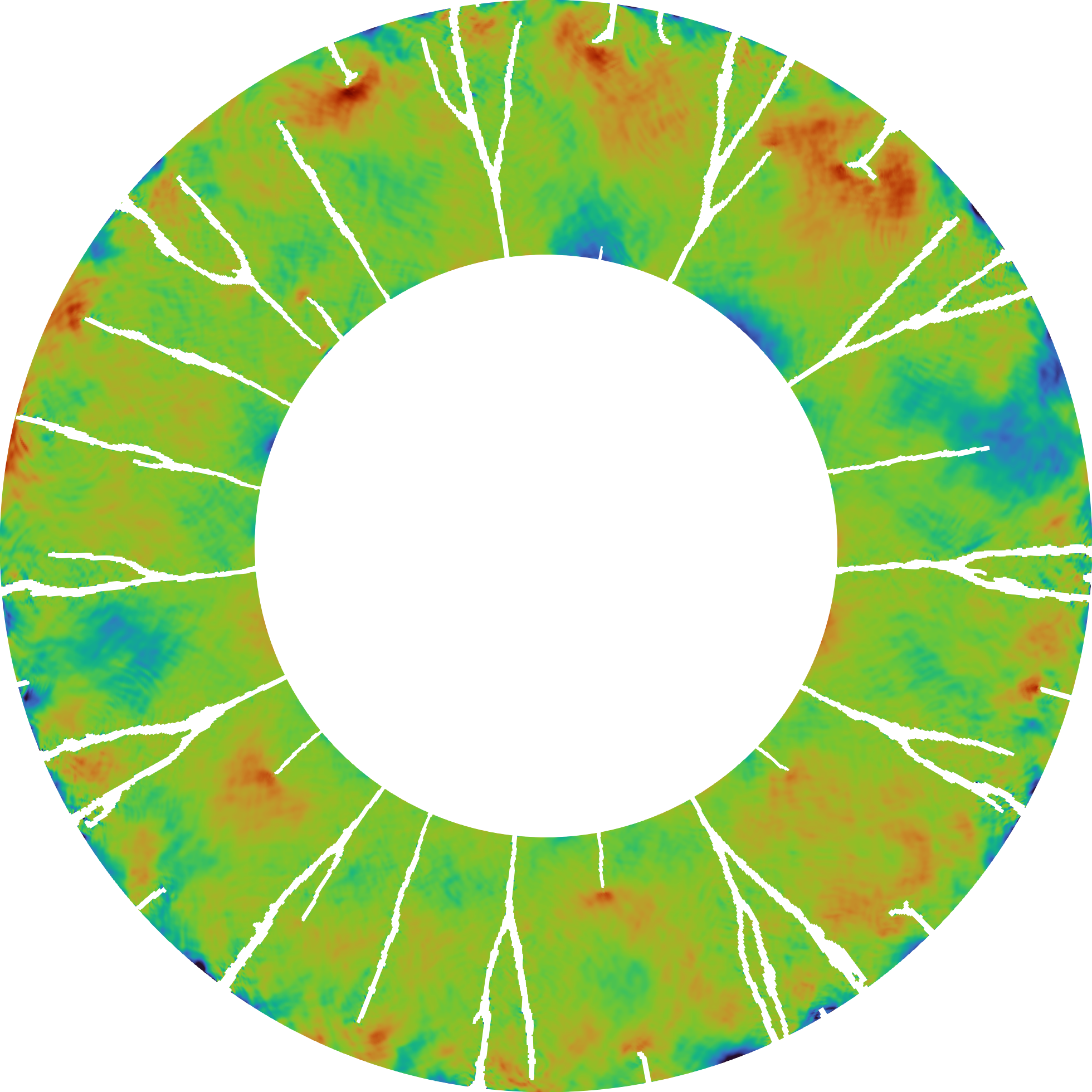} \\[2pt]
        & \multicolumn{2}{c@{\hspace{10pt}}}{\includegraphics[width=1.5\rpanelw]{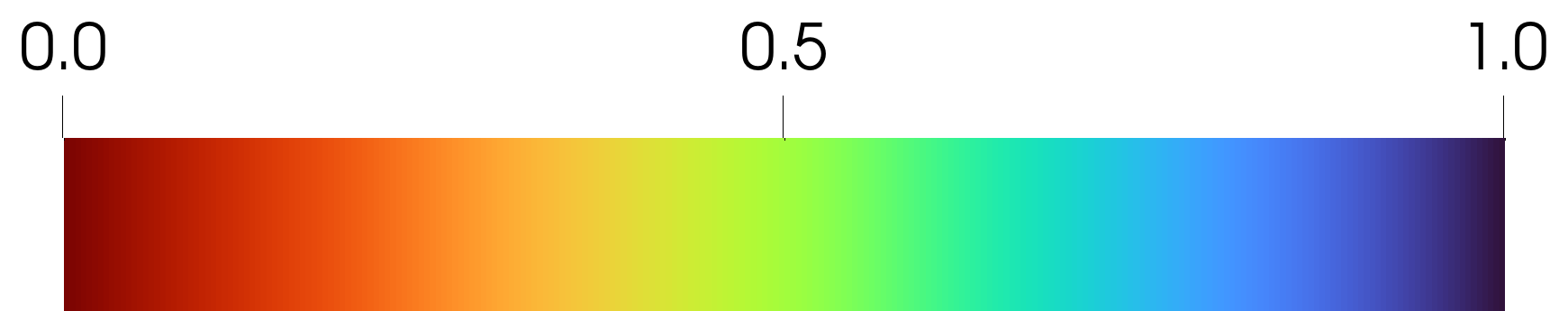}}
        & \multicolumn{2}{c@{}}{\includegraphics[width=1.5\rpanelw]{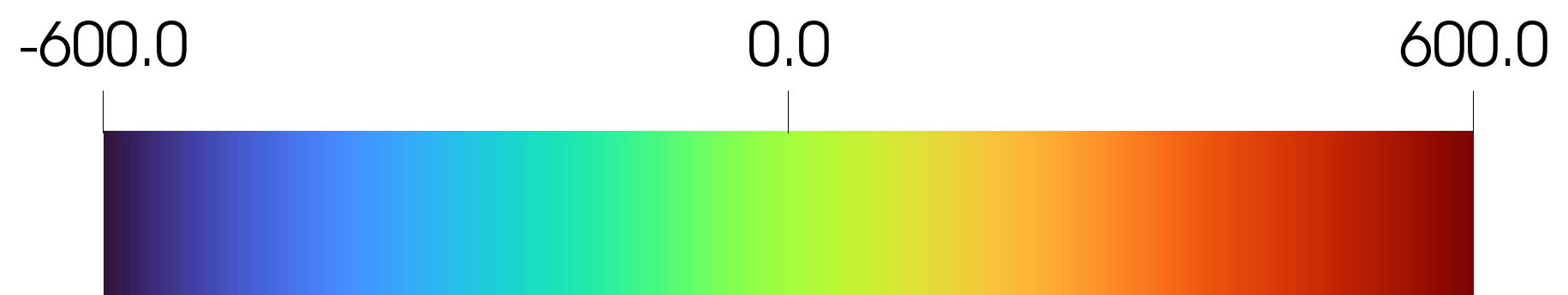}}
    \end{tabular}
    \caption{Thick cylinder: phase field $c$ and hoop stress $\sigma_{\theta\theta}$ of the FEM (penalty) and the DEM at $t=\qty{70}{\micro\second}$ (cracks about halfway through the wall) and \qty{90}{\micro\second} (cracks through the wall).
    The DEM frames are one time step (\qty{0.1}{\micro\second}) after the FEM frames.}
    \label{fig:cyl_fields}
\end{figure}

The hoop stress (\FIG{fig:cyl_fields}) is tensile ahead of the crack front, up to about \qty{580}{\mega\pascal} at \qty{70}{\micro\second}, and is released once the cracks are through the wall: its median over the unbroken material in the FEM falls from \qty{+337}{\mega\pascal} at \qty{70}{\micro\second} to \qty{+10}{\mega\pascal} at \qty{90}{\micro\second} (the DEM frames, one step later, give \qtylist{+326;+10}{\mega\pascal}). The fields of the two methods are practically identical.

\section{Conclusions} \label{sec:conclusions}

This work presented a deep energy method for dynamic brittle phase-field fracture. The generalised-$\alpha$ method, in its force-interpolation form, was recast as an incremental potential containing the inertia, elastic and fracture energies, the effective external work and the irreversibility penalty. For a fixed phase field, the inertial contribution makes this potential strongly convex in the discrete displacement variables, so that each time step is a minimisation problem and the DEM can be applied step by step, even though the time-continuous equations of motion follow from Hamilton's principle, which requires only stationarity of the action rather than a minimum. The displacement field was represented by a global network combined with a partition of unity of small local networks and optimised by energy natural gradient descent. The phase field was represented by Gaussian radial basis functions, solved directly by a semismooth Newton method.

The numerical results show that the proposed DEM reproduces the finite-element solutions closely when both methods use the same spline space, quadrature and time step. In crack branching, impact on a notched plate with a locally refined mesh and the fragmentation of a thick cylinder, the energies and crack paths agreed with the FEM, and the solution was effectively independent of the random network initialisation. Before extensive fragmentation, the DEM was between 3.5 and 8.2 times faster than the FEM on the hardware considered, and of comparable cost for the Kalthoff--Winkler problem, because its computation consists of dense operations that suit GPUs.

At \qty{2.3}{\mega\pascal}, the DEM followed the FEM through multiple branching and complete separation of the plate, but the displacement solve eventually failed to converge after the plate fragmented, and the simulation was stopped. Without contact or finite-strain kinematics, broken material is torn off by the traction and lies directly next to intact material, which makes the displacement problem severely ill-conditioned. A more complete physical model, with finite-strain kinematics and contact between the fragments, would be needed to follow this regime reliably.

Further development of the discretisation is also required. In the present work, the DEM used a fixed mesh obtained from an adaptive FEM run; performing the hierarchical refinement within the DEM, with the local networks rearranged accordingly, would remove this dependence on a reference solution. Extensions to three-dimensional problems and adaptive time stepping are natural next steps, although the memory requirements of the displacement solve will become the governing constraint in three dimensions. The framework is also not restricted to the AT2 model, and its application to the AT1 model, which has a linear instead of a quadratic local dissipation term, to phase-field cohesive-zone models and to higher-order formulations~\cite{ZhangDynamic2023,Bian2026,Leng2025} would allow a broader assessment of the method.

Finally, the incremental-potential formulation provides a basis for multi-physics problems in which inertia interacts with additional dissipative mechanisms, such as dynamic ductile fracture building on our previous quasi-static formulation~\cite{Plunge2026b} and thermomechanically coupled failure, including adiabatic shear banding~\cite{Zhang2023}. Because each time step remains the minimisation of a single potential, such mechanisms enter as further energy terms, and on the non-convex coupled problems they produce, the minimisation accepts only steps that lower the energy, whereas a residual-based Newton method may converge to any stationary point. More broadly, the incremental potential turns each time step of a dynamic problem into a label-free, physically meaningful training objective, so neural solvers for elastodynamics no longer have to rely on residual losses with second time derivatives. The partition-of-unity tiles, which let small local networks capture travelling stress waves despite the spectral bias of the global network, apply equally to other wave-dominated problems, and since the whole time-stepping procedure is differentiable, it can also be used for inverse problems such as identifying fracture parameters from measured crack paths. The partition-of-unity representation also suits parallel computation: the tiles are small and local, and could be distributed over several devices in the manner of a domain decomposition.

\section*{CRediT authorship contribution statement}
\textbf{N. Plungė}: Conceptualisation, Data curation, Formal analysis, Investigation, Methodology, Software, Validation, Visualisation, Writing - original draft.
\textbf{P. Brommer}: Conceptualisation, Funding acquisition, Methodology, Supervision, Writing - review \& editing.
\textbf{R. S. Edwards}: Conceptualisation, Methodology, Supervision, Writing - review \& editing.
\textbf{E. G. Kakouris}: Conceptualisation, Funding acquisition, Methodology, Project administration, Resources, Supervision, Writing - review \& editing.

\section*{Declaration of generative AI and AI-assisted technologies in the manuscript preparation process}
During the preparation of this work, the authors used Claude (Anthropic)~\cite{Anthropic2026Claude} to assist with language editing and the implementation and optimisation of the computational code. The underlying theoretical formulation, numerical methodology and interpretation of the results were developed by the authors. All AI-assisted contributions were reviewed by the authors, who take full responsibility for the content of the publication.

\section*{Declaration of competing interest}
The authors declare that they have no competing financial interests or personal relationships that could have appeared to influence the research presented in this article.

\section*{Data Availability Statement}
The code, input files, meshes, the data behind every figure and the scripts that produce the figures are openly available on Zenodo at \url{https://doi.org/10.5281/zenodo.25041253}, under the MIT licence for the code~\cite{Plunge2026code}.

\section*{Acknowledgements}
The authors acknowledge the computing resources provided by the Scientific Computing Research Technology Platform at the University of Warwick. GPU computations were undertaken on the Sulis Tier 2 HPC platform, hosted by the University of Warwick Scientific Computing Research Technology Platform. Sulis is funded by Engineering and Physical Sciences Research Council (EPSRC) Grant EP/T022108/1 and the HPC Midlands+ consortium. The first author is supported by a PhD studentship funded by the EPSRC Centre for Doctoral Training in Modelling of Heterogeneous Systems, HetSys, Grant EP/S022848/1, project reference 2886009.

\clearpage
\appendix
\section{Symbols}\label{app:symbols}

\begin{table}[!h]
\centering
\caption{Symbols used in this paper, grouped by the section in which they are introduced.}
\label{tab:symbols}
\footnotesize
\begin{minipage}[t]{0.49\textwidth}\centering
\begin{tabular}[t]{@{}l@{\hspace{6pt}}>{\raggedright\arraybackslash}p{0.68\linewidth}@{}}
\toprule
\multicolumn{2}{l}{\textit{Continuum and phase field (Section~\ref{sec:pf_dynamic})}}\\[2pt]
$\Omega$, $\partial\Omega$, $\mathbf n$ & body, its boundary, outward unit normal\\
$d$ & spatial dimension\\
$t$, $T$ & time, final time\\
$\mathbf x$ & position vector\\
$\bu$, $\dot\bu$, $\ddot\bu$ & displacement, velocity, acceleration\\
$\bar\bu$, $\bar{\mathbf h}$ & prescribed displacement, prescribed traction\\
$c$ & phase field (1 intact, 0 fully broken)\\
$\eps$, $\boldsymbol\sigma$ & small strain, Cauchy stress\\
$\psi^{+}$, $\psi^{-}$ & tensile and compressive strain-energy densities\\
$g(c)$ & degradation function, $c^2$\\
$\lambda$, $\mu$; $E$, $\nu$ & Lam'e constants; Young's modulus, Poisson's ratio\\
$\rho$ & mass density\\
$\Gc$ & critical energy release rate\\
$l_0$ & phase-field length scale\\
$\Psi^{\mathrm e}$, $\Psi^{\mathrm f}$, $\mathcal K$ & elastic, fracture and kinetic energy\\
$\mathcal W^{\mathrm{ext}}$ & work of the applied tractions\\
$\Pi^{\mathrm{pot}}$, $\mathcal L$ & potential energy, Lagrangian\\
$\mathcal A(c_n)$ & admissible phase fields (no healing)\\
\addlinespace
\multicolumn{2}{l}{\textit{Discretisation in space and time (Sections~\ref{sec:quadrature}--\ref{sec:time_discretisation})}}\\[2pt]
$N_a$, $n_b$ & spline basis functions, their number\\
$\mathbf x_a$ & network points\\
$\bU$, $\mathbf V$, $\mathbf A$ & nodal displacement, velocity, acceleration\\
$\mathbf c$ & nodal phase-field values\\
$\bM$ & consistent mass matrix\\
$\mathbf f^{\mathrm{int}}$, $\mathbf F$ & internal and external force vectors\\
$n$, $\Delta t$ & time-step index, time step\\
$\rho_\infty$ & spectral radius at infinite frequency\\
$\alpha_m$, $\alpha_f$, $\beta$, $\gamma$ & generalised-$\alpha$ parameters\\
$\tbU_{n+1}$ & predictor displacement\\
$\Pi_{n+1}$ & incremental potential of step $n+1$\\
$\chi_{\mathrm{eff}}$, $\mathbf F^{\mathrm{eff}}$ & inertia coefficient, effective load\\
$\mathcal P$, $\kappa$ & irreversibility penalty, penalty factor\\
\bottomrule
\end{tabular}
\end{minipage}\hfill
\begin{minipage}[t]{0.49\textwidth}\centering
\begin{tabular}[t]{@{}l@{\hspace{6pt}}>{\raggedright\arraybackslash}p{0.68\linewidth}@{}}
\toprule
\multicolumn{2}{l}{\textit{Field representations (Section~\ref{sec:representations})}}\\[2pt]
$\boldsymbol\theta_u$, $\boldsymbol\theta_c$ & trainable parameters of displacement and phase field\\
$\widehat{\bu}_{\mathrm G}$ & global displacement network\\
$\mathcal N_\ell$, $w_\ell$ & tile network $\ell$, its partition-of-unity weight\\
$N_{\mathrm{tiles}}$ & number of tiles\\
$\mathbf x_{\mathrm{loc},\ell}$, $\mathbf x_\ell$ & local coordinates, centre of tile $\ell$\\
$\eta_{\mathrm{over}}$ & tile overlap factor\\
$n_\theta$, $n^{*}$ & parameters per tile, target points per window\\
$N_{\mathrm{RFF}}$, $\Lambda_{\min}$, $\Lambda_{\max}$ & Fourier features, wavelength band\\
$s$ & notch input\\
$u_{\mathrm s}$ & displacement output scale\\
$w^{\mathrm F}$, $w_m$, $\delta_0$ & fixed-boundary and load windows, decay length\\
$\varphi_a$, $r_a$, $s_{\mathrm{RBF}}$ & RBF kernel, its width, width coefficient\\
\addlinespace
\multicolumn{2}{l}{\textit{Solution (Section~\ref{sec:solution_strategy})}}\\[2pt]
$j$, $k$ & alternation round, ENGD iteration\\
$\mathbf R_u$, $\mathbf R_c$ & displacement and phase-field residuals\\
$\mathbf H$, $\mathbf J_{\boldsymbol\theta}$ & tangent stiffness plus inertia, network Jacobian\\
$\mathbf p_k$, $\zeta_k$, $\tau_k$ & update direction, damping, step length\\
$\Delta\Pi_k$ & predicted energy decrease\\
$\mathrm{tol}_E$, $\mathrm{tol}_R$ & energy and residual tolerances\\
$\mathrm{tol}_{\Delta c}$, $\mathrm{tol}_{\mathrm{irr}}$ & phase-field change and irreversibility tolerances\\
\addlinespace
\multicolumn{2}{l}{\textit{Benchmarks and post-processing (Section~\ref{sec:num_results})}}\\[2pt]
$h$ & element size\\
$v_s$, $v_p$, $v_R$ & shear, pressure and Rayleigh wave speeds\\
$\sigma_h$, $\sigma_{\theta\theta}$ & hydrostatic and hoop stress\\
$v_0$, $t_0$ & impact speed, ramp time\\
$p_0$, $t_d$ & peak pressure, decay time\\
$R_{\mathrm{in}}$, $R_{\mathrm{out}}$ & inner and outer radius of the cylinder\\
$\Gc^{0}$, $m_{\mathrm W}$ & toughness scale, Weibull modulus\\
\bottomrule
\end{tabular}
\end{minipage}
\end{table}
\FloatBarrier

\bibliographystyle{elsarticle-num}
\bibliography{mybibfile}

\end{document}